\documentclass[sigconf,authorversion,nonacm]{aamas}

\usepackage{balance} % for balancing columns on the final page

\usepackage{mathtools}
\usepackage{thmtools}
\makeatletter
\IfFormatAtLeastTF{2024-11-01}{
  \renewcommand*\@addtoreset[2]{%
    \bgroup
      \edef\aliasctr@@truelist{\aliasctr@follow{#2}}%
      \let\@elt\relax
      \expandafter\@cons\aliasctr@@truelist{{#1}}%
    \egroup
    \expandafter\xdef\csname theH#1\endcsname{%
      \expandafter\noexpand\csname theH#2\endcsname.%
      \noexpand\the\noexpand\value{#1}}%
  }
}{}
\makeatother
\usepackage[capitalize]{cleveref}
\usepackage{enumerate}
\usepackage{multirow}
\usepackage{physics}

\usepackage{makecell}
\setcellgapes{1pt}

\usepackage{color}

\newcommand{\Z}{\mathbb{Z}}
\newcommand{\Zplus}{\Z_{>0}}

\newcommand{\R}{\mathbb{R}}
\newcommand{\Rplus}{\R_{>0}}
\newcommand{\Rpluszero}{\R_{\geq 0}}
\newcommand{\UW}{\operatorname{UW}}
\newcommand{\WUW}{\operatorname{WUW}}

\newcommand{\clamp}{\operatorname{clamp}}
\DeclareMathOperator*{\argmax}{arg\,max}

\newcommand{\Wcomplement}{\overline{W}}
\newcommand{\Wsqrt}{W^{\mathrm{sqrt}}}
\newcommand{\Wsquared}{W^{\mathrm{sq}}}
\newcommand{\len}{\operatorname{len}}
\newcommand{\fracknapsack}{\normalfont\textsc{Fractional Knapsack}}

\makeatletter
\let\overlinewithoriginalheight\overline
\newcommand*\overlinewithlessheight[1]{{\mathpalette\overline@aux{#1}}}
\newcommand*\overline@aux[2]{% %% #1 = \displaystyle etc., #2 = actual arg.
  \begingroup
    \count0=\fam %% Store the font (e.g. \mathbf)
    \setbox0=\hbox{$\m@th #1\fam=\count0 #2$}% %% just to measure #2
    \@tempdima=.54\ht0% %% Store 0.4 * height of #2
    \setbox0=\hbox{$\m@th #1\fam=\count0\overlinewithoriginalheight{#2}$}%
    \advance\@tempdima by .58\ht0% %% Add .6 * height of \overline{#2}
    \ht0=\@tempdima %% set ht of box 0 to .4 * ht(#2) + .6 * ht(\overline{#2})
    \usebox0% %% print box 0
  \endgroup%
}

\newcommand*\tageq{\refstepcounter{equation}\tag{\theequation}}

\setcopyright{ifaamas}
\acmConference[AAMAS 2027]{Proc.\@ of the 26th International Conference
on Autonomous Agents and Multiagent Systems (AAMAS 2027)}{3--7 May 2027}{Hanoi, Vietnam}{M.~Baldoni, F.~Fang, W.~Yeoh, N.~Yorke-Smith (eds.)}
\copyrightyear{2027}
\acmYear{2027}
\acmDOI{}
\acmPrice{}
\acmISBN{}

\acmSubmissionID{1051}

\title{The Price of Fairness for Cake Cutting with Entitlements}

\author{Karen Frilya Celine}
\authornote{Co-first authors}
\affiliation{
  \institution{National University of Singapore}
  \country{Singapore}}

\author{Jed Koh Jin Keat}
\authornotemark[1]
\affiliation{
  \institution{National University of Singapore}
  \country{Singapore}}

\author{Warut Suksompong}
\affiliation{
  \institution{National University of Singapore}
  \country{Singapore}}

\author{Alexandros A. Voudouris}
\affiliation{
  \institution{University of Southern Denmark}
  \country{Denmark}}

\begin{abstract}
We study the price of fairness in cake cutting with agents who may have unequal entitlements to the cake. 
Three natural weighted fairness notions are weighted proportionality (WPROP), weighted envy-freeness (WEF), and weighted equitability (WEQ). 
We determine the worst-case efficiency loss induced by each notion in terms of both standard utilitarian welfare and weighted utilitarian welfare, the latter of which accounts for the entitlements.
We show that the prices of WPROP and WEF differ by a factor of at most~$3$, while their weighted counterparts coincide exactly.
In particular, with $n$~agents, the unweighted prices range from $\Theta(\sqrt{n})$ when the entitlements are equal to $\Theta(n)$ when they are vastly unequal, whereas the weighted prices correspondingly range from $\Theta(\sqrt{n})$ to $\Theta(1)$.
By contrast, the price of WEQ is linear in~$n$ regardless of the entitlements, and its weighted price is within a constant factor of the square of the common weighted price of WPROP and WEF.
\end{abstract}

\keywords{Cake cutting, price of fairness, weighted fair division, entitlements}

\newcommand{\BibTeX}{\rm B\kern-.05em{\sc i\kern-.025em b}\kern-.08em\TeX}

\begin{document}

\theoremstyle{acmplain}
\newtheorem{claim}[theorem]{Claim}

%%% The following commands remove the headers in your paper. For final 
%%% papers, these will be inserted during the pagination process.

%\pagestyle{fancy}
%\fancyhead{}

\pagestyle{plain} 
\allowdisplaybreaks

%%% The next command prints the information defined in the preamble.

\renewcommand{\footnotetextcopyrightpermission}[1]{}
\maketitle 
\thispagestyle{plain}

%%%%%%%%%%%%%%%%%%%%%%%%%%%%%%%%%%%%%%%%%%%%%%%%%%%%%%%%%%%%%%%%%%%%%%%%

%%%%%%%%%%%%%%%%%%%%%%%%%%%%%%%%%%%%%%%%%%%%%%%%%%
\section{Introduction}
\label{sec:intro}
%%%%%%%%%%%%%%%%%%%%%%%%%%%%%%%%%%%%%%%%%%%%%%%%%%
The fair allocation of resources, also referred to as \emph{fair division}, is a fundamental problem spanning economics, mathematics, and computer science, and has been extensively studied over several decades. 
Prominent notions of fairness include \emph{proportionality}~\citep{Steinhaus48}, which requires every agent to receive her proportional share of the resource; \emph{envy-freeness}~\citep{Foley67,Varian74}, which forbids any agent from envying another; and \emph{equitability}, which demands that all agents obtain the same utility \citep{DubinsSp61}.
A classical fair division setting is \emph{cake cutting}, in which a cake must be allocated among agents who may value its parts differently---the cake serves as a metaphor for any divisible resource such as time, land, or advertising space.
Cake cutting has given rise to a rich literature that has, among other things, developed algorithms for finding allocations satisfying such fairness notions~\citep{BramsTa96,RobertsonWe98,Procaccia16}.

While the standard model of cake cutting assumes that all agents have equal claims to the resource,  many important applications involve agents with differing entitlements. 
In inheritance division, for example, closer relatives are typically entitled to larger shares than more distant family members.
Similarly, when resources are distributed among countries, more populous nations may warrant a greater portion than smaller ones.
These entitlements can be represented by \emph{weights}, with larger weights corresponding to stronger claims on the resource. 
Recent years have seen a notable surge of interest in fair division with unequal entitlements, albeit largely focused on the allocation of indivisible goods \citep{Suksompong25}.

In addition to fairness, another important desideratum in resource allocation is \emph{efficiency}, often measured in terms of social welfare. 
These two objectives can be in conflict, as imposing fairness requirements may lead to a loss in welfare. 
To quantify this trade-off, \citet{BertsimasFaTr11} and \citet{CaragiannisKaKa12} independently introduced the \emph{price of fairness}, defined as the worst-case ratio between the unconstrained optimal social welfare and the optimal social welfare achievable with a given fairness constraint.
This paradigm has become highly influential in fair division, with numerous subsequent works examining it across various settings.
However, its study in weighted settings has been limited thus far.\footnote{Two works briefly examined the price of fairness for indivisible chores with entitlements \citep{AzizLMWZ24,WuZhZh25}; see \Cref{subsec:related} for more detail.} 
Our goal in this work is to investigate the price of fairness in the fundamental setting of cake cutting when agents have arbitrary entitlements.

\subsection{Our Results}
\label{subsec:results}

Our results provide a complete picture of the efficiency loss caused by weighted fairness in cake cutting by determining the corresponding price of fairness. 
We focus on three fairness notions: \emph{weighted proportionality (WPROP)}, \emph{weighted envy-freeness (WEF)}, and \emph{weighted equitability (WEQ)}.
For each of these notions, we evaluate its impact on both the \emph{utilitarian welfare}---the sum of the agents' utilities---and the \emph{weighted utilitarian welfare}, where each agent's utility is scaled according to her weight.

We begin in \Cref{sec:wprop} by establishing the price of WPROP for both welfare objectives. 
In both cases, the price is determined by an optimal breakpoint in the ordering of the agents by weight, separating agents with relatively low weights from those with high weights. 
We then derive simpler asymptotic bounds that make the dependence of the price on the weight distribution more transparent.
In particular, for weighted utilitarian welfare, the price scales with the ratio between the $\ell_1$- and $\ell_2$-norms of the weight vector.
With $n$~agents, the unweighted price of WPROP ranges from $\Theta(\sqrt{n})$ when the entitlements are equal to $\Theta(n)$ when they are highly unequal.
By contrast, the weighted price varies from $\Theta(\sqrt{n})$ in the former case to $\Theta(1)$ in the latter.

In \Cref{sec:wef}, we turn our attention to WEF, a stronger notion than WPROP.
We show that its unweighted price is always within a factor of~$3$ of the corresponding price of WPROP. 
Moreover, the two prices coincide in several natural cases, including when there are two agents, when all agents have equal weights, and when sufficiently many agents have the minimum weight. 
For weighted utilitarian welfare, we prove that the prices of WEF and WPROP coincide exactly under every weight vector. 
These close connections are rather surprising, as WEF can be a significantly more demanding requirement than WPROP, and one might therefore expect it to incur a much larger efficiency loss.

Finally, in \Cref{sec:weq}, we consider WEQ, which is logically independent of both WPROP and WEF.
For this notion, the picture is markedly different: we show that its price with respect to utilitarian welfare grows linearly with the number of agents, regardless of the distribution of weights. 
On the other hand, under weighted utilitarian welfare, the price of WEQ is within a constant factor of the square of the common weighted price of WPROP and WEF.
This demonstrates that equitability can impose a considerably larger cost in terms of efficiency than the other two fairness notions. 

A summary of our results can be found in \Cref{tab:summary}.
We remark that when all agents have equal weights, our results recover the corresponding unweighted results of \citet{BertsimasFaTr11} and \citet{CaragiannisKaKa12}.\footnote{Some of the results provided in those papers are incomplete.
For instance, \citet{CaragiannisKaKa12} derived a bound of $O(n)$ for the price of envy-freeness, as opposed to the asymptotically tight bound of $\Theta(\sqrt{n})$ established by \citet{BertsimasFaTr11}.
The bound provided by \citeauthor{BertsimasFaTr11} is exactly tight only when $n$ is a perfect square.}

Some noteworthy techniques used in our proofs include applications of the supporting hyperplane theorem and the \fracknapsack{} problem (adapted from the proofs of \citet{BertsimasFaTr11} for the price of fairness in the unweighted setting), as well as constructing a WEF allocation by finding an allocation maximizing the weighted Nash welfare among a carefully chosen set of allocations.

\begin{table}[tb]
\centering
\makegapedcells
\setlength{\tabcolsep}{0.2em}
\renewcommand{\arraystretch}{2}
\resizebox{\columnwidth}{!}{%
\begin{tabular}{|c|c|c|}
    \hline
    Property $P$ & Price of $P$ & Weighted Price of $P$ \\
    \hline\hline
    WPROP & \multirow{2}{*}{$\displaystyle\Theta\left( \min_{k \in \{0, \dots, n-1\}} \left( k + \sqrt{\frac{\sum_{i=k+1}^n w_i}{w_{k+1}}} \right) \right)$} & \multirow{2}{*}{$\displaystyle\Theta\left( \frac{\sum_{i=1}^n w_i}{\sqrt{\sum_{i=1}^n w_i^2}} \right)$} \\
    \cline{1-1}
    WEF & & \\
    \hline
    \begin{tabular}{c}
        WEQ
    \end{tabular} & $\displaystyle\Theta(n)$ & $\displaystyle\Theta\left( \frac{\left( \sum_{i=1}^n w_i \right)^2}{\sum_{i=1}^n w_i^2} \right)$ \\
    \hline
\end{tabular}
}
\caption{Summary of our asymptotic price of fairness bounds, where the agents' weights are $w_1\le w_2\le\dots\le w_n$.
We also provide the exact bounds, but do not include them in this table due to the complexity of the expressions.}
\label{tab:summary}
\end{table}

\subsection{Related Work}
\label{subsec:related}

Fair division with unequal entitlements has been studied in both divisible and indivisible settings---we refer to the survey by \citet{Suksompong25} for an overview of the latter. 
In the context of cake cutting, protocols for finding fair allocations in the presence of entitlements were already discussed in the classic books of \citet{BramsTa96} and \citet{RobertsonWe98}.
More recently, \citet{CsehFl20} analyzed the query complexity of proportional allocations with unequal shares, while \citet{Segalhalevi19} and \citet{CrewNaSp20} investigated the number of cuts required. 
For indivisible items, a substantial literature has developed weighted variants and relaxations of classical fairness notions such as proportionality and envy-freeness; see, for example, the work of \citet{ChakrabortySS24}. 
Unlike these works, which primarily concern the existence and computation of weighted fair allocations, our focus is on the efficiency loss incurred by imposing weighted fairness in cake cutting.

As mentioned earlier, the price of fairness was introduced independently by \citet{BertsimasFaTr11} and \citet{CaragiannisKaKa12}. 
The work of \citeauthor{CaragiannisKaKa12} is particularly closely related to ours: they studied the prices of proportionality, envy-freeness, and equitability for agents with equal entitlements, considering divisible and indivisible goods as well as chores. 
Subsequent work has extended this framework to a wide range of fairness notions for indivisible items \citep{BarmanBhSh20,BeiLuMa21,BhaskarMiSe23,CelineDzKo23,KyropoulouVo25,LiLiLu24,SunCD23}. 
\citet{AzizLMWZ24} and \citet{WuZhZh25} partially examined the price of fairness for indivisible chores with entitlements.
Specifically, \citeauthor[Theorem~A.2]{AzizLMWZ24} considered ``weighted proportionality up to any chore'' and showed that its price can be arbitrarily high when the difference in weights is extreme.
\citeauthor[Theorem~6.3]{WuZhZh25} focused on ``weighted envy-freeness up to one chore'' in the case of two agents and derived an expression for the price in terms of the weights.

%%%%%%%%%%%%%%%%%%%%%%%%%%%%%%%%%%%%%%%%%%%%%%%%%%
\section{Preliminaries}
\label{sec:prelim}
%%%%%%%%%%%%%%%%%%%%%%%%%%%%%%%%%%%%%%%%%%%%%%%%%%
Denote $[k] = \{1, \dots, k\}$ for any $k \in \Zplus$ and $[0] = \varnothing$.
Let $N = [n]$ be a set of $n \geq 2$ \emph{agents}.
Each agent $i\in N$ has a positive \emph{weight}~$w_i$ representing her entitlement.
Let $W=\sum_{i\in N}w_i$, so that agent $i$'s relative entitlement to the cake is $w_i/W$. 
Since all the fairness and price notions considered in this paper are invariant under a common scaling of the weights, after relabeling the agents, we may assume that $1=w_1 \leq w_2 \leq \dots \leq w_n$.
For any set of agents $Q \subseteq N$, denote
\begin{align*}
    W_Q &= \textstyle\sum_{i\in Q} w_i, 
    &\Wsquared_Q &= \textstyle\sum_{i\in Q} w_i^2, \\
    \Wcomplement_Q &= \textstyle\sum_{i \in N \setminus Q} w_i,
    &\Wsqrt_Q &= \textstyle\sum_{i \in Q} \sqrt{w_i}.
\end{align*}
For $k \in [n] \cup \{0\}$, we will abuse the notation slightly and write $W_k = W_{[k]}$, $\Wcomplement_k = \Wcomplement_{[k]}$, $\Wsquared_k = \Wsquared_{[k]}$, and $\Wsqrt_k = \Wsqrt_{[k]}$.
Also, let $\Wsquared = \Wsquared_N$.

We now describe the model for the cake and agents' utilities \citep{Procaccia16}.
Let the interval $C = [0, 1]$ represent the \emph{cake}.
A \emph{piece} of the cake is a finite union of subintervals of $C$.
The \emph{utility function} $u_i$ of agent $i \in N$ is a non-negative, real-valued function defined on each piece of the cake.
We assume that the utilities~are:
\begin{itemize}
    \item \emph{divisible}, i.e., for every $[x, y] \subseteq C$ and $\lambda \in [0, 1]$, there exists a point $z \in [x, y]$ such that $u_i([x, z]) = \lambda u_i([x, y]);$
    \item \emph{additive}, i.e., for any disjoint pieces $S_1$ and $S_2$, we have $u_i(S_1 \cup S_2)\linebreak[1] = u_i(S_1) + u_i(S_2)$; and
    \item \emph{normalized}, i.e., $u_i(C) = 1$.
\end{itemize}
In several of our lower bound constructions, we assume that the utility function of agent $i \in N$ can be expressed as $u_i(S) = \int_S \mu_i(x) \dd{x}$ for some \emph{density function} $\mu_i : C \to \Rpluszero$. We call $u_i$ \emph{piecewise constant} if it admits a piecewise constant density function.

An instance $\mathcal{I}$ consists of the cake $C$, the set of agents $N$, the agents' weights $(w_i)_{i \in N}$, and their utility functions $(u_i)_{i \in N}$.
Given an instance, an \emph{allocation} $\mathcal{A} = (A_1, \dots, A_n)$ is a tuple of $n$ pairwise disjoint pieces such that $A_1 \cup \dots \cup A_n = C$ and $A_i$ is the piece assigned to agent $i$.

We consider the following welfare measures.
For an allocation~$\mathcal{A}$,
\begin{itemize}
    \item its \emph{utilitarian welfare} is $\UW(\mathcal{A}) = \sum_{i=1}^n u_i(A_i)$;
    \item its \emph{weighted utilitarian welfare} is $\WUW(\mathcal{A}) = \sum_{i=1}^n w_i u_i(A_i)$.
\end{itemize}
We also define several fairness notions. 
An allocation $\mathcal{A}$ is
\begin{itemize}
    \item \emph{weighted proportional (WPROP)} if $u_i(A_i) \ge w_i/W$ for all agents $i \in N$;
    \item \emph{weighted envy-free (WEF)} if $u_i(A_i)/w_i \ge u_i(A_j)/w_j$ for all agents $i, j \in N$;
    \item \emph{weighted equitable (WEQ)} if $u_i(A_i)/w_i = u_j(A_j)/w_j$ for all agents $i, j \in N$.
\end{itemize}

For each instance~$\mathcal{I}$, let $\mathcal{A}(\mathcal{I})$ be the set of all allocations of instance~$\mathcal{I}$, and $P(\mathcal{I})$ the subset of allocations satisfying property~$P$. 
The \emph{price of~$P$ for instance~$\mathcal{I}$} is the ratio
\begin{align*}
    \frac{\sup_{\mathcal{A} \in \mathcal{A}(\mathcal{I})} \UW(\mathcal{A})}{\sup_{\mathcal{A} \in P(\mathcal{I})} \UW(\mathcal{A})}.
\end{align*}
For a fixed weight vector $(w_i)_{i \in N}$, the \emph{price of $P$} is the supremum of the price of $P$ across all instances with this weight vector.
The \emph{weighted price of $P$} is defined similarly by replacing $\UW$ with $\WUW$.

We define the function $\clamp(x) = \max\{0, \min\{1, x\}\}$. That is, $\clamp(x) = x$ if $x \in [0, 1]$; otherwise, $\clamp(x) = 0$ or $1$ depending on which boundary point is closer to $x$.

Finally, we introduce the \fracknapsack{} problem, which we will use in several of our proofs.

\begin{definition}[\fracknapsack{}]
An instance of the \fracknapsack{} problem is defined by the capacity~$\Gamma \geq 0$ and a set of $n$ items, where each item $i \in [n]$ has weight~$\alpha_i \geq 0$ and value~$\varphi_i > 0$.
The goal is to find a fraction $z_i \in [0, 1]$ of each item~$i \in [n]$ such that the total value $\sum_{i=1}^n z_i\varphi_i$ is maximized and the total weight does not exceed the knapsack's capacity, i.e., $\sum_{i=1}^n z_i\alpha_i \leq \Gamma$.

The \fracknapsack{} problem admits a greedy solution:
The greedy algorithm first sorts the items in non-increasing order according to their value-to-weight ratios---where $x/0 = \infty \geq y$ for all $x \in \Rplus$ and $y \in \Rpluszero \cup \{\infty\}$.
The algorithm then puts the items in the knapsack in this order until the capacity is reached, including the item wholly whenever possible.
Assuming that the items are already sorted so that $\varphi_1/\alpha_1 \geq \varphi_2/\alpha_2 \geq \dots \geq \varphi_n/\alpha_n$, and letting
$k = \max \left\{i \in \{0, \dots, n\} : \sum_{j=1}^i \alpha_j \leq \Gamma\right\}$,
a greedy solution to the \fracknapsack{} problem is as follows: for each $i \in [n]$,
\[
    z_{i} =
    \begin{dcases}
        1  &\text{if $i \leq k$;} \\
        \frac{1}{\alpha_i}\left(\Gamma - \sum_{j=1}^k \alpha_j\right) &\text{if $i = k+1$;} \\
        0 &\text{otherwise.}
    \end{dcases}
\]
\end{definition}

All omitted proofs can be found in the appendix.

%%%%%%%%%%%%%%%%%%%%%%%%%%%%%%%%%%%%%%%%%%%%%%%%%%
\section{Weighted Proportionality}
\label{sec:wprop}
%%%%%%%%%%%%%%%%%%%%%%%%%%%%%%%%%%%%%%%%%%%%%%%%%%
We begin our investigation by considering the price of weighted proportionality.
For each of the two welfare objectives, we determine the exact price and subsequently provide a simpler bound that is asymptotically tight.

Our characterization considers each possible breakpoint $k$ in the ordering of the agents by weight, separating the $k$ agents with the lowest weights from the remaining agents. 
For each such breakpoint, it computes an expression depending on the cumulative weight of the first $k$ agents.
The price is then determined by the breakpoint that yields the largest value.

\begin{restatable}{theorem}{wpropnagentsu}
\label{thm:wprop_n_agents_u}
For any $k \in [n-1]$, let
\[
    p_k = \clamp\left(\frac{k+1}{1+\sqrt{1+\frac{(k+1)\Wcomplement_k}{kW_k}}}\right).
\]
The price of WPROP is
\[
    \max_{k \in [n-1]} \left(\frac{Wp_k(k+1-p_k)}{kW_k+p_k\Wcomplement_k}\right).
\]
\end{restatable}

As the price of WEF will turn out to be similar to that of WPROP (see \cref{sec:wef}), and WEF is a significantly stronger fairness notion, we defer the proof of \cref{thm:wprop_n_agents_u} to the appendix.

The exact characterization in \cref{thm:wprop_n_agents_u} can be simplified to obtain a more transparent asymptotic bound on the price, revealing a dependence on the distribution of weights between the two sides of the breakpoint.

\begin{restatable}{corollary}{wpropwefnagentsusimple}
\label{cor:wprop_wef_n_agents_u_simple}
The price of WPROP is
\[
    \Theta\left(\min_{k \in \{0, \dots, n-1\}}\left(k + \sqrt{\frac{\Wcomplement_k\vphantom{)}}{w_{k+1}}}\right)\right).
\]
\end{restatable}

To put this into perspective, observe that the price of WPROP is always $\Omega(\sqrt{n})$ for any weight vector.
To see this, consider any breakpoint $k \in \{0, \dots, n-1\}$.
Since $w_i \geq w_{k+1}$ for all $i\in \{k+1,\ldots,n\}$, we have $\Wcomplement_k = \sum_{i=k+1}^n w_i \geq (n-k) w_{k+1}$. 
It follows that $k + \sqrt{\overlinewithlessheight{W}_k/w_{k+1}} \geq k + \sqrt{n-k} \geq \sqrt{n}$, and therefore the price of WPROP is $\Omega(\sqrt{n})$.
This bound is asymptotically tight  when all agents have equal entitlements~\citep[Theorem 8]{CaragiannisKaKa12}.

For the upper bound, the price of WPROP is $O(n)$ regardless of the weight vector, since for $k = n-1$, we have $k + \sqrt{\overlinewithlessheight{W}_k/w_{k+1}} = n - 1 + \sqrt{w_n/w_n} = n$.
This upper bound is asymptotically tight, for example, when agent $n$ has weight at least $n^2$ and each remaining agent has weight~$1$.
In this case, for any $k \in \{0, \dots, n-2\}$, it holds that $k + \sqrt{\overlinewithlessheight{W}_k/w_{k+1}} \geq k + \sqrt{w_n/w_{n-1}} \geq n$.
Therefore, the price of WPROP can be the largest asymptotically when the agents' weights are concentrated among a small number of agents.

We next consider the price in terms of \emph{weighted} utilitarian welfare, where each agent's contribution to the social welfare is scaled by her weight. As in the unweighted case, we first obtain an exact characterization.
In this case, the characterization also depends on the sum of squares of the agents' weights.

\begin{restatable}{theorem}{wpropnagentsw}
\label{thm:wprop_n_agents_w}
For any $k \in [n-1]$, let
\[
    r_k = \clamp\left(\frac{\Wcomplement_k + w_k}{w_{k} + \sqrt{w_k^2 + \frac{w_k \Wsquared_k}{\Wcomplement_k\vphantom{\big)}} \left(1 + \frac{w_k}{\Wcomplement_k\vphantom{\big)}}\right)}}\right).
\]
The weighted price of WPROP is
\[
    \max_{k \in [n-1]} \left(\frac{Wr_k\left(\Wcomplement_k + w_{k}(1 - r_k)\right)}{\Wcomplement_k^2 + r_k\Wsquared_k}\right).
\]
\end{restatable}

\begin{proof}
We prove the lower bound here and defer the upper bound proof to the appendix.
Given any $k \in [n-1]$, we construct an instance~$\mathcal{I}_k$ with piecewise constant utility functions.
For any $j \in [n-k]$, let
\[
    \lambda_j = \frac{r_k w_{k+j}}{\Wcomplement_k} = \frac{w_{k+j}}{\sum_{i=k+1}^n w_i} \cdot r_k
\]
and $C_j = [\sum_{i=1}^{j-1} \lambda_i, \sum_{i=1}^j \lambda_i)$.
Furthermore, let $C_{n-k+1} = [\sum_{i=1}^{n-k} \lambda_i, 1]$.
Then, $C = \bigcup_{j=1}^{n-k+1} C_j$.
We now define the density functions:
\begin{itemize}
    \item For $i \in [k]$, $\mu_i(x) = 1$ for all $x\in C$.
    \item For $i \not\in [k]$, $\mu_i(x) = 1/\lambda_{i-k}$ if $x \in C_{i-k}$, and $\mu_i(x) = 0$ otherwise.
\end{itemize}
Then, $u_i(S) = \int_S \mu_i(x) \dd{x}$ for any agent $i \in N$ and piece $S$.
Denote $\len(S) = \int_S 1 \dd{x}$ for any piece $S$.
Observe that 
\[
u_i(S) = 
\begin{dcases}
    \len(S) &\text{if } i \in [k]; \\
    \frac{\len(S \cap C_{i-k})}{\lambda_{i-k}} &\text{if } i \in N \setminus [k].
\end{dcases}
\]

Let $\mathcal{A}$ be a WPROP allocation such that for any $i \in N \setminus [k]$, $A_i \subseteq C_{i-k}$.
To see that such an allocation exists, take any WPROP allocation (which exists by \cref{prop:wprop_wef_weq_satisfiable}), and transfer the piece $A_i \setminus C_{i-k}$ from each agent $i \in N \setminus [k]$ to agent $k$. 
Since we have $u_i(A_i) = \len(A_i \cap C_{i-k})/\lambda_{i-k}$ for any $i \in N \setminus [k]$, agent $i$'s utility does not decrease after the transfer, and the resulting allocation is still WPROP.

Note that $\sum_{i=1}^n \len(A_i) = \len(C) = 1$.
Then, since $A_i \subseteq C_{i-k}$ for any $i\in N\setminus [k]$,
\begin{align*}
&\sum_{i=1}^k u_i(A_i) = \sum_{i=1}^k \len(A_i) 
= 1 - \sum_{i=k+1}^n \len(A_i) \\
&\qquad= 1 - \sum_{i=k+1}^n \lambda_{i-k} u_i(A_i) 
= 1 - \sum_{i=k+1}^n \frac{r_k w_i u_i(A_i)}{\Wcomplement_k}.
\end{align*}
Equivalently,
\begin{align*}
    \sum_{i=k+1}^n w_iu_i(A_i) = \frac{\Wcomplement_k}{r_k}\left(1 - \sum_{i=1}^k u_i(A_i)\right).
\end{align*}
Hence, the weighted utilitarian welfare of the WPROP allocation~$\mathcal{A}$ is
\begin{align*}
    &\sum_{i=1}^k w_iu_i(A_i) + \sum_{i=k+1}^n w_iu_i(A_i) \\
    &\quad= \sum_{i=1}^k w_iu_i(A_i) + \frac{\Wcomplement_k}{r_k}\left(1 - \sum_{i=1}^k u_i(A_i)\right) \\
    &\quad= \frac{\Wcomplement_k}{r_k} + \sum_{i=1}^k \left(w_i - \frac{\Wcomplement_k}{r_k}\right)u_i(A_i) \\
    &\quad\leq \frac{\Wcomplement_k}{r_k} + \sum_{i=1}^k \left(w_i - \frac{\Wcomplement_k}{r_k}\right)\frac{w_i}{W} \tag{as $\Wcomplement_k \geq w_{k+1} \geq w_i$ and $r_k \leq 1$} \\
    &\quad= \frac{\Wcomplement_k}{r_k} + \sum_{i=1}^k \frac{w_i^2}{W} - \frac{\Wcomplement_k}{r_k}\sum_{i=1}^k \frac{w_i}{W} \\
    &\quad= \frac{\Wcomplement_kW}{r_kW} + \frac{\Wsquared_k}{W} - \frac{\Wcomplement_kW_k}{r_kW} \\
    &\quad= \frac{\Wcomplement_k^2}{r_kW} + \frac{\Wsquared_k}{W}. \tag{as $W-W_k = \Wcomplement_k$}
\end{align*}

On the other hand, consider an allocation where each agent $i \in N \setminus [k]$ is allocated the entire piece $C_{i-k}$ and agent $k$ is allocated the entire piece $C_{n-k+1}$.
Its weighted utilitarian welfare is $\sum_{i=k+1}^n w_i + w_k(1-r_k) = \Wcomplement_k+w_k(1-r_k)$.
Therefore, the weighted price of WPROP for instance $\mathcal{I}_k$ is at least
\begin{align*}
    \frac{\Wcomplement_k+w_k(1-r_k)}{\frac{\Wcomplement_k^2}{r_kW} + \frac{\Wsquared_k}{W}} &= \frac{Wr_k(\Wcomplement_k+w_k(1-r_k))}{\Wcomplement_k^2+r_k\Wsquared_k}.
\end{align*}
Taking the maximum over all instances $\mathcal{I}_k$ with $k \in [n-1]$ gives the required lower bound for the weighted price of WPROP.
\end{proof}

We also present a much simpler asymptotic characterization.

\begin{restatable}{corollary}{wpropwefnagentswsimple}
\label{cor:wprop_wef_n_agents_w_simple}
The weighted price of WPROP is
\[
    \Theta\left(\frac{\sum_{i=1}^n w_i}{\sqrt{\sum_{i=1}^n w_i^2}}\right).
\]
\end{restatable}

Observe that the asymptotically tight bound in \cref{cor:wprop_wef_n_agents_w_simple} equals the ratio between the $\ell_1$- and $\ell_2$-norms of the weight vector, a quantity that captures how concentrated the weights are among the agents. 
Thus, in contrast to the price with respect to unweighted utilitarian welfare, the weighted price of WPROP \emph{generally decreases} as the weights become more concentrated among a small number of agents.
Moreover, by the Cauchy--Schwarz inequality, this ratio is at most $\sqrt{n}$, so the weighted price of WPROP is always $O(\sqrt{n})$. 
Again, this bound is asymptotically tight when all agents have equal weights~\citep[Theorem 8]{CaragiannisKaKa12}.
At the other extreme, the weighted price of WPROP is asymptotically the smallest at $\Theta(1)$, for example, when $w_i = O(\sqrt{n})$ for each $i \in [n-1]$ and $w_n = \Omega(n^2)$.

%%%%%%%%%%%%%%%%%%%%%%%%%%%%%%%%%%%%%%%%%%%%%%%%%%
\section{Weighted Envy-Freeness}
\label{sec:wef}
%%%%%%%%%%%%%%%%%%%%%%%%%%%%%%%%%%%%%%%%%%%%%%%%%%
In this section, we turn to weighted envy-freeness. Since every WEF allocation is also WPROP~\citep[Corollary 3.10]{ChakrabortySS24}, imposing the stronger fairness requirement can only increase the price of fairness. 
Interestingly, under either welfare objective, we show that the prices of WEF and WPROP remain similar. 
Specifically, we prove that the two unweighted prices are always within a factor of~$3$ of each other, and moreover coincide in several natural cases. Under weighted utilitarian welfare, we establish a stronger connection: the weighted prices of WEF and WPROP coincide exactly for every weight vector.

As with WPROP, our characterization of the price of WEF considers each possible breakpoint in the assumed ordering of the agents by weight. Here, however, the resulting expression depends not only on the cumulative weight of the agents below the breakpoint, but also on the sum of square roots of their weights.

\begin{restatable}{theorem}{wefnagentsu}
\label{thm:wef_n_agents_u}
For any $k \in [n-1]$, let
\[
    q_k = \clamp\left(\frac{k+1}{1+\sqrt{1+\frac{(k+1)\Wcomplement_k}{\left(\Wsqrt_k\right)^2}}}\right).
\]
The price of WEF is
\[
    \max_{k \in [n-1]} \left(\frac{Wq_k(k+1-q_k)}{\left(\Wsqrt_k\right)^2 + q_k\Wcomplement_k} \right).
\]
\end{restatable}

To prove the upper bound, we require the following lemma.

\begin{restatable}{lemma}{wefhighutilities}
\label{lem:wef_high_utilities}
Let an instance be given.
For any allocation $\mathcal{A}^*$, there exists a WEF allocation $\mathcal{A}$ such that
\[
    \sum_{i=1}^n \frac{w_i u_i(A^*_i)}{u_i(A_i)} \leq W.
\]
\end{restatable}

Intuitively, the proof of \cref{lem:wef_high_utilities} involves constructing a set of allocations satisfying several conditions:
First, $\mathcal{A}^*$ is contained in the set.
Second, the utility profiles $(u_1(A_1), \dots,\linebreak[1] u_n(A_n))$ of the allocations $\mathcal{A}$ in the set form a convex set.
Third, there exists an allocation $\mathcal{A}$ that maximizes the weighted Nash welfare---defined as $\sum_{i=1}^n w_i \log(u_i(A_i))$---among all allocations in the set.
Such an allocation $\mathcal{A}$ is WEF and fulfills the requirement of the lemma.

To prove \cref{thm:wef_n_agents_u}, we find an upper bound for the utilitarian welfare of allocation $\mathcal{A}^*$ using the greedy solution to the \fracknapsack{} problem with capacity $W$ and $n$ items, where item $i$ has weight $w_i/u_i(A_i)$ and value $1$.
This upper bound is expressed in terms of the agents' weights $(w_i)_{i \in N}$, their utilities in the WEF allocation~$\mathcal{A}$, as well as some breakpoint $k \in [n-1]$.
Afterward, we use careful mathematical analysis to obtain the required bound.

\begin{proof}[Proof of \cref{thm:wef_n_agents_u}]
We prove the upper bound here and defer the lower bound proof to the appendix.
For the upper bound, it suffices to show that for any instance~$\mathcal{I}$ and allocation $\mathcal{A}^*$, there exists a WEF allocation~$\mathcal{A}$ such that
\begin{equation}
\label{eq:wef_n_agents_u_upper}
\frac{\sum_{i=1}^n u_i(A^*_i)}{\sum_{i=1}^n u_i(A_i)} \leq \max_{k \in [n-1]} \left(\frac{Wq_k(k+1-q_k)}{\left(\Wsqrt_k\right)^2 + q_k\Wcomplement_k} \right).
\end{equation}
Henceforth, let the instance $\mathcal{I}$ and allocation $\mathcal{A}^*$ be fixed arbitrarily.
Let $\mathcal{A}$ be a WEF allocation satisfying the condition in \cref{lem:wef_high_utilities}.

Suppose first that $\flatfrac{\left(\sum_{i=1}^n u_i(A^*_i)\right)}{\left(\sum_{i=1}^n u_i(A_i)\right)} \leq 1$.
Note that when $k = 1$,
\begin{align*}
    q_1 = \frac{2}{1 + \sqrt{1 + 2\sum_{i=2}^n w_i}} = \frac{2}{1 + \sqrt{2W-1}} \leq 1,
\end{align*}
and thus
\begin{align*}
    Wq_1 = \frac{2W}{1 + \sqrt{2W-1}} \geq \frac{2W}{1 + (2W-1)} = 1.
\end{align*}
Consequently,
\[
    \frac{Wq_1(2-q_1)}{\left(\Wsqrt_1\right)^2 + q_1\Wcomplement_1}
    = \frac{Wq_1(2-q_1)}{1 + Wq_1 -  q_1}
    = \frac{2-q_1}{\frac{1-q_1}{Wq_1}+1}
    \geq 1 \geq \frac{\sum_{i=1}^n u_i(A^*_i)}{\sum_{i=1}^n u_i(A_i)},
\]
thereby proving \eqref{eq:wef_n_agents_u_upper}.
For the rest of the proof, we assume that
\begin{equation}
\label{eq:wef_n_agents_u_upper_price>1}
    \frac{\sum_{i=1}^n u_i(A^*_i)}{\sum_{i=1}^n u_i(A_i)} > 1.
\end{equation}

Define a set
\begin{alignat*}{2}
    X = \Biggl\{&(x_1, \dots, x_n, y_1, \dots, y_n) \in \R^{2n} : \sum_{i=1}^n \frac{w_ix_i}{y_i} \leq W, \\
    &0 \leq x_i \leq 1 \text{ for all } i \in N, \text{ and } 
    \frac{w_i}{W} \leq y_i \leq 1 \text{ for all } i \in N & \Biggr\}.
\end{alignat*}
Note that $X$ is closed and bounded.
Hence, we can define
\begin{align*}
    (b_1, \dots, b_n, c_1, \dots, c_n) \in \argmax_{(x_1, \dots, x_n, y_1, \dots, y_n) \in X} \, \frac{\sum_{i=1}^n  x_i}{\sum_{i=1}^n  y_i}.
\end{align*}
Observe also that $(u_1(A^*_1), \dots, u_n(A^*_n), u_1(A_1), \dots, u_n(A_n)) \in X$ by \cref{lem:wef_high_utilities} and the fact that $\mathcal{A}$ satisfies WEF and therefore WPROP.
Thus,
\begin{equation}
\label{eq:wef_n_agents_u_upper_price}
    \frac{\sum_{i=1}^n u_i(A^*_i)}{\sum_{i=1}^n u_i(A_i)} \leq \frac{\sum_{i=1}^n b_i}{\sum_{i=1}^n c_i}.
\end{equation}

We claim that we may assume without loss of generality that
\begin{equation}
\label{eq:wef_n_agents_u_upper_sorted}
    \frac{w_1}{c_1} \leq \frac{w_2}{c_2} \leq \dots \leq \frac{w_n}{c_n}.
\end{equation}
Suppose that \eqref{eq:wef_n_agents_u_upper_sorted} does not hold.
Then, there exists some $i \in [n-1]$ such that $w_i/c_i > w_{i+1}/c_{i+1}$.
For each $j \in N$, define
\begin{align*}
    b'_j =
    \begin{dcases}
        b_{i+1} &\text{if $j = i$;} \\
        b_i &\text{if $j = i+1$;} \\
        b_j &\text{otherwise;} \\
    \end{dcases}
    \quad\!\text{and}\quad\!
    c'_j =
    \begin{dcases}
        w_ic_{i+1}/w_{i+1} &\text{if $j = i$;} \\
        w_{i+1}c_i/w_i &\text{if $j = i+1$;} \\
        c_j &\text{otherwise.} \\
    \end{dcases}
\end{align*}
We show in the next two paragraphs that
\begin{equation}
\label{eq:wef_n_agents_u_upper_swap_sort}
    \frac{\sum_{j=1}^n b'_j}{\sum_{j=1}^n c'_j} = \frac{\sum_{j=1}^n b_j}{\sum_{j=1}^n c_j}.
\end{equation}

To prove that the left expression in \eqref{eq:wef_n_agents_u_upper_swap_sort} is at least the right expression, observe that
\begin{align*}
    &(c'_i + c'_{i+1}) - (c_i + c_{i+1}) \\
    &\qquad= \left(w_i\cdot\frac{c_{i+1}}{w_{i+1}} + w_{i+1}\cdot\frac{c_i}{w_i}\right) - \left(w_i\cdot\frac{c_i}{w_i} + w_{i+1}\cdot\frac{c_{i+1}}{w_{i+1}}\right) \\
    &\qquad= w_i\left(\frac{c_{i+1}}{w_{i+1}} - \frac{c_i}{w_i}\right) - w_{i+1}\left(\frac{c_{i+1}}{w_{i+1}} - \frac{c_i}{w_i}\right) \\
    &\qquad= (w_i - w_{i+1})\left(\frac{c_{i+1}}{w_{i+1}} - \frac{c_i}{w_i}\right) \\
    &\qquad\leq 0. \tag{since $w_i \leq w_{i+1}$ and $c_{i+1}/w_{i+1} > c_i/w_i$}
\end{align*}
Equivalently,
\[
    \sum_{j=1}^n c'_j = \sum_{j=1}^n c_j - (c_i + c_{i+1}) + (c'_i + c'_{i+1}) \leq \sum_{j=1}^n c_j.
\]
Moreover, note that $\sum_{j=1}^n b'_j = \sum_{j=1}^n b_j$.

To prove that the left expression in \eqref{eq:wef_n_agents_u_upper_swap_sort} is at most the right expression, we show that $(b'_1, \dots, b'_n, c'_1, \dots, c'_n) \in X$.
For the first condition of~$X$, observe that
\[
    \frac{w_ib'_i}{c'_i} + \frac{w_{i+1}b'_{i+1}}{c'_{i+1}}
    = \frac{w_{i+1}b_{i+1}}{c_{i+1}} + \frac{w_ib_i}{c_i}.
\]
Hence,
\[
    \sum_{j=1}^n \frac{w_jb'_j}{c'_j} = \sum_{j=1}^n \frac{w_jb_j}{c_j} \leq W.
\]
Clearly, $0 \leq b'_i \leq 1$ for all $i \in N$, so the second condition is satisfied.
For the third condition, note that $c'_i/w_i = c_{i+1}/w_{i+1} \geq 1/W$, and similarly, $c'_{i+1}/w_{i+1} = c_i/w_i \geq 1/W$.
Furthermore, we have $c'_i = w_ic_{i+1}/w_{i+1} \leq c_{i+1} \leq 1$ since $w_i \leq w_{i+1}$, and $c'_{i+1} = w_{i+1}c_i/w_i < c_{i+1} \leq 1$ by definition of $i$.
Hence, $w_j/W \leq c'_j \leq 1$ for all $j \in N$.
It follows that $(b'_1, \dots, b'_n, c'_1, \dots, c'_n) \in X$, proving \eqref{eq:wef_n_agents_u_upper_swap_sort}.

Therefore, if any of the inequalities in \eqref{eq:wef_n_agents_u_upper_sorted} is violated, we can replace $(b_1, \dots, b_n, c_1, \dots, c_n)$ with $(b'_1, \dots, b'_n, c'_1, \dots, c'_n)$.
Note that this replaces $w_i/c_i$ with $w_i/c'_i = w_{i+1}/c_{i+1}$ and replaces $w_{i+1}/c_{i+1}$ with $w_{i+1}/c'_{i+1} = w_i/c_i$.
Since one can sort the list $w_1/c_1,\linebreak[1] \dots, w_n/c_n$ by performing finitely many swaps (e.g., using bubble sort), we can choose $(b_1, \dots, b_n, c_1, \dots, c_n) \in X$ maximizing $\sum_{j=1}^n b_j/\sum_{j=1}^n c_j$ such that \eqref{eq:wef_n_agents_u_upper_sorted} holds.

Next, we show that there exists some $k \in [n-1]$ such that
\begin{equation}
\label{eq:wef_n_agents_u_upper_knapsack}
    \sum_{i=1}^n b_i = k + \frac{c_{k+1}}{w_{k+1}}\left(W - \sum_{i=1}^k \frac{w_i}{c_i}\right).
\end{equation}
To this end, consider the \fracknapsack{} problem with capacity~$W$ and $n$ items, where item $i$ has weight $w_i/c_i$ and value~$1$.
By \eqref{eq:wef_n_agents_u_upper_sorted} and letting
$k = \max \left\{i \in N : \sum_{j=1}^i w_j/c_j \leq W\right\}$,
a greedy solution to the \fracknapsack{} instance is given~by
\[
    z_{i} =
    \begin{dcases}
        1  &\text{if $i \leq k$;} \\
        \frac{c_{k+1}}{w_{k+1}}\left(W - \sum_{j=1}^k \frac{w_j}{c_j}\right) &\text{if $i=k+1$;} \\
        0 &\text{otherwise.}
    \end{dcases}
\]
We claim that $k \leq n-1$.
Indeed, otherwise it holds that $\sum_{i=1}^n w_i/c_i \leq W$.
Since $c_i \leq 1$ for each $i \in N$, we have $\sum_{i=1}^n w_i/c_i \geq \sum_{i=1}^n w_i = W$.
Hence, $\sum_{i=1}^n w_i/c_i = W$, and $c_i = 1$ for each $i \in N$.
Subsequently, $\sum_{i=1}^n c_i = n$ and $\flatfrac{\left(\sum_{i=1}^n b_i\right)}{\left(\sum_{i=1}^n c_i\right)} \leq n/n = 1$.
However, this contradicts the fact that $\flatfrac{\left(\sum_{i=1}^n b_i\right)}{\left(\sum_{i=1}^n c_i\right)} > 1$ by \eqref{eq:wef_n_agents_u_upper_price>1} and \eqref{eq:wef_n_agents_u_upper_price}.
Thus, we must have $k \leq n-1$.
This means that the maximum total value in the \fracknapsack{} problem is
\begin{equation}
\label{eq:wef_n_agents_u_upper_knapsack_value}
    \sum_{i=1}^n z_i = k + \frac{c_{k+1}}{w_{k+1}}\left(W - \sum_{i=1}^k \frac{w_i}{c_i}\right).
\end{equation}
Note that $\sum_{i=1}^n b_i \leq \sum_{i=1}^n z_i$ since it is possible to include a $b_i \in [0, 1]$ fraction of each item $i \in N$ without exceeding the knapsack's capacity by the choice of $(b_1, \dots, b_n)$.
On the other hand, $(z_1, \dots, z_n, c_1, \dots, c_n) \in X$, and so we have $\flatfrac{\left(\sum_{i=1}^n b_i\right)}{\left(\sum_{i=1}^n c_i\right)} \geq \flatfrac{\left(\sum_{i=1}^n z_i\right)}{\left(\sum_{i=1}^n c_i\right)}$, or equivalently, $\sum_{i=1}^n b_i \geq \sum_{i=1}^n z_i$.
Thus, it holds that $\sum_{i=1}^n b_i = \sum_{i=1}^n z_i$.
Together with \eqref{eq:wef_n_agents_u_upper_knapsack_value}, this establishes \eqref{eq:wef_n_agents_u_upper_knapsack}.
Therefore, without loss of generality, we can assume that
\begin{equation}
\label{eq:wef_n_agents_u_upper_bz}
    (b_1, \dots, b_n) = (z_1, \dots, z_n).
\end{equation}

For the next step, we claim that
\begin{equation}
\label{eq:wef_n_agents_u_upper_c}
    \sum_{i=1}^n c_i = \sum_{i=1}^{k+1} c_i + \sum_{i=k+2}^n \frac{w_i}{W}. 
\end{equation}
The fact that the left expression is at least the right expression follows directly from the choice of $(c_1, \dots, c_n)$.
For the other direction of inequality, observe that since $z_i = 0$ when $i \geq k+2$,
\[
    \sum_{i=1}^{k+1} \frac{w_iz_i}{c_i} + \sum_{i=k+2}^n \frac{w_iz_i}{w_i/W}
    = \sum_{i=1}^{k+1} \frac{w_iz_i}{c_i}
    =\sum_{i=1}^n \frac{w_iz_i}{c_i} = W,
\]
where the last equality follows from the formula of~$z_i$.
As a result,
\[
    \left(z_1, \dots, z_n, c_1, \dots, c_{k+1}, \frac{w_{k+2}}{W}, \dots, \frac{w_n}{W}\right) \in X.
\]
By the definition of~$(b_1,\dots,b_n,c_1,\dots,c_n)$ and \eqref{eq:wef_n_agents_u_upper_bz},
\[
    \frac{\sum_{i=1}^n z_i}{\sum_{i=1}^{k+1} c_i + \sum_{i=k+2}^n \frac{w_i}{W}}
    \leq  \frac{\sum_{i=1}^n b_i}{\sum_{i=1}^n c_i}
    = \frac{\sum_{i=1}^n z_i}{\sum_{i=1}^n c_i},
\]
thereby proving \eqref{eq:wef_n_agents_u_upper_c}.

Now, by \eqref{eq:wef_n_agents_u_upper_knapsack} and \eqref{eq:wef_n_agents_u_upper_c}, we have
\begin{align*}
    \frac{\sum_{i=1}^n b_i}{\sum_{i=1}^n c_i}
    &= \frac{1}{\sum_{i=1}^{k+1} c_i + \sum_{i=k+2}^n \frac{w_i}{W}}\left(k + \frac{c_{k+1}}{w_{k+1}}\left(W - \sum_{i=1}^k \frac{w_i}{c_i}\right)\right).
\end{align*}
Letting
\[
    \beta = \sum_{i=1}^k c_i + \sum_{i=k+2}^n \frac{w_i}{W}
    \quad\text{and}\quad 
    \gamma = \frac{1}{w_{k+1}}\left(W - \sum_{i=1}^k \frac{w_i}{c_i}\right),
\]
we get
\begin{align*}
    \frac{\sum_{i=1}^n b_i}{\sum_{i=1}^n c_i} = \frac{k + \gamma c_{k+1}}{\beta + c_{k+1}}
    &= \gamma + \frac{k - \beta\gamma}{\beta + c_{k+1}}.
\end{align*}

Assume for contradiction that $k < \beta\gamma$.
Suppose first that $c_{k+1} < 1$, and let  $\gamma' = \min\{1, \gamma\}$.
Since we also have $c_{k+1} = z_{k+1}/\gamma  < 1/\gamma$, it holds that  $c_{k+1} < \gamma'/\gamma$.
This implies that
\[
    \frac{\sum_{i=1}^n b_i}{\sum_{i=1}^n c_i} 
    < \gamma + \frac{k-\beta\gamma}{\beta+\gamma'/\gamma} 
    = \frac{k+\gamma'}{\beta+\gamma'/\gamma}
    = \frac{\sum_{i \in N \setminus \{k+1\}} z_i + \gamma'}{\sum_{i \in N \setminus \{k+1\}} c_i + \gamma'/\gamma}.
\]
Thus, $(z_1, \dots, z_k, \gamma', z_{k+2}, \dots, z_n, c_1, \dots, c_k, \gamma'/\gamma, c_{k+2}, \dots, c_n) \not\in X$.
Since $0 \leq \gamma' \leq 1$ and $w_{k+1}/W \leq c_{k+1} < \gamma'/\gamma \leq 1$, we have the chain of implications
\begin{align*}
 &&\sum_{i \in N \setminus \{k+1\}} \frac{w_iz_i}{c_i} + w_{k+1}\gamma &> W \\
 &\Rightarrow&\sum_{i=1}^k \frac{w_i}{c_i} + W - \sum_{i=1}^k \frac{w_i}{c_i} &> W \tag{by definition of $z_i$ and $\gamma$} \\
 &\Rightarrow& W &> W,
\end{align*}
a contradiction.
Next, suppose that $c_{k+1} = 1$.
Then, $\gamma = z_{k+1} < 1$ by definition of $k$, and we have the chain of implications
\begin{alignat*}{2}
    &&\sum_{i=1}^{k+1} \frac{w_i}{c_i} &> W \\
    &\Rightarrow\quad& \sum_{i=1}^{k+1} \left(\frac{w_i}{c_i}-w_i\right) &> \sum_{i=k+2}^n w_i \tag{since $W = \sum_{i=1}^n w_i$} \\
    &\Rightarrow& \sum_{i=1}^{k+1} \frac{w_i}{c_i}\left(1-c_i\right) &> \sum_{i=k+2}^n w_i \\
    &\Rightarrow& \sum_{i=1}^{k+1} W(1-c_i) &> \sum_{i=k+2}^n w_i \tag{since $c_i \geq w_i/W$} \\
    &\Rightarrow& \sum_{i=1}^{k+1} (1-c_i) &> \sum_{i=k+2}^n \frac{w_i}{W} \\
    &\Rightarrow& k+1-c_{k+1} &> \sum_{i=1}^k c_i + \sum_{i=k+2}^n \frac{w_i}{W} \\
    &\Rightarrow& k &> \beta. \tag{since $c_{k+1} = 1$ and by definition of $\beta$}
\end{alignat*}
Therefore, $\beta\gamma < k$, contradicting our earlier assumption.
Hence, $k \geq \beta\gamma$.
It follows that
\begin{equation}
\label{eq:wef_n_agents_u_upper_w_{k+1}/W}
    \frac{\sum_{i=1}^n b_i}{\sum_{i=1}^n c_i} \leq \gamma + \frac{k - \beta\gamma}{\beta + w_{k+1}/W}
    = \frac{k + 1 - \frac{1}{W}\sum_{i=1}^k \frac{w_i}{c_i}}{\sum_{i=1}^k c_i + \sum_{i=k+1}^n \frac{w_i}{W}}.
\end{equation}

Finally, by the Cauchy--Schwarz inequality, 
\[
    \left(\Wsqrt_k\right)^2 = \left(\sum_{i=1}^k \sqrt{w_i}\right)^2 = \left(\sum_{i=1}^k \sqrt{c_i} \cdot \sqrt{\frac{w_i}{c_i}}\right)^2
    \leq \left(\sum_{i=1}^k c_i\right)\left(\sum_{i=1}^k \frac{w_i}{c_i}\right),
\]
or equivalently,
\[
    \sum_{i=1}^k c_i \geq \frac{\left(\Wsqrt_k\right)^2}{\sum_{i=1}^k w_i/c_i}.
\]
Combining this with \eqref{eq:wef_n_agents_u_upper_w_{k+1}/W}, we get
\begin{equation*}
    \frac{\sum_{i=1}^n b_i}{\sum_{i=1}^n c_i} \leq \frac{k + 1 - \frac{1}{W}\sum_{i=1}^k \frac{w_i}{c_i}}{\frac{\left(\Wsqrt_k\right)^2}{\sum_{i=1}^k w_i/c_i} + \sum_{i=k+1}^n \frac{w_i}{W}}.
\end{equation*}
Let $\tau = (1/W)\sum_{i=1}^k w_i/c_i$; note that $\tau \le 1$ by the choice of~$k$.
Then,
\begin{align*}
    \frac{\sum_{i=1}^n b_i}{\sum_{i=1}^n c_i}
    &\leq \frac{W\tau(k+1-\tau)}{\left(\Wsqrt_k\right)^2 + \Wcomplement_k\tau}
    \leq \frac{Wq_k(k+1-q_k)}{\left(\Wsqrt_k\right)^2 + \Wcomplement_kq_k} \tag{by \cref{lem:wef_n_agents_u_g_k}}.
\end{align*}
Together with \eqref{eq:wef_n_agents_u_upper_price} and $k \in [n-1]$, this establishes \eqref{eq:wef_n_agents_u_upper}.
\end{proof}

Observe that the prices of WPROP and WEF (\cref{thm:wprop_n_agents_u,thm:wef_n_agents_u}) coincide exactly if $kW_k = \big(\Wsqrt_k\big)^2$ for the (same) maximizing $k$. 
For instance, this is true if $w_1 = \dots = w_{n-1} = 1$, in which case $kW_k = k^2 = \big(\Wsqrt_k\big)^2$ for all $k \in [n-1]$.
Therefore, we have the following corollary.

\begin{restatable}{corollary}{wefwproptightcond}
\label{cor:wef_wprop_tight_cond}
If at least $n-1$ agents have the minimum weight, then the price of WEF is equal to the price of WPROP.
\end{restatable}

The sufficient condition in \Cref{cor:wef_wprop_tight_cond} is always satisfied when $n = 2$ or all agents have the same weight.
Hence, the prices of WEF and WPROP coincide in these cases.
Beyond that, the two prices may not be equal, but they remain within a constant factor of each other: imposing WEF instead of WPROP increases the price by at most a factor of $3$. 
Consequently, the asymptotic characterization obtained for WPROP (\cref{cor:wprop_wef_n_agents_u_simple}) carries over to WEF.

\begin{restatable}{corollary}{wpropwefnagentsuasympequal}
\label{cor:wprop_wef_n_agents_u_asymp_equal}
The price of WEF is at most $3$ times the price of WPROP.
\end{restatable}

With respect to weighted utilitarian welfare, we show that the weighted prices of WEF and WPROP coincide exactly for every weight vector (cf.~\cref{thm:wprop_n_agents_w}).

\begin{restatable}{corollary}{wpropwefnagentswasympequal}
\label{cor:wprop_wef_n_agents_w_asymp_equal}
The weighted price of WEF is always equal to the weighted price of WPROP.
\end{restatable}

%%%%%%%%%%%%%%%%%%%%%%%%%%%%%%%%%%%%%%%%%%%%%%%%%%
\section{Weighted Equitability}
\label{sec:weq}
%%%%%%%%%%%%%%%%%%%%%%%%%%%%%%%%%%%%%%%%%%%%%%%%%%
In this section, we consider weighted equitability, and determine its price with respect to both utilitarian and weighted utilitarian welfare.
We show that, in contrast to WPROP and WEF, weighted equitability can impose a substantially larger efficiency loss.
Specifically, under utilitarian welfare, the price of WEQ is always linear in the number of agents, regardless of the weight vector.
On the other hand, the weighted price is, up to a constant factor, the square of the common weighted price of WPROP and WEF.

We begin with an exact characterization of the price of WEQ with respect to unweighted utilitarian welfare.
As with WPROP and WEF, the price depends on the optimal breakpoint between agents with low and high weights, as well as the cumulative weight of the high-weight agents.

\begin{restatable}{theorem}{weqnagentsu}
\label{thm:weq_n_agents_u}
For any $k \in [n-1]$, let 
\[
s_k = \clamp\left(\frac{k+1}{2} - \frac{\Wcomplement_k}{2w_k}\right).
\]
The price of WEQ is
\[
\max_{k \in [n-1]} \frac{(k+1-s_k)(s_kw_k + \Wcomplement_k)}{W}.
\]
\end{restatable}

To prove the upper bound, we require the following lemma.

\begin{restatable}{lemma}{weqcharacter}
\label{lem:weq_character}
For any allocation $\mathcal{A}^*$, there exists a WEQ allocation~$\mathcal{A}$ and real numbers $y_1, \ldots, y_n \in [0, 1]$ such that
\[
    \sum_{i=1}^n y_i u_i(A^*_i) \le \sum_{i=1}^n y_i u_i(A_i) = 1.
\]
\end{restatable}

The proof of \cref{lem:weq_character} is deferred to the appendix.
Intuitively, it involves constructing a set of (possibly incomplete) allocations satisfying several conditions:
First, $\mathcal{A}^*$ is contained in the set.
Second, the utility profiles $(u_1(A_1), \dots,\linebreak[1] u_n(A_n))$ of the allocations $\mathcal{A}$ in the set form a convex set.
Third, there exists a (complete) WEQ allocation $\mathcal{A}$ that maximizes the utilitarian welfare among all WEQ allocations in the set.
Fixing such an allocation $\mathcal{A}$ and applying the supporting hyperplane theorem on the set of utility profiles yields the required real numbers $y_1, \dots, y_n$.

We are ready for the upper bound proof of \cref{thm:weq_n_agents_u}.

\begin{proof}[Proof of \cref{thm:weq_n_agents_u}]
We prove the upper bound here and defer the lower bound proof to the appendix.
For any $k \in [n-1]$, define a function $\psi_k : \R \to \R$ such that for any $x \in \R$,
\[
    \psi_k(x) = (k+1-x)(xw_k + \Wcomplement_k).
\]
It suffices to show that for any instance $\mathcal{I}$ and any allocation $\mathcal{A}^*$ of this instance, there exists a WEQ allocation $\mathcal{A}$ for the same instance such that
\begin{equation}
\label{eq:weq_n_agents_u_upper}
\frac{\sum_{i=1}^n u_i(A^*_i)}{\sum_{i=1}^n u_i(A_i)} \leq \max_{k \in [n-1]} \frac{\psi_k(s_k)}{W}.
\end{equation}
Henceforth, let the instance $\mathcal{I}$ and allocation $\mathcal{A}^*$ be fixed arbitrarily.

We begin by proving that for any $k \in [n-1]$,
\begin{equation}
\label{eq:weq_n_agents_u_upper_psi}
    \psi_k(x) \leq \psi_k(s_k) \quad \forall x \in [0, 1].
\end{equation}
Taking the derivative of $\psi_k$, we have
\begin{align*}
    \psi_k'(x) &= w_k(k+1-2x) - \Wcomplement_k.
\end{align*}
Thus, $\psi_k'(x) = 0$ if and only if $x = x_0$, where
\begin{align*}
    x_0 = \frac{1}{2}\left(k + 1 - \frac{\Wcomplement_k}{w_k}\right).
\end{align*}
Moreover, $\psi_k'(x) \geq 0$ if and only if $x \leq x_0$.
Since $s_k = \clamp(x_0) = \max\{0, \min\{1, x_0\}\}$, we have that \eqref{eq:weq_n_agents_u_upper_psi} holds.

By \cref{lem:weq_character}, there exists a WEQ allocation $\mathcal{A}$ and $y_1, \ldots, y_n \in [0, 1]$ such that
\begin{equation*}
    \sum_{i=1}^n y_i u_i(A^*_i) \le \sum_{i=1}^n y_i u_i(A_i) = 1.
\end{equation*}
If $y_1 = \dots = y_n = 1$, then 
\[
    \frac{\sum_{i=1}^n u_i(A^*_i)}{\sum_{i=1}^n u_i(A_i)} \le 1.
\]
On the other hand, observe that when $k = 1$, \eqref{eq:weq_n_agents_u_upper_psi} implies that
\[
    \psi_1(s_1) \geq \psi_1(1) = w_1 + \Wcomplement_1 = W.
\]
Hence,
\[
    \max_{k \in [n-1]} \frac{\psi_k(s_k)}{W} \geq 1 \geq \frac{\sum_{i=1}^n u_i(A^*_i)}{\sum_{i=1}^n u_i(A_i)},
\]
proving \eqref{eq:weq_n_agents_u_upper}.
We therefore assume for the rest of this proof that there exists $i \in N$ such that $y_i < 1$.

By definition of WEQ, there exists a constant $c \geq 0$ such that $u_i(A_i) = cw_i$ for each $i \in N$.
Furthermore, we have
\begin{equation}
\label{eq:weq_n_agents_u_upper_muw}
\begin{aligned}
    \sum_{i=1}^n u_i(A^*_i) &= \sum_{i=1}^n y_iu_i(A^*_i) + \sum_{i=1}^n (1-y_i)u_i(A^*_i) \\
    &\le 1 + \sum_{i=1}^n (1-y_i) \\
    &= n+1 - \sum_{i=1}^n y_i \\
    &= \left(n+1 - \sum_{i=1}^n y_i\right)\left(\sum_{i=1}^n cy_iw_i\right).
\end{aligned}
\end{equation}

To find an upper bound for this expression, consider the \fracknapsack{} problem with capacity~$\sum_{i=1}^n y_i$ and $n$ items, where the $i$-th item has weight~$1$ and value~$w_i$.
Letting $k' = \lfloor \sum_{i=1}^n y_i \rfloor$, 
a greedy solution to the \fracknapsack{} instance is given~by
\[
    z_i =
    \begin{dcases}
        1  &\text{if $i > n-k'$;} \\
        \sum_{i=1}^n y_i - k' &\text{if $i=n-k'$;} \\
        0 &\text{otherwise.}
    \end{dcases}
\]
Note that $n-k' \geq 1$ since $k' < n$ by the assumption that there exists $i \in N$ with $y_i < 1$.
Observe also that we can add a $y_i$ fraction of each item $i$ without exceeding the knapsack's capacity.
Hence, $\sum_{i=1}^n y_iw_i \le \sum_{i=1}^n z_iw_i$.
From \eqref{eq:weq_n_agents_u_upper_muw}, we have
\begin{align*}
    \sum_{i=1}^n u_i(A^*_i)
    &\leq c\left(n+1 - \sum_{i=1}^n z_i\right)\left(\sum_{i=1}^n z_iw_i\right) \\
    &\leq c(n+1-(k'+z_{n-k'}))\left(\sum_{i=n-k'+1}^n w_i + z_{n-k'}w_{n-k'}\right).
\end{align*}
Let $k = n-k'$.
Then,
\begin{align*}
    \sum_{i=1}^n u_i(A^*_i) \leq c(k+1-z_k)(\Wcomplement_k + z_kw_k)
    = c\psi_k(z_k) \le c\psi_k(s_k),
\end{align*}
where the last inequality follows from \eqref{eq:weq_n_agents_u_upper_psi}.

Recall that $u_i(A_i) = cw_i$ for all $i \in N$.
Hence, $\sum_{i=1}^n u_i(A_i) = c\sum_{i=1}^n w_i \linebreak[1]= cW$, and therefore
\[
    \frac{\sum_{i=1}^n u_i(A^*_i)}{\sum_{i=1}^n u_i(A_i)} \le \frac{c\psi_k(s_k)}{cW} = \frac{\psi_k(s_k)}{W}.
\]
To complete the proof, note that $\sum_{i=1}^n y_i \geq \sum_{i=1}^n y_iu_i(A_i) = 1$, and so $k = n - k' = n - \lfloor \sum_{i=1}^n y_i \rfloor \leq n-1$.
This establishes \eqref{eq:weq_n_agents_u_upper}.
\end{proof}

We next provide an asymptotic bound for the price of WEQ, and demonstrate that the price is linear in the number of agents, regardless of the weight vector.
This is in contrast to the price of WPROP or WEF, which can be as low as $\Theta(\sqrt{n})$ when the weight distribution is sufficiently balanced.

\begin{restatable}{corollary}{weqnagentsusimple}
\label{thm:weq_n_agents_u_simple}
For any $(w_i)_{i\in N}$, the price of WEQ is $\Theta(n)$.
\end{restatable}

We turn to the price with respect to weighted utilitarian welfare.
Here, we consider all possible ways of partitioning the agents into two sets $Q$ and $N \setminus Q$, without requiring the agents in each set to be consecutively ranked in terms of their weights.

\begin{restatable}{theorem}{weqnagentsw}
\label{thm:weq_n_agents_w}
For any non-empty set $Q \subseteq [n-1]$, let
\[
t_Q = \clamp\left( \frac{1}{2} + \frac{W_Q}{2w_n} - \frac{\Wcomplement_Q}{2w_{\max Q}} \right).
\]
The weighted price of WEQ is
\[
\max_{Q \in 2^{[n-1]} \setminus \{\varnothing\}} \frac{(W_Q + (1-t_Q)w_n)(t_Q w_{\max Q} + \Wcomplement_Q)}{\Wsquared}.
\]
\end{restatable}

Interestingly, the weighted price of WEQ is, up to a constant factor, the square of the weighted price of WPROP or WEF.
In particular, the weighted price of WEQ ranges from $\Theta(n)$ when all the weights are equal, to $\Theta(1)$ when they are concentrated among a small number of agents.

\begin{restatable}{corollary}{weqnagentswsimple}
\label{cor:weq_n_agents_w_simple}
The weighted price of WEQ is
\[
    \Theta\left(\frac{\left(\sum_{i=1}^n w_i\right)^2}{\sum_{i=1}^n w_i^2}\right).
\]
\end{restatable}

%%%%%%%%%%%%%%%%%%%%%%%%%%%%%%%%%%%%%%%%%%%%%%%%%%
\section{Conclusion}
%%%%%%%%%%%%%%%%%%%%%%%%%%%%%%%%%%%%%%%%%%%%%%%%%%
In this paper, we have investigated the price of fairness in cake cutting with heterogeneous entitlements using three fundamental weighted fairness notions: weighted proportionality (WPROP), weighted envy-freeness (WEF), and weighted equitability (WEQ). 
For each notion, we determined its exact price with respect to both standard utilitarian welfare and its weighted counterpart.
In particular, the prices of WPROP and WEF are within a factor of~$3$ of each other under the former welfare objective and identical under the latter.
By contrast, WEQ can impose a considerably higher efficiency loss: under utilitarian welfare, its price is linear in the number of agents regardless of the weights, while under weighted utilitarian welfare, it is within a constant factor of the square of the corresponding weighted price of WPROP and WEF.

Several avenues remain for future work.
First, it would be interesting to study the price of weighted fairness for \emph{indivisible} goods or divisible \emph{chores}.
Indivisibility, in particular, can complicate the analysis: even for two agents with the same entitlement, finding the price of ``envy-freeness up to one good'' for indivisible goods \citep[Theorem~3.1]{LiLiLu24} is significantly more involved than finding the price of envy-freeness for cake cutting \citep[Theorem~9]{CaragiannisKaKa12}.
Another natural direction is to add constraints on the admissible allocations~\citep{Suksompong21}, such as requiring agents to receive cake of length proportional to their weights.
Finally, one could move beyond worst-case analysis by examining the average-case welfare loss under random utilities.

%%%%%%%%%%%%%%%%%%%%%%%%%%%%%%%%%%%%%%%%%%%%%%%%%%%%%%%%%%%%%%%%%%%%%%%%

%%% The acknowledgments section is defined using the "acks" environment
%%% (rather than an unnumbered section). The use of this environment 
%%% ensures the proper identification of the section in the article 
%%% metadata as well as the consistent spelling of the heading.

\begin{acks}
This research/project is supported by the National Research Foundation, Singapore under its AI Singapore Programme (AISG Award No: AISG3-PhD-2026-08-075), by the Ministry of Education, Singapore, under the Academic Research Fund Tier 1 (FY 2026) grant number 251RES2604, and by an NUS Start-up Grant.
We would like to thank the anonymous reviewers for their valuable feedback.
\end{acks}

%%%%%%%%%%%%%%%%%%%%%%%%%%%%%%%%%%%%%%%%%%%%%%%%%%%%%%%%%%%%%%%%%%%%%%%%

%%% The next two lines define, first, the bibliography style to be 
%%% applied, and, second, the bibliography file to be used.

\bibliographystyle{ACM-Reference-Format} 
\bibliography{main-arxiv.bib}

%%%%%%%%%%%%%%%%%%%%%%%%%%%%%%%%%%%%%%%%%%%%%%%%%%%%%%%%%%%%%%%%%%%%%%%%

\appendix

\section{Omitted Lemmas}

We state the well-known result of \citet{StromquistWo85} in the following theorem.\footnote{Note that our definition of a utility function differs slightly from the paper of \citet{StromquistWo85}.
In particular, they assumed that each utility function is non-atomic, countably additive, normalized, and defined on all Borel subsets of $C = [0, 1]$.
Nevertheless, the two definitions are practically equivalent since each normalized utility function that is divisible, finitely additive, and defined on all finite unions of intervals of $C$ can be uniquely extended to a normalized utility function that is non-atomic, countably additive, and defined on all Borel subsets of $C$; this follows from the Hahn--Kolmogorov extension theorem (see, e.g., Theorem 1.7.9 of \citet{Tao11}).
Conversely, a utility function as defined by \citet{StromquistWo85} is a valid utility function in our model.}

\begin{theorem}[\citet{StromquistWo85}]
\label{thm:stromquist_woodall}
Let an instance be given. 
For any $\lambda \in [0, 1]$, there exists a piece $S$ (which is a union of at most $n$ intervals) such that $u_i(S) = \lambda$ for all $i \in N$.
\end{theorem}

In many of our proofs, we require that for any piece $T$ (which may be a union of multiple disjoint intervals), there exists a piece $S$ which is valued at a $\lambda$ fraction of $T$ by every agent (\cref{lem:stromquist_woodall}).
It turns out that this result follows from \cref{thm:stromquist_woodall}.

\begin{restatable}{lemma}{stromquistwoodall}
\label{lem:stromquist_woodall}
Let an instance be given.
For any piece $T$ and $\lambda \in [0, 1]$, there exists a piece $S \subseteq T$ such that $u_i(S) = \lambda u_i(T)$ for all $i \in N$.
\end{restatable}

\begin{proof}
Let $N^T$ be the set of agents~$i \in N$ with $u_i(T) > 0$.
If $|N^T| = 0$, then the claim trivially holds.
We can now assume that $|N^T| \geq 1$.
We construct another instance~$\mathcal{I}^T$ with the cake $C$, the set of agents $N$, and the utility function $u^T_i$ for each $i \in N$ defined as follows:
For any $i \in N^T$ and any piece $S'$,
\[
    u^T_i(S') = \frac{u_i(S' \cap T)}{u_i(T)}.
\]
Moreover, for any $i \in N \setminus N^T$, let $u_i^T = u_j^T$ for some $j \in N^T$.
To show that $\mathcal{I}^T$ is a valid instance, it suffices to prove that $u^T_i$ is normalized, additive, and divisible for each $i \in N^T$.

Let $i \in N^T$ be fixed arbitrarily.
Clearly, $u^T_i$ is normalized since $u^T_i(C) = u_i(T)/u_i(T) = 1.$
To see that $u^T_i$ is additive, observe that for any disjoint pieces $S_1$ and $S_2$,
\begin{align*}
    u^T_i(S_1 \cup S_2) &= \frac{u_i((S_1 \cup S_2) \cap T)}{u_i(T)} \\
    &= \frac{u_i((S_1 \cap T) \cup (S_2 \cap T))}{u_i(T)} \\
    &= \frac{u_i(S_1 \cap T) + u_i(S_2 \cap T)}{u_i(T)} \\
    &= u^T_i(S_1) + u^T_i(S_2).
\end{align*}
Finally, we show that $u^T_i$ is divisible.
Let $[x, y] \subseteq C$ and $\lambda \in [0, 1]$ be given.
If $T \cap [x, y] = \emptyset$, then $u^T_i([x, x]) = 0 = \lambda u^T_i([x, y])$.
We can now assume that $T \cap [x, y] \neq \emptyset$.
By definition of a piece, $T$---and thus $T \cap [x, y]$---is a finite union of subintervals of $C$.
So, there exist some disjoint intervals $T_1, \dots, T_k \subseteq C$ such that $T \cap [x, y] = \bigcup_{j=1}^k T_j$.
Without loss of generality, assume that $T_j = [a_j, b_j]$ for each $j \in [k]$, and $b_j < a_{j+1}$ for each $j \in [k-1]$.
There exists $\ell \in [k]$ such that
\[
    \sum_{j=1}^{\ell-1} u_i([a_j, b_j]) \leq \lambda u_i([x, y] \cap T) \leq \sum_{j=1}^{\ell} u_i([a_j, b_j]).
\]
Moreover, by divisibility of $u_i$, there exists some $z \in [a_\ell, b_\ell]$ such that $u_i([a_\ell, z]) = \lambda u_i([x, y] \cap T) - \sum_{j=1}^{\ell-1} u_i([a_j, b_j])$.
Then, we have
\[
    u^T_i([x, z]) = \frac{u_i([x, z] \cap T)}{u_i(T)}
    = \frac{\lambda u_i([x, y] \cap T)}{u_i(T)} = \lambda u^T_i([x, y]).
\]
Therefore, $\mathcal{I}^T$ is a valid instance.

By \cref{thm:stromquist_woodall}, there exists a piece $S'$ such that $u^T_i(S') = \lambda$ for all $i \in N$.
Let $S = S' \cap T$.
By definition, for any $i \in N^T$,
\begin{align*}
    \lambda = u^T_i(S')
    = \frac{u_i(S' \cap T)}{u_i(T)}
    = \frac{u_i(S)}{u_i(T)},
\end{align*}
so $u_i(S) = \lambda u_i(T)$.
For the remaining agents $i \in N \setminus N^T$, $u_i(T) = 0$ by definition.
Since $S \subseteq T$, $u_i(S) = 0 = \lambda u_i(T)$.
\end{proof}

\Cref{lem:stromquist_woodall} also implies that WPROP, WEF, and WEQ are always satisfiable for any instance.
In fact, we show that all three properties can be satisfied at the same time.

\begin{proposition}
\label{prop:wprop_wef_weq_satisfiable}
Given any instance, there always exists an allocation $\mathcal{A}$ such that $u_i(A_j) = w_j/W$ for all $i, j \in N$.
Such an allocation satisfies WPROP, WEF, and WEQ.
\end{proposition}

\begin{proof}
We shall use induction on $j \in N$ and show that there exists a sequence of pairwise disjoint pieces $A_1, A_2, \dots, A_j$ such that for any $i \in N$ and $t \in [j]$, $u_i(A_t) = w_t/W$.
We start with $j = 1$.
By \cref{lem:stromquist_woodall}, there exists a piece $A_1 \subseteq C$ such that $u_i(A_1) = w_1/W$ for all $i \in N$.
For the inductive hypothesis, suppose that there exists a sequence of pairwise disjoint pieces $A_1, A_2, \dots, A_{j-1}$ such that for any $i \in N$ and $t \in [j-1]$, $u_i(A_t) = w_t/W$.
Consider the piece $C' = C \setminus \bigcup_{t=1}^{j-1} A_t$.
By the inductive hypothesis, $u_i(C') = 1-\sum_{t=1}^{j-1} w_t/W = \sum_{t=j}^n w_t/W$ for all $i \in N$.
We can now apply \cref{lem:stromquist_woodall} to obtain a piece $A_j \subseteq C'$ with $u_i(A_j) = (w_j/\sum_{t=j}^n w_t)u_i(C') = w_j/W$ for all $i \in N$, thereby completing the inductive step.
Then, by induction, the allocation $\mathcal{A} = (A_1, \dots, A_{n-1}, C \setminus \bigcup_{t=1}^{n-1} A_t)$ satisfies $u_i(A_j) = w_j/W$ for all $i, j \in N$.

By taking $i = j$, it follows that allocation~$\mathcal{A}$ satisfies WPROP.
Moreover, note that $u_i(A_j)/w_j$ attains the same value of $1/W$ for any $i, j \in N$.
Hence, allocation~$\mathcal{A}$ also satisfies both WEF and WEQ.
\end{proof}

\section{Omitted Proofs from Section \texorpdfstring{\ref{sec:wprop}}{3}}
\subsection{Proof of Theorem \texorpdfstring{\ref{thm:wprop_n_agents_u}}{3.1}}

We begin with the following lemma, which is useful for proving not only \cref{thm:wprop_n_agents_u}, but also \cref{cor:wprop_wef_n_agents_u_simple}.

\begin{lemma}
\label{lem:wprop_n_agents_u_f_k}
For any $k \in [n-1]$, let
\[
    p_k = \clamp\left(\frac{k+1}{1+\sqrt{1+\frac{(k+1)\Wcomplement_k}{kW_k}}}\right),
\]
and $f_k : [0, 1] \to \R$ be a function such that for each $x \in [0, 1]$,
\[
    f_k(x) = \frac{Wx(k+1-x)}{W_kk+\Wcomplement_kx}.
\]
Then, $f_k(x) \leq f_k(p_k)$ for any $x \in [0, 1]$.
\end{lemma}

\begin{proof}
Differentiating function $f_k$, we get
\begin{align*}
    f_k'(x) &= \frac{W(k+1-2x)}{W_kk+\Wcomplement_kx} - \frac{Wx(k+1-x)\Wcomplement_k}{(W_kk+\Wcomplement_k x)^2} \\
    &= \frac{W(W_kk(k+1-2x) - \Wcomplement_kx^2)}{(W_kk+\Wcomplement_kx)^2}.
\end{align*}
Solving the quadratic equation $W_k k(k+1-2x) - \Wcomplement_kx^2 = 0$ gives a unique positive root
\begin{align*}
    x_+ &= \frac{-W_kk + \sqrt{W_k^2k^2 + \Wcomplement_kW_kk(k+1)}}{\Wcomplement_k} \\
    &= \frac{\Wcomplement_kW_kk(k+1)}{\Wcomplement_k\left(W_kk + \sqrt{W_k^2k^2 + \Wcomplement_kW_kk(k+1)}\right)} \\
    &= \frac{W_kk(k+1)}{W_kk + \sqrt{W_k^2k^2 + \Wcomplement_kW_kk(k+1)}} \\
    &= \frac{k+1}{1 + \sqrt{1 + \frac{\Wcomplement_k(k+1)}{W_kk}}}.
\end{align*}
Observe that $f_k'(x) > 0$ if and only if $x < x_+$.
Therefore, $f_k$ attains its maximum at $p_k = \min\{1, x_+\} = \clamp(x_+)$.
\end{proof}

We are now ready to prove \cref{thm:wprop_n_agents_u}.

\wpropnagentsu*

\begin{proof}
\textsc{(Lower bound)}
Pick an arbitrary $k \in [n-1]$.
We shall construct an instance $\mathcal{I}_k$ with piecewise constant utility functions as follows:
Let $C_j = [(j-1)/(k+1),\linebreak[1] j/(k+1))$ for any $j \in [k+1]$.
\begin{itemize}
    \item For $i \in [k]$, $\mu_i(x) = k+1$ if $x \in C_i$ and $\mu_i(x) = 0$ otherwise.
    \item For $i \not\in [k]$, $\mu_i(x) = (k+1)(1-p_k)$ if $x \in C_{k+1}$ and $\mu_i(x) = (k+1)p_k/k$ otherwise.
\end{itemize}
Then, $u_i(S) = \int_S \mu_i(x) \dd{x}$ for any agent $i \in N$ and piece $S$.

Let $\mathcal{A}$ be a WPROP allocation such that for any $i \in [k]$, $A_i \subseteq C_i$.
To see that such an allocation exists, take any WPROP allocation (which exists by \cref{prop:wprop_wef_weq_satisfiable}), and transfer the piece $A_i \setminus C_i$ from each agent $i \in [k]$ to agent $k+1$. 
Since we have $u_i(A_i) = \int_{A_i \cap C_i} (k+1) \dd{x}$ for any $i \in [k]$, agent $i$'s utility does not decrease after the transfer, and the resulting allocation is still WPROP.

Denote $C' = \bigcup_{i=k+1}^n (A_i \setminus C_{k+1})$.
By the choice of $\mathcal{A}$, $A_i \setminus C_{k+1} = A_i$ for each $i \in [k]$.
Hence,
\begin{equation}
\label{eq:wprop_n_agents_u_lower_C}
    C \setminus C_{k+1} = \left(\bigcup_{i=1}^k A_i\right) \cup \left(\bigcup_{i=k+1}^n (A_i \setminus C_{k+1})\right) = \left(\bigcup_{i=1}^k A_i\right) \cup C',
\end{equation}
where $\bigcup_{i=1}^k A_i$ and $C'$ are disjoint.
Subsequently,
\begin{equation}
\label{eq:wprop_n_agents_u_lower_small_weights}
\begin{aligned}
    \sum_{i=1}^k u_i(A_i) &= \sum_{i=1}^k\int_{A_i} (k+1) \dd{x} \\
    &= \int_{\bigcup_{i=1}^k A_i} (k+1) \dd{x} \\
    &= k - \int_{C'} (k+1) \dd{x},
\end{aligned}    
\end{equation}
where the last equality follows from \eqref{eq:wprop_n_agents_u_lower_C} and $\int_{C \setminus C_{k+1}} (k+1) \dd{x} = k$.

On the other hand, observe that for any agent $i \in N \setminus [k]$, 
\begin{align*}
    u_i(A_i) = \int_{A_i \cap C_{k+1}} (k+1)(1-p_k) \dd{x} + \int_{A_i \setminus C_{k+1}} \frac{(k+1)p_k}{k} \dd{x}.
\end{align*}
Hence,
\begin{equation}
\label{eq:wprop_n_agents_u_lower_large_weights}
\begin{aligned}
    \sum_{i=k+1}^n u_i(A_i) &= \sum_{i=k+1}^n\int_{A_i \cap C_{k+1}} (k+1)(1-p_k) \dd{x} \\
    &\qquad+ \sum_{i=k+1}^n \int_{A_i \setminus C_{k+1}} \frac{(k+1)p_k}{k} \dd{x} \\
    &= 1-p_k + \int_{C'} \frac{(k+1)p_k}{k} \dd{x},
\end{aligned}
\end{equation}
where the last equality follows from $\int_{C_{k+1}} (k+1)(1-p_k) \dd{x} = 1-p_k$ and $C_{k+1} = \bigcup_{i=k+1}^n (A_i \cap C_{k+1})$.

Since allocation $\mathcal{A}$ satisfies WPROP, we have $\sum_{i=k+1}^n u_i(A_i) \geq \sum_{i=k+1}^n w_i/W$.
From \eqref{eq:wprop_n_agents_u_lower_large_weights},
\begin{align*}
    1-p_k + \int_{C'} \frac{(k+1)p_k}{k} \dd{x} \geq \sum_{i=k+1}^n \frac{w_i}{W}
\end{align*}
which implies that
\begin{equation}
\label{eq:wprop_n_agents_u_lower_large_weights_wprop}
\begin{aligned}
    \int_{C'} (k+1) \dd{x} \geq \frac{k}{p_k}\left(\sum_{i=k+1}^n \frac{w_i}{W} - 1 + p_k \right).
\end{aligned}
\end{equation}

Therefore, the utilitarian welfare of the WPROP allocation $\mathcal{A}$ is
\begin{align*}
    &\sum_{i=1}^k u_i(A_i) + \sum_{i=k+1}^n u_i(A_i) \\
    &\qquad= k+1-p_k - \int_{C'} \left((k+1) - \frac{(k+1)p_k}{k}\right)\dd{x} \tag{by \eqref{eq:wprop_n_agents_u_lower_small_weights} and \eqref{eq:wprop_n_agents_u_lower_large_weights}}\\
    &\qquad= k+1-p_k - \int_{C'} (k+1)\left(1-\frac{p_k}{k}\right)\dd{x} \\
    &\qquad\leq k+1-p_k - \frac{k}{p_k}\left(\sum_{i=k+1}^n \frac{w_i}{W} - 1 + p_k \right)\left(1-\frac{p_k}{k}\right) \tag{by \eqref{eq:wprop_n_agents_u_lower_large_weights_wprop} and $p_k \leq 1$} \\
    &\qquad= k+1-p_k - \left(\sum_{i=k+1}^n \frac{w_i}{W} - 1 + p_k \right)\left(\frac{k}{p_k}-1\right) \\
    &\qquad= k+(1-p_k)\frac{k}{p_k} - \left(\sum_{i=k+1}^n \frac{w_i}{W}\right)\left(\frac{k}{p_k}-1\right) \\
    &\qquad= \frac{k}{p_k} - \left(\sum_{i=k+1}^n \frac{w_i}{W}\right)\left(\frac{k}{p_k}-1\right).
\end{align*}

Now consider an allocation where each agent $i \in [k]$ receives the piece $C_i$.
The utilitarian welfare of this allocation is $k+1-p_k$.
Thus, the price of WPROP for instance $\mathcal{I}_k$ is at least
\begin{align*}
    &\frac{k+1-p_k}{\frac{k}{p_k} - \left(\sum_{i=k+1}^n \frac{w_i}{W}\right)\left(\frac{k}{p_k}-1\right)} \\
    &\qquad= \frac{Wp_k(k+1-p_k)}{Wk - \left(\sum_{i=k+1}^n w_i\right)(k-p_k)} \\
    &\qquad= \frac{Wp_k(k+1-p_k)}{k\left(W - \sum_{i=k+1}^n w_i\right) + p_k\sum_{i=k+1}^n w_i} \\
    &\qquad= \frac{Wp_k(k+1-p_k)}{k\sum_{i=1}^k w_i + p_k\sum_{i=k+1}^n w_i}.
\end{align*}
Finally, the lower bound is derived by taking the maximum price over all instances $\mathcal{I}_k$ with $k \in [n-1]$.

\medskip
\textsc{(Upper bound)} We next prove the upper bound.
Let an instance~$\mathcal{I}$ be given, and let $\mathcal{A}^*$ be any allocation with utilitarian welfare at least $1$.
By \cref{prop:wprop_wef_weq_satisfiable}, there exists at least one such allocation.
We shall construct a WPROP allocation~$\mathcal{A}$ such that
\begin{equation}
\label{eq:wprop_n_agents_u_upper_price}
    \frac{\sum_{i \in N} u_i(A^*_i)}{\sum_{i \in N} u_i(A_i)} \le \max_{k \in [n-1]} \left(\frac{W p_k (k + 1 - p_k)}{W_kk + \Wcomplement_kp_k}\right),
\end{equation}
where $p_k$ is as defined in the theorem statement.

If allocation $\mathcal{A}^*$ satisfies WPROP, then we can set $\mathcal{A} = \mathcal{A}^*$.
Note that when $k = 1$,
\begin{align*}
    p_k = \frac{2}{1 + \sqrt{1 + 2\sum_{i=2}^n w_i}} = \frac{2}{1 + \sqrt{2W-1}} \leq 1.
\end{align*}
Then,
\begin{align*}
    Wp_k = \frac{2W}{1 + \sqrt{2W-1}} \geq \frac{2W}{1 + (2W-1)} = 1,
\end{align*}
and
\begin{align*}
    \frac{W p_k (k + 1 - p_k)}{k\sum_{i=1}^k w_i + p_k \sum_{i=k+1}^n w_i} &= \frac{W p_k (k + 1 - p_k)}{(k-p_k)\sum_{i=1}^k w_i + p_k W} \\
    &= \frac{k-p_k+1}{(k-p_k)\sum_{i=1}^k \frac{w_i}{Wp_k} + 1} \\
    &\geq \frac{k-p_k+1}{(k-p_k)w_1 + 1} \\
    &= 1.
\end{align*}
So, we have
\[
    \frac{\sum_{i \in N} u_i(A^*_i)}{\sum_{i \in N} u_i(A_i)} = 1 \le \max_{k \in [n-1]} \left(\frac{W p_k (k + 1 - p_k)}{W_kk + \Wcomplement_kp_k}\right),
\]
proving  \eqref{eq:wprop_n_agents_u_upper_price}.
Similarly, if $\mathcal{A}^*$ has a utilitarian welfare of exactly $1$, then by \cref{prop:wprop_wef_weq_satisfiable}, there exists a WPROP allocation $\mathcal{A}$ with the same utilitarian welfare as allocation $\mathcal{A}^*$; such $\mathcal{A}$ would also satisfy \eqref{eq:wprop_n_agents_u_upper_price}.

We can now assume that allocation $\mathcal{A}^*$ is not WPROP, and its utilitarian welfare is strictly more than $1$.
Let $\lambda \in (0, 1]$ be such that
\begin{equation}
\label{eq:wprop_n_agents_u_upper_lambda}
    \sum_{i \in N} \min\left\{\frac{w_i}{\lambda W}, u_i(A^*_i)\right\} = 1.
\end{equation}
To show that such $\lambda$ exists, consider the function $f : [1, \infty) \to \R$ such that
\[
    f(x) = \sum_{i \in N}\min\left\{\frac{w_ix}{W}, u_i(A^*_i)\right\}.
\]
Note that for any $i \in N$ and $x \in [1, \infty)$:
\begin{equation*}
    \min\left\{\frac{w_ix}{W}, u_i(A^*_i)\right\} = \begin{dcases}
        \frac{w_ix}{W} &\text{if $x \leq Wu_i(A^*_i)/w_i$;} \\
        u_i(A^*_i) &\text{otherwise.}
    \end{dcases}
\end{equation*}
Let $i_1, i_2, \dots, i_n$ be distinct agents such that
\[
    \frac{Wu_{i_1}(A^*_{i_1})}{w_{i_1}} \leq \frac{Wu_{i_2}(A^*_{i_2})}{w_{i_2}} \leq \dots \leq \frac{Wu_{i_n}(A^*_{i_n})}{w_{i_n}}.
\]
Then, the function $f$ is linear on the interval \[
    S_t = \left(\frac{Wu_{i_t}(A^*_{i_t})}{w_{i_t}}, \frac{Wu_{i_{t+1}}(A^*_{i_{t+1}})}{w_{i_{t+1}}}\right) \cap [1, \infty)
\]
for each $t \in [n-1]$ where the interval $S_t$ is non-empty.
Furthermore, the function $f$ is continuous at $x_t = Wu_{i_t}(A^*_{i_t})/w_{i_t}$ for each $t \in N$ where $x_t \in [1, \infty)$.
Hence, $f$ is continuous on $[1, \infty)$.
Observe also that
\begin{align*}
    f(1) = \sum_{i \in N} \min\left\{\frac{w_i}{W}, u_i(A^*_i)\right\}
    \leq \sum_{i \in N} \frac{w_i}{W} = 1,
\end{align*}
and
\begin{align*}
    \lim_{x \to \infty} f(x) = \lim_{x \to \infty} \sum_{i \in N} \min\left\{\frac{w_ix}{W}, u_i(A^*_i)\right\}
    = \sum_{i \in N} u_i(A^*_i) > 1.
\end{align*}
Thus, by the intermediate value theorem, there exists some $x \in [1, \infty)$ where $f(x) = 1$;
we can then set $\lambda = 1/x$ for such $x$.

Fix $i \in N$.
Let
\[
    \rho_i = \max\left\{0, \frac{w_i}{W} - \lambda u_i(A^*_i)\right\}.
\]
Observe that
\begin{equation}
\label{eq:wprop_n_agents_u_upper_rho}
\begin{aligned}
    \sum_{i \in N} \rho_i &= \sum_{i \in N} \max\left\{0, \frac{w_i}{W} - \lambda u_i(A^*_i)\right\} \\
    &= \sum_{i \in N} \left(\frac{w_i}{W} - \lambda\min\left\{\frac{w_i}{\lambda W}, u_i(A^*_i)\right\}\right) \\
    &= \sum_{i \in N} \frac{w_i}{W} - \lambda \sum_{i \in N} \min\left\{\frac{w_i}{\lambda W}, u_i(A^*_i)\right\} \\
    &= 1 - \lambda,
\end{aligned}
\end{equation}
where the last equality follows from the definition of $W$ and \eqref{eq:wprop_n_agents_u_upper_lambda}.
By \eqref{eq:wprop_n_agents_u_upper_rho} and \cref{lem:stromquist_woodall}, for any $i \in N$, there exists a sequence of pairwise disjoint pieces $A_{i, 0}, A_{i, 1}, \dots, A_{i, n}$ such that $\bigcup_{j=0}^n A_{i, j} = A^*_i$ and for any $t \in N$:
\begin{itemize}
    \item $u_t(A_{i, 0}) = \lambda u_t(A^*_i)$ and
    \item $u_t(A_{i, j}) = \rho_j u_t(A^*_i)$ for any $j \in N$.
\end{itemize}
Let $\mathcal{A}$ be the allocation where $A_i = A_{i, 0} \cup \bigcup_{j \in N} A_{j, i}$.
We have
\begin{align*}
    u_i(A_i) &= u_i(A_{i, 0}) + \sum_{j \in N} u_i(A_{j, i}) \\
    &= \lambda u_i(A^*_i) + \sum_{j \in N} \rho_i u_i(A^*_j) \\
    &= \lambda u_i(A^*_i) + \rho_i \sum_{j \in N} u_i(A^*_j) \\
    &= \lambda u_i(A^*_i) + \rho_i \\
    &\geq \lambda u_i(A^*_i) + 
    \frac{w_i}{W} - \lambda u_i(A^*_i) \tag{by definition of $\rho_i$} \\
    &= \frac{w_i}{W}
\end{align*}
for any $i \in N$.
Hence, allocation $\mathcal{A}$ satisfies WPROP.

The utilitarian welfare of allocation $\mathcal{A}$ is
\begin{equation}
\label{eq:wprop_n_agents_u_upper_wprop}
\begin{aligned}
    \sum_{i \in N} u_i(A_i)
    &= \sum_{i \in N} \left(\lambda u_i(A^*_i) + \rho_i \right) \\
    &= \lambda \sum_{i \in N} u_i(A^*_i) + \sum_{i \in N} \rho_i \\
    &= \lambda \sum_{i \in N} u_i(A^*_i) + 1 - \lambda,
\end{aligned}
\end{equation}
where the last equality follows from \eqref{eq:wprop_n_agents_u_upper_rho}.

Let $N'$ be the set of all agents $i \in N$ such that $u_i(A^*_i) > w_i/(\lambda W)$, and let $\ell = |N'|$.
Applying \eqref{eq:wprop_n_agents_u_upper_lambda}, we find that the utilitarian welfare of allocation $\mathcal{A}^*$ is
\begin{equation}
\label{eq:wprop_n_agents_u_upper_muw}
\begin{aligned}
    \sum_{i \in N} u_i(A^*_i) &= \sum_{i \in N} \min\left\{\frac{w_i}{\lambda W}, u_i(A^*_i)\right\} + \sum_{i \in N'} \left(u_i(A^*_i) - \frac{w_i}{\lambda W}\right) \\
    &= 1 + \sum_{i \in N'} u_i(A^*_i) - \sum_{i \in N'} \frac{w_i}{\lambda W} \\
    &\leq 1 + \sum_{i \in N'} 1 - \sum_{i \in N'} \frac{w_i}{\lambda W} \\
    &\leq 1 + \ell - \sum_{i=1}^\ell \frac{w_i}{\lambda W}.
\end{aligned}
\end{equation}
By \eqref{eq:wprop_n_agents_u_upper_muw} and our earlier assumption that the utilitarian welfare of $\mathcal{A}^*$ is strictly more than $1$, we have $\ell > 0$.
Since allocation $\mathcal{A}^*$ is not WPROP, there exists at least one agent $i \in N$ such that $u_i(A^*_i) < w_i/W \leq w_i/(\lambda W)$.
Hence, $\ell \in [n-1]$.

Now let $q = \sum_{i=1}^\ell w_i/(\lambda W)$.
So, $\lambda = \sum_{i=1}^\ell w_i/(qW) = W_\ell/(qW)$.
From \eqref{eq:wprop_n_agents_u_upper_wprop} and \eqref{eq:wprop_n_agents_u_upper_muw},
\begin{equation}
\label{eq:wprop_n_agents_u_upper_price_bound}
\begin{aligned}
    \frac{\sum_{i \in N} u_i(A^*_i)}{\sum_{i \in N} u_i(A_i)} &\leq \frac{\sum_{i \in N} u_i(A^*_i)}{\lambda \sum_{i \in N} u_i(A^*_i) + 1 - \lambda} \\
    &= \frac{1}{\lambda + \frac{1-\lambda}{\sum_{i \in N} u_i(A^*_i)}} \\
    &\leq \frac{1}{\lambda + \frac{1-\lambda}{1 + \ell - q}} \\
    &= \frac{1 + \ell - q}{\lambda\left(1 + \ell - q\right) + 1 - \lambda} \\
    &= \frac{1 + \ell - q}{1 + \lambda\left(\ell - q\right)} \\
    &= \frac{1 + \ell - q}{1 + (\ell - q)\frac{W_\ell}{qW}} \\
    &= \frac{Wq(1 + \ell - q)}{Wq + (\ell - q)W_\ell}.
\end{aligned}
\end{equation}
Note that the expression in the last line of the above series of inequalities is equal to $f_\ell(q)$ where $f_\ell$ is as defined in \cref{lem:wprop_n_agents_u_f_k}.
Moreover, observe that
\begin{align*}
    0 \leq q = \sum_{i=1}^\ell\frac{w_i}{\lambda W}
    &\leq \sum_{i \in N'}\frac{w_i}{\lambda W} \tag{since $|N'| = \ell$} \\
    &\leq \sum_{i \in N'}\frac{w_i}{\lambda W} + \sum_{i \in N \setminus N'} u_i(A^*_i) \\
    &= \sum_{i=1}^n \min\left\{\frac{w_i}{\lambda W}, u_i(A^*_i)\right\} \tag{by definition of $N'$} \\
    &= 1. \tag{by \eqref{eq:wprop_n_agents_u_upper_lambda}}
\end{align*}
So, $f_\ell(q) \leq f_\ell(p_\ell)$ by \cref{lem:wprop_n_agents_u_f_k}.
Together with \eqref{eq:wprop_n_agents_u_upper_price_bound}, we have
\begin{align*}
    \frac{\sum_{i \in N} u_i(A^*_i)}{\sum_{i \in N} u_i(A_i)} \leq f_\ell(q) &\leq f_\ell(p_\ell) \\
    &\leq \max_{k \in [n-1]} f_k(p_k) \\
    &= \max_{k \in [n-1]} \left(\frac{W p_k (k + 1 - p_k)}{W_kk + \Wcomplement_kp_k}\right),
\end{align*}
proving \eqref{eq:wprop_n_agents_u_upper_price}.
\end{proof}

\subsection{Proof of Corollary \texorpdfstring{\ref{cor:wprop_wef_n_agents_u_simple}}{3.2}}

\wpropwefnagentsusimple*

To prove \Cref{cor:wprop_wef_n_agents_u_simple}, we use the following lemma.

\begin{lemma}
\label{lem:wprop_wef_n_agents_u_simple}
For any $k \in [n-1]$, let
\[
    p_k = \clamp\left(\frac{k+1}{1+\sqrt{1+\frac{(k+1)\Wcomplement_k}{kW_k}}} \right),
\]
and
\[
    q_k = \clamp\left(\frac{k+1}{1+\sqrt{1+\frac{(k+1)\Wcomplement_k}{\left(\Wsqrt_k\right)^2}}}\right).
\]
Furthermore, denote
\[
    L = \max_{k \in [n-1]} \left( \frac{Wp_k(k+1-p_k)}{kW_k+p_k\Wcomplement_k}\right),
\]
\[
    U = \max_{k \in [n-1]} \left(\frac{Wq_k(k+1-q_k)}{\left(\Wsqrt_k\right)^2 + q_k\Wcomplement_k} \right),
\]
and
\[
    B = \min_{k \in \{0, \dots, n-1\}} \left(k + \sqrt{\frac{\Wcomplement_k\vphantom{)}}{w_{k+1}}}\right).
\]
Then,
\[
    \frac{B}{3} < L \le U < B.
\]
\end{lemma}

Note that $L$ and $U$ are the exact prices of WPROP and WEF respectively (\cref{thm:wprop_n_agents_u,thm:wef_n_agents_u}), while $B$ is the asymptotically tight bound for the price of WPROP (\cref{cor:wprop_wef_n_agents_u_simple}).
Thus, \cref{cor:wprop_wef_n_agents_u_simple} follows directly from the above lemma as well as \cref{thm:wprop_n_agents_u}.
Furthermore, this lemma, together with \cref{thm:wef_n_agents_u}, implies that the asymptotic characterization stated in \cref{cor:wprop_wef_n_agents_u_simple} also applies to the price of WEF.

\begin{proof}[Proof of \cref{lem:wprop_wef_n_agents_u_simple}]
The inequality $L \le U$ follows from \cref{thm:wprop_n_agents_u,thm:wef_n_agents_u} as well as the fact that any WEF allocation is WPROP.

\medskip
\textsc{($B/3 < L$)}
Let $\ell = \lceil B/2 \rceil$.
By definition, $B \leq n-1 + \sqrt{w_n/w_n} = n$.
Since $n \geq 2$, we have $n \geq n/2+1 > \lceil n/2 \rceil \geq \lceil B/2 \rceil$.
On the other hand, $B \geq \min_{k \in \{0, \dots, n-1\}} (k + \sqrt{w_{k+1}/w_{k+1}}) = \min_{k \in \{0, \dots, n-1\}} (k+1)\linebreak[1] = 1$.
So, $\lceil B/2 \rceil \geq 1$.
Hence, $\ell = \lceil B/2 \rceil \in [n-1]$.

Observe that for any $k \in [\ell]$, we have
\[
    B \leq k-1 + \sqrt{\frac{\Wcomplement_{k-1}\vphantom{)}}{w_k}},
\]
which is equivalent to
\begin{align*}
    \frac{w_k}{\Wcomplement_{k-1}} \le \frac{1}{(B-k+1)^2}.
\end{align*}
Let $\zeta(k) = 1-1/(B-k+1)^2$ for each $k \in [\ell]$.
Then,
\begin{equation}
\label{eq:wprop_wef_n_agents_u_simple_recursion}
\begin{aligned}
    \Wcomplement_k = \Wcomplement_{k-1} - w_{k}
    &= \left( 1 - \frac{w_{k}}{\Wcomplement_{k-1}} \right) \Wcomplement_{k-1} \\
    &\geq \left(1 - \frac{1}{(B-k+1)^2}\right) \Wcomplement_{k-1} \\
    &= \zeta(k) \cdot \Wcomplement_{k-1}
\end{aligned}
\end{equation}
for any $k \in [\ell]$. We can apply \eqref{eq:wprop_wef_n_agents_u_simple_recursion} recursively from $k = \ell$ to $k = 1$ as follows:
\begin{equation}
\label{eq:wprop_wef_n_agents_u_eq1}
\begin{aligned}
    \Wcomplement_\ell &\geq \zeta(\ell) \cdot \Wcomplement_{\ell-1} \\
    &\geq \zeta(\ell) \cdot \zeta(\ell-1) \cdot \Wcomplement_{\ell-2} \\
    &\;\,\vdots \\
    &\geq \zeta(\ell) \cdot \zeta(\ell-1) \cdots \zeta(1) \cdot \Wcomplement_0
    \\
    &= W\prod_{i=1}^\ell \zeta(i).
\end{aligned}
\end{equation}
For each $i \in [\ell]$, we can rewrite $\zeta(i)$ as
\begin{align*}
    \zeta(i) = 1 - \frac{1}{(B-i+1)^2} = \frac{B-i}{B-i+1} \cdot \frac{B-i+2}{B-i+1}.
\end{align*}
Subsequently, the product $\prod_{i=1}^\ell \zeta(i)$ can be rewritten as
\begin{align*}
    \prod_{i=1}^\ell \zeta(i) &= \prod_{i=1}^\ell \left(\frac{B-i}{B-i+1} \cdot \frac{B-i+2}{B-i+1}\right) \\
    &= \left(\prod_{i=1}^\ell \frac{B-i}{B-i+1}\right) \cdot \left(\prod_{i=1}^\ell \frac{B-i+2}{B-i+1}\right) \\
    &= \frac{(B-\ell)(B+1)}{B(B-\ell+1)},
\end{align*}
where the last equality holds due to telescoping products.
Substituting this back to \eqref{eq:wprop_wef_n_agents_u_eq1}, then dividing both sides of the inequality by $W$, we have
\begin{equation}
\label{eq:wprop_wef_n_agents_u_simple_W_W_ell}
    \frac{\Wcomplement_\ell}{W} \geq \frac{(B-\ell)(B+1)}{B(B-\ell+1)}.
\end{equation}

Now for each $k \in [n-1]$, let $f_k$ be as defined in \cref{lem:wprop_n_agents_u_f_k}. 
We can now find a lower bound for $L$ as follows:
\begin{align*}
    L &= \max_{k \in [n-1]} f_k(p_k) \\
    &\geq f_\ell(p_\ell) \\
    &\geq f_\ell(1) \tag{by \cref{lem:wprop_n_agents_u_f_k}} \\
    &= \frac{W\ell}{W_\ell\ell+\Wcomplement_\ell} \\
    &= \frac{W\ell}{W\ell - \Wcomplement_\ell(\ell-1)} \\
    &= \frac{1}{1 - \frac{\Wcomplement_\ell(\ell-1)}{W\ell}} \\
    &\ge \frac{1}{1 - \frac{(\ell-1)(B-\ell)(B+1)}{\ell B(B-\ell+1)}} \tag{by \eqref{eq:wprop_wef_n_agents_u_simple_W_W_ell}} \\
    &= \frac{\ell B(B-\ell+1)}{\ell B(B-\ell+1) - (\ell-1)(B-\ell)(B+1)} \\
    &= \frac{\ell B(B-\ell+1)}{\ell B(B-\ell+1) - (\ell-1)(B(B-\ell+1)-\ell)} \\
    &= \frac{\ell B(B-\ell+1)}{B(B-\ell+1) + \ell(\ell-1)} \\
    &> \frac{\ell B(B-\ell+1)}{2\ell(B-\ell+1) + \ell(B-\ell+1)} \tag{since $\ell = \lceil B/2 \rceil$}\\
    &= \frac{B}{3}.
\end{align*}

\medskip
\textsc{($U < B$)}
We show that for any $k \in [n-1]$ and $k' \in \{0\} \cup [n-1]$, 
\begin{equation}
\label{eq:wprop_wef_n_agents_u_simple_U_B}
    \frac{Wq_k(k+1-q_k)}{\left(\Wsqrt_k\right)^2 + q_k\Wcomplement_k}
    < k' + \sqrt{\frac{\Wcomplement_{k'}\vphantom{)}}{w_{k'+1}}}.
\end{equation}
Fix $k \in [n-1]$ and $k' \in \{0\} \cup\linebreak[1] [n-1]$.
Observe that
\begin{equation*}
    \left(\Wsqrt_k\right)^2 = \left(\sum_{i=1}^k \sqrt{w_i}\right)^2 \geq \sum_{i=1}^k \left(\sqrt{w_i}\right)^2 = W_k \geq W_kq_k.
\end{equation*}
Since $W_k + \Wcomplement_k = W$, we have
\begin{equation}
\label{eq:wprop_wef_n_agents_u_simple_Wsqrt_k}
    \left(\Wsqrt_k\right)^2 + q_k\Wcomplement_k \geq W_kq_k + \Wcomplement_kq_k = Wq_k. 
\end{equation}

Suppose first that $k \leq k'$. By \eqref{eq:wprop_wef_n_agents_u_simple_Wsqrt_k},
\begin{align*}
    \frac{Wq_k(k+1-q_k)}{\left(\Wsqrt_k\right)^2 + q_k\Wcomplement_k}
    &\leq k+1-q_k \\
    &< k+1 \tag{since $q_k > 0$} \\
    &\leq k'+1 \tag{by the assumption that $k \leq k'$}\\
    &\leq k' + \sqrt{\frac{\Wcomplement_{k'}\vphantom{)}}{w_{k'+1}}},
\end{align*}
proving \eqref{eq:wprop_wef_n_agents_u_simple_U_B}.
Henceforth, we can assume that $k > k'$.

Observe that the fraction on the left-hand side of \eqref{eq:wprop_wef_n_agents_u_simple_U_B} can be expressed as a sum of two fractions
\begin{equation}
\label{eq:wprop_wef_n_agents_u_simple_U}
\begin{aligned}
    \frac{Wq_k(k+1-q_k)}{\left(\Wsqrt_k\right)^2 + q_k\Wcomplement_k} 
    &= \frac{Wq_k}{\left(\Wsqrt_k\right)^2 + q_k\Wcomplement_k}\Big(k'+(k-k'+1-q_k)\Big) \\
    &\leq k' + \frac{Wq_k(k-k'-q_k+1)}{\left(\Wsqrt_k\right)^2 + \Wcomplement_kq_k},
\end{aligned}
\end{equation}
wherein the last inequality follows from \eqref{eq:wprop_wef_n_agents_u_simple_Wsqrt_k}.
Therefore, it suffices to prove that
\begin{equation}
\label{eq:wprop_wef_n_agents_u_simple_second_term}
    \frac{Wq_k(k-k'-q_k+1)}{\left(\Wsqrt_k\right)^2 - W_kq_k + Wq_k}
    < \sqrt{\frac{\Wcomplement_{k'}\vphantom{)}}{w_{k'+1}}}.
\end{equation}
Let
\[
    \beta = \sqrt{\frac{\Wcomplement_{k'}\vphantom{)}}{w_{k'+1}}}.
\]

To prove \eqref{eq:wprop_wef_n_agents_u_simple_second_term}, we begin by finding a lower bound for the denominator of the left-hand fraction.
By the assumption that $k > k'$,
\[
    \left(\Wsqrt_k - \Wsqrt_{k'}\right) = \sum_{i=k'+1}^k \sqrt{w_i}
    \geq (k-k') \sqrt{w_{k'+1}}
\]
since $w_i \geq w_{k'+1}$ for $i \geq k'+1$, and
\begin{align*}
    &\left(\Wsqrt_k - \Wsqrt_{k'}\right)^2 \\
    &\qquad= \left(\sum_{i=k'+1}^k \sqrt{w_i}\right)^2 \\
    &\qquad= \sum_{i=k'+1}^k \sqrt{w_i}\left(\sum_{j=k'+1}^k \sqrt{w_j}\right) \\
    &\qquad= \sum_{i=k'+1}^k \sqrt{w_i}\left(q_k\sqrt{w_i} + (1-q_k)\sqrt{w_i} + \sum_{k' < j \leq k, j \neq i} \sqrt{w_j}\right) \\
    &\qquad= q_k\sum_{i=k'+1}^k w_i +  \sum_{i=k'+1}^k \sqrt{w_i}\left((1-q_k)\sqrt{w_i} + \sum_{k' < j \leq k, j \neq i} \sqrt{w_j}\right) \\
    &\qquad\geq (W_k - W_{k'})q_k + (k-k')(k-k'-q_k)w_{k'+1}. \tag{since $w_j \geq w_{k'+1}$ for $j \geq k'+1$}
\end{align*}
So, the denominator of the fraction on the left-hand side of \eqref{eq:wprop_wef_n_agents_u_simple_second_term} is
\begin{equation}
\label{eq:wprop_wef_n_agents_u_simple_denominator}
\begin{aligned}
    &\left(\Wsqrt_k\right)^2 - W_kq_k + Wq_k \\
    &\qquad= \left(\left(\Wsqrt_k - \Wsqrt_{k'}\right) + \Wsqrt_{k'}\right)^2 - W_kq_k + Wq_k \\
    &\qquad\geq \left(\Wsqrt_k - \Wsqrt_{k'}\right)^2 + \Wsqrt_{k'}\left(\Wsqrt_k - \Wsqrt_{k'}\right) - W_kq_k + Wq_k \\
    &\qquad\geq \Wcomplement_{k'}q_k + (k-k')(k-k'-q_k)w_{k'+1} \\
    &\qquad\qquad+ \Wsqrt_{k'}(k-k')\sqrt{w_{k'+1}} \\
    &\qquad= \rho + \sigma + \tau,
\end{aligned}
\end{equation}
where
\begin{align*}
    \rho &= \Wcomplement_{k'}q_k, \\
    \sigma &= (k-k')(k-k'-q_k)w_{k'+1}, \text{ and} \\
    \tau &= \Wsqrt_{k'}(k-k')\sqrt{w_{k'+1}}.
\end{align*}

We next find an upper bound for the numerator of the left-hand fraction in \eqref{eq:wprop_wef_n_agents_u_simple_second_term}.
Observe that
\begin{align*}
    &q_k(k-k'-q_k+1) \\
    &\qquad= (k-k') - (k-k') + q_k(k-k') + q_k(1-q_k) \\
    &\qquad= (k-k') - (1-q_k)(k-k'-q_k) \\
    &\qquad\leq k-k'
\end{align*}
and
\begin{align*}
    W_{k'} = \sum_{i=1}^{k'} \sqrt{w_i} \sqrt{w_i} \leq \Wsqrt_{k'} \sqrt{w_{k'+1}} \leq \beta \Wsqrt_{k'} \sqrt{w_{k'+1}}.
\end{align*}
So,
\begin{equation}
\label{eq:wprop_wef_n_agents_u_simple_numerator}
\begin{aligned}
    &Wq_k(k-k'-q_k+1) \\
    &\qquad= W_{k'}q_k(k-k'-q_k+1) + \Wcomplement_{k'}q_k(k-k'-q_k+1) \\
    &\qquad\leq W_{k'}(k-k') + \Wcomplement_{k'}q_k(k-k'-q_k+1) \\
    &\qquad\leq \beta\tau + \Wcomplement_{k'}q_k(k-k'-q_k+1).
\end{aligned}
\end{equation}

To find an upper bound for the second term in the last line, we will show that
\begin{equation}
\label{eq:wprop_wef_n_agents_u_simple_second_numerator}
    \Wcomplement_{k'}(q_k(k-k'-q_k+1)) < \beta(\rho + \sigma).
\end{equation}
We consider two cases.
If $k-k' = 1$,
\begin{align*}
    &\frac{1}{\beta w_{k'+1}}\left(\beta(\rho+\sigma) - \Wcomplement_{k'}(q_k(k-k'-q_k+1))\right) \\
    &\qquad= \frac{\Wcomplement_{k'}}{w_{k'+1}}q_k + (1-q_k) - \sqrt{\frac{\Wcomplement_{k'}}{w_{k'+1}}}(q_k(2-q_k)) \\
    &\qquad= \beta^2 q_k + (1-q_k) - \beta q_k(2-q_k) \\
    &\qquad= 1 + (\beta^2-2\beta-1)q_k + \beta q_k^2 \\
    &\qquad= (1-q_k)^2 + (\beta-1)^2q_k + (\beta-1)q_k^2 \\
    &\qquad> 0, \tag{since $q_k > 0$ and $\beta \geq \sqrt{(w_{k+1} + w_{k'+1})/w_{k'+1}} > 1$}
\end{align*}
proving \eqref{eq:wprop_wef_n_agents_u_simple_second_numerator}.
Otherwise, $k-k' \geq 2$.
So, $k-k'-q_k \geq 1$, and thus, $2(k-k'-q_k) \geq k-k'-q_k+1$.
Now,
\begin{align*}
    &\frac{1}{\beta w_{k'+1}}\left(\beta(\rho+\sigma) - \Wcomplement_{k'}(q_k(k-k'-q_k+1))\right) \\
    &\qquad= \beta^2q_k + (k-k')(k-k'-q_k) - \beta q_k(k-k'-q_k+1) \\
    &\qquad= \left(\beta-\frac{k-k'-q_k+1}{2}\right)^2q_k - \left(\frac{k-k'-q_k+1}{2}\right)^2q_k \\
    &\qquad\qquad+ (k-k')(k-k'-q_k) \\
    &\qquad\geq (k-k')(k-k'-q_k) - q_k(k-k'-q_k)^2 \tag{since $0 < k-k'-q_k+1 \leq 2(k-k'-q_k)$}\\
    &\qquad= ((k-k')-q_k(k-k'-q_k))(k-k'-q_k) \\
    &\qquad= ((1-q_k)(k-k')+q_k^2)(k-k'-q_k) \\
    &\qquad> 0.
\end{align*}
Hence, we have proven \eqref{eq:wprop_wef_n_agents_u_simple_second_numerator} in both cases.

Combining \eqref{eq:wprop_wef_n_agents_u_simple_denominator}, \eqref{eq:wprop_wef_n_agents_u_simple_numerator}, and \eqref{eq:wprop_wef_n_agents_u_simple_second_numerator}, we get
\begin{align*}
    \frac{Wq_k(k-k'-q_k+1)}{\left(\Wsqrt_k\right)^2 - W_kq_k + Wq_k} < \frac{\beta\tau + \beta(\rho+\sigma)}{\rho+\sigma+\tau} = \beta,
\end{align*}
thereby proving \eqref{eq:wprop_wef_n_agents_u_simple_U_B}.
\end{proof}

\subsection{Proof of Theorem \texorpdfstring{\ref{thm:wprop_n_agents_w}}{3.3} (cont.)}

\wpropnagentsw*

The lower bound proof is given in \cref{sec:wprop}.
To prove the upper bound, we require the following lemma.

\begin{lemma}
\label{lem:wef_n_agents_w_h_k}
Let $Q \subseteq N$ and $Q, N \setminus Q \neq \varnothing$.
Denote ${i_Q} = \max Q$,
\[
    r_Q = \clamp\left(\frac{\Wcomplement_Q + w_{i_Q}}{w_{i_Q} + \sqrt{w_{i_Q}^2 + \frac{w_{i_Q} \Wsquared_Q}{\Wcomplement_Q} \left(1 + \frac{w_{i_Q}}{\Wcomplement_Q}\right)}}\right),
\]
and let $h_Q: [0, 1] \to \R$ be a function such that for each $x \in [0, 1]$,
\[
    h_Q(x) = \frac{Wx\left(\Wcomplement_Q + w_{i_Q}(1 - x)\right)}{\Wcomplement_Q^2 + \Wsquared_Qx}.
\]
Then, $h_Q(x) \leq h_Q(r_Q)$ for any $x \in [0, 1]$.
\end{lemma}

\begin{proof}
For simplicity, write $i = i_Q$.
Taking the derivative of $h_Q$,
\begin{align*}
    h_Q'(x) &= \frac{W\left(\Wcomplement_Q + w_{i}(1 - 2x)\right)}{\Wcomplement_Q^2 + \Wsquared_Qx} \\
    &\qquad- \frac{\Wsquared_QWx\left(\Wcomplement_Q + w_{i}(1 - x)\right)}{\left(\Wcomplement_Q^2 + \Wsquared_Qx\right)^2} \\
    &= \frac{W\left(\Wcomplement_Q^2\left(\Wcomplement_Q + w_{i}(1 - 2x)\right)-\Wsquared_Q w_{i} x^2\right)}{\left(\Wcomplement_Q^2 + \Wsquared_Qx\right)^2}.
\end{align*}
The quadratic equation $\Wcomplement_Q^2(\Wcomplement_Q + w_{i}(1 - 2x))-\Wsquared_Q w_{i} x^2 = 0$ has a unique positive root
\begin{align*}
    x_+ &= \frac{-\Wcomplement_Qw_{i} + \sqrt{\Wcomplement_Q^2w_{i}^2 + \Wsquared_Q w_{i}(\Wcomplement_Q+w_{i})}}{\Wsquared_Q w_{i} / \Wcomplement_Q} \\
    &= \frac{\Wcomplement_Q+w_{i}}{w_{i} + \sqrt{w_{i}^2 + \frac{w_{i}\Wsquared_Q}{\Wcomplement_Q} \left(1+\frac{w_{i}}{\Wcomplement_Q}\right)}}.
\end{align*}
So, $h_Q'(x) > 0$ if and only if $x < x_+$.
In other words, $h_Q$ attains its maximum at $r_Q = \min\{1, x_+\} = \clamp(x_+)$.
\end{proof}

We next find an upper bound for the weighted price of WEF, which subsequently serves as an upper bound for the weighted price of WPROP, since any WEF allocation also satisfies WPROP.

\begin{lemma}
\label{lem:wef_n_agents_w_upper}
For any $Q \subseteq N$ with $Q, N \setminus Q \neq \varnothing$, let $i_Q = \max Q$ and
\[
    r_Q = \clamp\left(\frac{\Wcomplement_Q + w_{i_Q}}{w_{i_Q} + \sqrt{w_{i_Q}^2 + \frac{w_{i_Q} \Wsquared_Q}{\Wcomplement_Q} \left(1 + \frac{w_{i_Q}}{\Wcomplement_Q}\right)}}\right).
\]
The weighted price of WEF is at most
\[
    \max_{Q \in 2^N \setminus \{\varnothing, N\}} \left(\frac{Wr_Q\left(\Wcomplement_Q + w_{i_Q}(1 - r_Q)\right)}{\Wcomplement_Q^2 + \Wsquared_Qr_Q}\right).
\]
\end{lemma}

\begin{proof}
It suffices to show that for any instance $\mathcal{I}$ and allocation~$\mathcal{A}^*$ of this instance, there exists a WEF allocation $\mathcal{A}$ for the same instance such that
\begin{equation}
\label{eq:wef_n_agents_w_upper}
\frac{\sum_{i=1}^n w_iu_i(A^*_i)}{\sum_{i=1}^n w_iu_i(A_i)} \leq \max_{Q \in 2^N \setminus \{\varnothing, N\}} \left(\frac{Wr_Q(\Wcomplement_Q + w_{i_Q}(1 - r_Q))}{\Wcomplement_Q^2 + \Wsquared_Qr_Q}\right).
\end{equation}
Henceforth, fix the instance $\mathcal{I}$ and allocation $\mathcal{A}^*$ arbitrarily.
Let $\mathcal{A}$ be a WEF allocation satisfying the condition in \cref{lem:wef_high_utilities}, i.e.,
\begin{equation}
\label{eq:wef_n_agents_w_upper_high_utilities}
    \sum_{i=1}^n \frac{w_i u_i(A^*_i)}{u_i(A_i)} \leq W.
\end{equation}

Suppose that $\flatfrac{\left(\sum_{i=1}^n w_iu_i(A^*_i)\right)}{\left(\sum_{i=1}^n w_iu_i(A_i)\right)} \leq 1$.
Let $Q = \{1\}$, and let $r_Q$ and $h_Q$ be as defined in \cref{lem:wef_n_agents_w_h_k}.
Observe that
\begin{align*}
    h_Q(1) = \frac{W(W-1)}{(W-1)^2 + 1}
    &= \frac{W^2-W}{W^2-2W+2} \\
    &\geq \frac{W^2-W}{W^2-W} \tag{since $W-2 \geq 0$} \\
    &= 1.
\end{align*}
Furthermore, by \cref{lem:wef_n_agents_w_h_k},
\begin{align*}
    h_Q(1) \leq h_Q(r_Q)
    &\leq \max_{{Q'} \in 2^N \setminus \{\varnothing, N\}} h_{Q'}(r_{Q'}),
\end{align*}
proving \eqref{eq:wef_n_agents_w_upper}.
We can now assume that
\begin{equation}
\label{eq:wef_n_agents_w_upper_price>1}
    \frac{\sum_{i=1}^n w_iu_i(A^*_i)}{\sum_{i=1}^n w_iu_i(A_i)} > 1.
\end{equation}

Define a set
\begin{alignat*}{2}
    X = \Biggl\{(x_1, \dots, x_n, y_1, \dots, y_n) \in \R^{2n} : &\sum_{i=1}^n \frac{w_ix_i}{y_i} \leq W, \\
    &0 \leq x_i \leq 1 \text{ for all } i \in N, & \\
    &\frac{w_i}{W} \leq y_i \leq 1 \text{ for all } i \in N & \Biggr\}.
\end{alignat*}
Note that set $X$ is closed and bounded.
So, we can define
\begin{align*}
    (b_1, \dots, b_n, c_1, \dots, c_n) \in \argmax_{(x_1, \dots, x_n, y_1, \dots, y_n) \in X} \, \frac{\sum_{i=1}^n  w_ix_i}{\sum_{i=1}^n  w_iy_i}.
\end{align*}
Observe also that $(u_1(A^*_1), \dots, u_n(A^*_n), u_1(A_1), \dots, u_n(A_n)) \in X$ by \cref{lem:wef_high_utilities}, and since allocation $\mathcal{A}$ satisfies WEF, and thus, WPROP.
Hence,
\begin{equation}
\label{eq:wef_n_agents_w_upper_price}
    \frac{\sum_{i=1}^n w_iu_i(A^*_i)}{\sum_{i=1}^n w_iu_i(A_i)} \leq \frac{\sum_{i=1}^n w_ib_i}{\sum_{i=1}^n w_ic_i}.
\end{equation}

To find an upper bound for the numerator term $\sum_{i=1}^n w_ib_i$, consider the \fracknapsack{} problem with capacity~$W$ and $n$ items, where the $i$-th item has weight $w_i/c_i$ and value $w_i$.
Let $i_1, i_2, \dots, i_n$ be distinct agents with $c_{i_1} \geq c_{i_2} \geq \dots \geq c_{i_n}$ and
let
\[
    j = \max \left\{t \in N : \sum_{s=1}^t \frac{w_{i_s}}{c_{i_s}} \leq W\right\}.
\]
Then, a greedy solution to the above \fracknapsack{} instance is given by
\[
    z_{i_t} =
    \begin{dcases}
        1 &\text{if $t \leq j$;} \\
        \frac{c_{i_{j+1}}}{w_{i_{j+1}}}\left(W - \sum_{s=1}^j \frac{w_{i_s}}{c_{i_s}}\right) &\text{if $t=j+1$;} \\
        0 &\text{otherwise.}
    \end{dcases}
\]
Note that $j \leq n-1$.
Suppose otherwise.
Then, $\sum_{i=1}^n w_i/c_i \leq W$.
Since $c_i \leq 1$ for each $i \in N$, we have $\sum_{i=1}^n w_i/c_i \geq \sum_{i=1}^n w_i = W$.
Hence, $\sum_{i=1}^n w_i/c_i = W$, and $c_i = 1$ for each $i \in N$.
Subsequently, $\sum_{i=1}^n w_i c_i = W$, so $\flatfrac{\left(\sum_{i=1}^n w_i b_i\right)}{\left(\sum_{i=1}^n w_i c_i\right)} \leq W/W = 1$.
However, this contradicts the fact that $\flatfrac{\left(\sum_{i=1}^n w_i b_i\right)}{\left(\sum_{i=1}^n w_i c_i\right)} > 1$ by \eqref{eq:wef_n_agents_w_upper_price>1} and \eqref{eq:wef_n_agents_w_upper_price}.
Thus, we must have $j \leq n-1$.

Denote $P = \{i_1, \dots, i_j\}$, $\ell = i_{j+1}$, and $W_P = \sum_{i \in P} w_i$.
So, the maximum total value in the \fracknapsack{} problem is
\begin{equation}
\label{eq:wef_n_agents_w_upper_knapsack_value}
\begin{aligned}
    \sum_{i=1}^n w_iz_i &= \sum_{t=1}^j w_{i_t} + c_{i_{j+1}}\left(W - \sum_{s=1}^j \frac{w_{i_s}}{c_{i_s}}\right) \\
    &= W_P + c_\ell\left(W - \sum_{i \in P} \frac{w_i}{c_i}\right).
\end{aligned}
\end{equation}
Now note that $\sum_{i=1}^n w_ib_i \leq \sum_{i=1}^n w_iz_i$ since it is possible to include a $b_i \in [0, 1]$ fraction of each item $i \in N$ without exceeding the knapsack's capacity by the choice of $(b_1, \dots, b_n)$.
On the other hand, since $(z_1, \dots, z_n, c_1, \dots, c_n) \in X$, $\flatfrac{\left(\sum_{i=1}^n w_ib_i\right)}{\left(\sum_{i=1}^n w_ic_i\right)} \geq \flatfrac{\left(\sum_{i=1}^n w_iz_i\right)}{\left(\sum_{i=1}^n w_ic_i\right)}$, or equivalently, $\sum_{i=1}^n w_ib_i \geq \sum_{i=1}^n w_iz_i$.
Thus, $\sum_{i=1}^n w_ib_i = \sum_{i=1}^n w_iz_i$.
Therefore, we can assume without loss of generality that
\begin{equation}
\label{eq:wef_n_agents_w_upper_bz}
    (b_1, \dots, b_n) = (z_1, \dots, z_n).
\end{equation}

Let $Q = N \setminus P = \{i_{j+1}, i_{j+2}, \dots, i_n\}$ and $\Wsquared_{N'} = \sum_{i \in N'} w_i^2$ for any $N' \subseteq N$. For the next step, we claim that
\begin{equation}
\label{eq:wef_n_agents_w_upper_c}
    \sum_{i=1}^n w_ic_i = \sum_{i \in P \cup \{\ell\}} w_ic_i + \frac{\Wsquared_{Q \setminus \{\ell\}}}{W}.
\end{equation}
The fact that the left-hand sum is at least the right-hand expression follows directly from the choice of $(c_1, \dots, c_n)$.
For the other direction of inequality, consider $(c'_1, \dots, c'_n)$ where $c'_i = c_i$ if $i \in P \cup \{\ell\}$ and $c'_i = w_i/W$ if $i \in {Q \setminus \{\ell\}}$.
Observe that since $z_i = 0$ when $i \in {Q \setminus \{\ell\}}$,
\begin{align*}
    \sum_{i=1}^n \frac{w_iz_i}{c'_i} &= \sum_{i \in P \cup \{\ell\}} \frac{w_iz_i}{c_i} + \sum_{i \in {Q \setminus \{\ell\}}} \frac{w_iz_i}{w_i/W} \\
    &= \sum_{i \in P \cup \{\ell\}} \frac{w_iz_i}{c_i} \\
    &=\sum_{i=1}^n \frac{w_iz_i}{c_i} \\
    &= W.
\end{align*}
As a result,
\[
    \left(z_1, \dots, z_n, c'_1, \dots, c'_n\right) \in X.
\]
By \eqref{eq:wef_n_agents_w_upper_bz},
\[
    \frac{\sum_{i=1}^n w_iz_i}{\sum_{i \in P \cup \{\ell\}} w_ic_i + \Wsquared_{Q \setminus \{\ell\}}/W} = \frac{\sum_{i=1}^n w_iz_i}{\sum_{i=1}^n w_ic'_i}
    \leq \frac{\sum_{i=1}^n w_iz_i}{\sum_{i=1}^n w_ic_i},
\]
thereby proving equation \eqref{eq:wef_n_agents_w_upper_c}.

By \eqref{eq:wef_n_agents_w_upper_knapsack_value}, \eqref{eq:wef_n_agents_w_upper_bz}, and \eqref{eq:wef_n_agents_w_upper_c}, we have
\begin{align*}
    \frac{\sum_{i=1}^n w_ib_i}{\sum_{i=1}^n w_ic_i}
    &= \frac{W_P + c_\ell\left(W - \sum_{i \in P} w_i/c_i\right)}{\sum_{i \in P \cup \{\ell\}} w_ic_i + \Wsquared_{Q \setminus \{\ell\}}/W}.
\end{align*}
Substituting
\[
    \beta = \sum_{i \in P} w_ic_i + \frac{\Wsquared_{Q \setminus \{\ell\}}}{W}
    \quad\text{and}\quad 
    \gamma = W - \sum_{i \in P} \frac{w_i}{c_i},
\]
we get
\begin{equation}
\label{eq:wef_n_agents_w_upper_beta_gamma}
    \frac{\sum_{i=1}^n w_ib_i}{\sum_{i=1}^n w_ic_i} = \frac{W_P + \gamma c_\ell}{\beta + w_\ell c_\ell}
    = \frac{\gamma}{w_\ell} + \frac{W_P - \beta\gamma/w_\ell}{\beta + w_\ell c_\ell}.
\end{equation}
Assume for the sake of contradiction that $W_P < \beta\gamma/w_\ell$.
If $c_\ell < 1$, let  $\gamma' = \min\{w_\ell, \gamma\}$.
Since we also have $c_{\ell} = w_{\ell}z_{\ell}/\gamma < w_\ell/\gamma$, it holds that  $c_{\ell} < \gamma'/\gamma$.
So,
\begin{align*}
    \frac{\sum_{i=1}^n w_ib_i}{\sum_{i=1}^n w_ic_i} 
    &< \frac{\gamma}{w_\ell} + \frac{W_P - \beta\gamma/w_\ell}{\beta + w_\ell \gamma'/\gamma} \\
    &= \frac{W_P+\gamma'}{\beta+w_\ell\gamma'/\gamma} \\
    &= \frac{\sum_{i \in N \setminus \{\ell\}} w_iz_i + \gamma'}{\sum_{i \in N \setminus \{\ell\}} w_ic_i + w_\ell\gamma'/\gamma}. \tag{since $z_i = 0$ for all $i \in N \setminus (P \cup \{\ell\})$}
\end{align*}
Thus,
\[
    \left(z_1, \dots, z_{\ell-1},\frac{\gamma'}{w_\ell}, z_{\ell+1}, \dots, z_n, c_1, \dots, c_{\ell-1}, \frac{\gamma'}{\gamma}, c_{\ell+1}, \dots, c_n\right) \not\in X.
\]
Since $0 \leq \gamma'/w_\ell \leq 1$ and $w_{\ell}/W \leq c_{\ell} < \gamma'/\gamma \leq 1$, it follows that the first condition for the membership of $X$ is violated, i.e.,
\begin{alignat*}{2}
 &&\sum_{i \in N \setminus \{\ell\}} \frac{w_iz_i}{c_i} + \gamma &> W \\
 &\Leftrightarrow\quad&\sum_{i \in P} \frac{w_i}{c_i} + W - \sum_{i \in P} \frac{w_i}{c_i} &> W \tag{by definition of $z_i$ and $\gamma$} \\
 &\Leftrightarrow& W &> W,
\end{alignat*}
leading to a contradiction.
On the other hand, if $c_{\ell} = 1$, then $\gamma = w_\ell z_\ell < w_\ell$ since $z_\ell < 1$.
Observe also that $(c_1, \dots, c_n, c_1, \dots, c_n) \in X$, so $\sum_{i=1}^n w_ib_i/\sum_{i=1}^n w_ic_i \geq \sum_{i=1}^n w_ic_i/\sum_{i=1}^n w_ic_i = 1$.
Hence,
\begin{alignat*}{2}
    && \frac{\gamma}{w_\ell} + \frac{W_P - \beta\gamma/w_\ell}{\beta + w_\ell c_\ell} &\geq 1 \\
    &\Leftrightarrow& \frac{W_P - \beta\gamma/w_\ell}{\beta + w_\ell c_\ell} &\geq 1-\frac{\gamma}{w_\ell} \\
    &\Leftrightarrow& \frac{W_P - \beta\gamma/w_\ell}{\beta + w_\ell c_\ell} &\geq \frac{1}{w_\ell}\left(\frac{w_\ell}{c_\ell} - W + \sum_{i \in P} \frac{w_i}{c_i}\right) \tag{since $c_\ell = 1$} \\
    &&&= \frac{1}{w_\ell}\left(\sum_{t=1}^{j+1} \frac{w_{i_t}}{c_{i_t}} - W\right) \tag{by definition of $P$ and $\ell$} \\
    &&&> 0. \tag{by definition of $j$}
\end{alignat*}
Since $\beta+w_\ell c_\ell > 0$, we have $W_P > \beta\gamma/w_\ell$, contradicting our earlier assumption.
Hence, $W_P \geq \beta\gamma/w_\ell$.
So, by \eqref{eq:wef_n_agents_w_upper_beta_gamma} and since $c_\ell \geq w_\ell/W$ by the choice of $c_\ell$,
\begin{equation}
\label{eq:wef_n_agents_w_upper_c_ell}
\begin{aligned}
    \frac{\sum_{i=1}^n w_ib_i}{\sum_{i=1}^n w_ic_i} = \frac{\gamma}{w_\ell} + \frac{W_P - \beta\gamma/w_\ell}{\beta + w_\ell c_\ell}
    &\leq \frac{\gamma}{w_\ell} + \frac{W_P - \beta\gamma/w_\ell}{\beta + w_\ell^2/W} \\
    &= \frac{W_P + \gamma w_\ell/W}{\beta + w_\ell^2/W}.
\end{aligned}
\end{equation}

Next, let $r_Q$ and $h_Q$ be as defined in \cref{lem:wef_n_agents_w_h_k}.
We show that
\begin{equation}
\label{eq:wef_n_agents_w_upper_h_Q_upper_bound}
    \frac{\sum_{i=1}^n w_ib_i}{\sum_{i=1}^n w_ic_i} \leq h_Q(r_Q).
\end{equation}
To that end, observe that by the Cauchy--Schwarz inequality, 
\[
    W_P^2 = \left(\sum_{i\in P} w_i\right)^2 \leq \left(\sum_{i \in P} w_{i} c_{i}\right)\left(\sum_{i \in P} \frac{w_i}{c_i}\right) = \left(\sum_{i \in P} w_{i} c_{i}\right)\left(W-\gamma\right).
\]
Therefore,
\[
    \beta = \sum_{i \in P} w_ic_i + \frac{\Wsquared_{Q \setminus \{\ell\}}}{W} \geq \frac{W_P^2}{W-\gamma} + \frac{\Wsquared_{Q \setminus \{\ell\}}}{W}.
\]
Subsequently, by \eqref{eq:wef_n_agents_w_upper_c_ell},
\begin{align*}
    \frac{\sum_{i=1}^n w_ib_i}{\sum_{i=1}^n w_ic_i} &\leq \frac{W_P + \gamma w_\ell/W}{\beta + w_\ell^2/W}
    \leq \frac{W_P + \frac{\gamma w_\ell}{W}}{\frac{W_P^2}{W-\gamma} + \frac{\Wsquared_Q}{W}}
    \leq \frac{W_P + \frac{\gamma}{W}\max_{i \in Q} w_i}{\frac{W_P^2}{W-\gamma} + \frac{\Wsquared_Q}{W}}.
\end{align*}
Then, if $k = \max Q$ and $x = 1-\gamma/W$,
\begin{align*}
    \frac{\sum_{i=1}^n w_ib_i}{\sum_{i=1}^n w_ic_i} &\leq \frac{W_P +  w_k(1-x)}{\frac{W_P^2}{Wx} + \frac{\Wsquared_Q}{W}} \\
    &= \frac{Wx(W_P+w_k(1-x))}{W_P^2 + \Wsquared_Qx} \\
    &= \frac{Wx(\Wcomplement_Q+w_k(1-x))}{\Wcomplement_Q^2 + \Wsquared_Qx} \tag{since $P = N \setminus Q$} \\
    &= h_Q(x) \\
    &\leq h_Q(r_Q),
\end{align*}
proving \eqref{eq:wef_n_agents_w_upper_h_Q_upper_bound}.
To complete the proof, observe that $Q \subseteq N$, $\ell = i_{j+1} \in Q$, and $i_j \in P = N \setminus Q$. So, $Q \in 2^N \setminus \{\varnothing, N\}$.
Therefore,
\[
    \frac{\sum_{i=1}^n w_ib_i}{\sum_{i=1}^n w_ic_i} \leq h_Q(r_Q) \leq \max_{{Q'} \in 2^N \setminus \{\varnothing, N\}} h_{Q'}(r_{Q'}),
\]
which gives the required upper bound.
\end{proof}

Finally, we use the following lemma to demonstrate that the upper bound given in \cref{lem:wef_n_agents_w_upper} coincides with the bound given in \cref{thm:wprop_n_agents_w}.

\begin{lemma}
\label{lem:wef_n_agents_w_maximizing_Q}
For any $Q \subseteq N$ with $Q, N \setminus Q \neq \varnothing$, let ${i_Q} = \max Q$,
\[
    r_Q = \clamp\left(\frac{\Wcomplement_Q + w_{i_Q}}{w_{i_Q} + \sqrt{w_{i_Q}^2 + \frac{w_{i_Q} \Wsquared_Q}{\Wcomplement_Q} \left(1 + \frac{w_{i_Q}}{\Wcomplement_Q}\right)}}\right),
\]
and $h_Q: [0, 1] \to \R$ be a function such that for each $x \in [0, 1]$,
\[
    h_Q(x) = \frac{Wx\left(\Wcomplement_Q + w_{i_Q}(1 - x)\right)}{\Wcomplement_Q^2 + \Wsquared_Qx}.
\]
Then, there exists some $k \in [n-1]$ such that
\[
    \max_{Q \in 2^N \setminus \{\varnothing, N\}} h_Q(r_Q) = h_{[k]}(r_{[k]}).
\]
\end{lemma}

\begin{proof}
For convenience, we shall also define $r_Q$ and $h_Q$ when $Q \in \{\emptyset, N\}$:
\[
    r_{\emptyset} = 1 \qquad\text{and}\qquad
    r_N = 0,
\]
and for all $x \in [0, 1]$,
\[
    h_{\emptyset}(x) = x \qquad\text{and}\qquad
    h_N(x) = \frac{Ww_n(1-x)}{\Wsquared}.
\]
Observe that for each $Q \in \{\emptyset, N\}$, $h_Q$ is maximized at $x = r_Q$.
In other words, the claim in \cref{lem:wef_n_agents_w_h_k} holds even when $Q \in \{\emptyset, N\}$.

Now fix $Q \in 2^N \setminus \{\varnothing, N\}$ maximizing $h_Q(r_Q)$; if there are multiple such~$Q$, choose one that minimizes $\max Q$.
It is easy to verify that 
\[
    h_{[n-1]}(r_{[n-1]}) \geq h_{[n-1]}(1) = h_N(r_N) = \frac{Ww_n}{\Wsquared} \geq 1 = h_{\emptyset}(r_{\emptyset}).
\]
Hence, we also have $h_Q(r_Q) \geq h_N(r_N) \geq h_{\emptyset}(r_{\emptyset})$.

If $Q = [k]$ for some $k \in [n-1]$, then we are done.
Otherwise, there exist some $i, j$ such that $i = \max Q$, $j < i$, and $j \not\in Q$.
In this case, we claim that for $Q' = Q \cup \{j\} \setminus \{i\}$, we have $h_Q(r_Q) \leq h_{Q'}(r_{Q'})$.
Since $\max Q' < i = \max Q$, this contradicts the assumption that $Q$ minimizes $\max Q$ (subject to the constraint that $Q$ maximizes $h_Q(r_Q)$).
We consider several cases.

\medskip
\textsc{Case 1:}
If $w_i = w_j$, then clearly, $h_{Q'}(r_{Q'}) = h_Q(r_Q)$.

\medskip
\textsc{Case 2:}
Suppose that $r_Q = 1$ and $w_j < w_i$.
Since $Q$ maximizes $h_Q(r_Q)$ and by \cref{lem:wef_n_agents_w_h_k}, we have that $h_Q(1) = h_Q(r_Q) \geq h_{Q \cup \{j\}}(r_{Q \cup \{j\}}) \geq h_{Q \cup \{j\}}(1)$.
Therefore,
\begin{align*}
    0 &\geq h_{Q \cup \{j\}}(1) - h_Q(1) \\
    &= \frac{W(\Wcomplement_{Q \cup \{j\}})}{(\Wcomplement_{Q \cup \{j\}})^2 + \Wsquared_{Q \cup \{j\}}} - \frac{W\Wcomplement_Q}{\Wcomplement_Q^2 + \Wsquared_Q} \\
    &= \frac{WW_{N \setminus Q}\left(2w_jW_{N \setminus Q} - 2w_j^2\right) - Ww_j\left(W_{N \setminus Q}^2 + \Wsquared_Q\right)}{\left(W_{N \setminus (Q \cup \{j\})}^2 + \Wsquared_{Q \cup \{j\}}\right)\left(W_{N \setminus Q}^2 + \Wsquared_Q\right)} \tag{since $\Wcomplement_Q = W_{N \setminus Q}$ and $W_{Q \cup \{j\}} = W_Q + w_j$} \\
    &= \frac{Ww_j\left(W_{N \setminus Q}^2 - 2w_jW_{N \setminus Q} - \Wsquared_Q\right)}{\left(W_{N \setminus (Q \cup \{j\})}^2 + \Wsquared_{Q \cup \{j\}}\right)\left(W_{N \setminus Q}^2 + \Wsquared_Q\right)}.
\end{align*}
In short, we have
\begin{equation}
\label{eq:wef_n_agents_w_maximizing_Q_case_1_nonpos}
    W_{N \setminus Q}^2 - 2w_jW_{N \setminus Q} - \Wsquared_Q \leq 0.
\end{equation}
Similarly, we have $h_Q(1) = h_Q(r_Q) \geq h_{Q'}(r_{Q'}) \geq h_{Q'}(1)$.
Hence,
\begin{align*}
    0 &\geq h_{Q'}(1) - h_Q(1) \\
    &= \frac{W\left(\Wcomplement_{Q \cup \{j\} \setminus \{i\}}\right)}{\left(\Wcomplement_{Q \cup \{j\} \setminus \{i\}}\right)^2 + \Wsquared_{Q \cup \{j\} \setminus \{i\}}} - \frac{W\Wcomplement_Q}{\Wcomplement_Q^2 + \Wsquared_Q} \tag{since $Q' = Q \cup \{j\} \setminus \{i\}$} \\
    &= \frac{WW_{N \setminus Q}\left(2(w_j-w_i)W_{N \setminus Q} - 2w_j^2 + 2w_jw_i\right)}{\left(W_{N \setminus (Q \cup \{j\} \setminus \{i\})}^2 + \Wsquared_{Q \cup \{j\} \setminus \{i\}}\right)\left(W_{N \setminus Q}^2 + \Wsquared_Q\right)} \\
    &\qquad- \frac{W(w_j-w_i)}{W_{N \setminus (Q \cup \{j\} \setminus \{i\})}^2 + \Wsquared_{Q \cup \{j\} \setminus \{i\}}}\tag{since $\Wcomplement_Q = W_{N \setminus Q}$ and $W_{Q \cup \{j\} \setminus \{i\}} = W_Q + w_j - w_i$} \\
    &= \frac{W(w_j-w_i)\left(W_{N \setminus Q}^2 - 2w_jW_{N \setminus Q} - \Wsquared_Q\right)}{\left(W_{N \setminus (Q \cup \{j\} \setminus \{i\})}^2 + \Wsquared_{Q \cup \{j\} \setminus \{i\}}\right)\left(W_{N \setminus Q}^2 + \Wsquared_Q\right)}.
\end{align*}
Since $w_j < w_i$ by the case assumption, we have
\begin{equation}
\label{eq:wef_n_agents_w_maximizing_Q_case_1_nonneg}
    W_{N \setminus Q}^2 - 2w_jW_{N \setminus Q} - \Wsquared_Q \geq 0.
\end{equation}
From \eqref{eq:wef_n_agents_w_maximizing_Q_case_1_nonpos} and \eqref{eq:wef_n_agents_w_maximizing_Q_case_1_nonneg}, we get
\[
    W_{N \setminus Q}^2 - 2w_jW_{N \setminus Q} - \Wsquared_Q = 0.
\]
Hence, $h_Q(r_Q) = h_Q(1) = h_{Q'}(1) \leq h_{Q'}(r_{Q'})$.

\medskip
\textsc{Case 3:} Suppose that $r_Q < 1$ and $w_j < w_i$.
Recall from the proof of \cref{lem:wef_n_agents_w_h_k} that in this case, $r_Q$ is the root of equation $\Wcomplement_Q^2(\Wcomplement_Q + w_i(1 - 2x))-\Wsquared_Q w_i x^2 = 0$.
For the sake of readability, denote $P = N \setminus Q$ and $r = r_Q$.
Then,
\begin{equation}
\label{eq:wef_n_agents_w_maximizing_Q_case_2_root}
    W_P^2(W_P + w_i(1 - 2r))-\Wsquared_Q w_i r^2 = 0.
\end{equation}
Rearranging the equation gives
\[
    \Wsquared_Q r = \frac{W_P^2(W_P + w_i(1 - 2r))}{rw_i}.
\]
Consequently,
\begin{equation}
\label{eq:wef_n_agents_w_maximizing_Q_case_2_h_Q}
\begin{aligned}
    h_Q(r) &= \frac{Wr(W_P + w_i(1 - r))}{W_P^2 + \Wsquared_Qr} \\
    &= \frac{Wr^2w_i(W_P + w_i(1 - r))}{W_P^2rw_i + W_P^2(W_P + w_i(1 - 2r))} \\
    &= \frac{Wr^2w_i(W_P + w_i(1 - r))}{W_P^2(W_P + w_i(1 - r))} \\
    &= \frac{Wr^2w_i}{W_P^2}.
\end{aligned}
\end{equation}
Since $\Wcomplement_{Q \cup \{j\}} = W_{P \setminus \{j\}}$ and $\max (Q \cup \{j\}) = \max Q = i$,
\begin{align*}
    &h_{Q \cup \{j\}}\left(\frac{W_{P \setminus \{j\}} r}{W_P}\right) \\
    &\qquad= \frac{W r \left(W_{P \setminus \{j\}} + w_i\left(1 - \frac{W_{P \setminus \{j\}} r}{W_P}\right)\right)}{W_PW_{P \setminus \{j\}} + \Wsquared_{Q \cup \{j\}}r} \\
    &\qquad= \frac{W r \left(W_P-w_j + w_i\left(1 - r + \frac{w_jr}{W_P}\right)\right)}{W_P^2 - W_Pw_j + \Wsquared_{Q}r + w_j^2r} \tag{since $W_{P \setminus \{j\}} = W_P - w_j$ and $\Wsquared_{Q \cup \{j\}} = \Wsquared_{Q} + w_j^2$} \\
    &\qquad= \frac{Wr\left(\frac{\Wsquared_Qw_ir^2}{W_P^2} + w_ir - w_j + \frac{w_iw_jr}{W_P}\right)}{W_P^2 - W_Pw_j + \Wsquared_{Q}r + w_j^2r} \tag{by \eqref{eq:wef_n_agents_w_maximizing_Q_case_2_root}} \\
    &\qquad= \frac{Wr\left(w_ir\left(\Wsquared_Qr + W_P^2 + W_Pw_j \right) - W_P^2w_j\right)}{W_P^2\left(W_P^2 - W_Pw_j + \Wsquared_{Q}r + w_j^2r\right)} \\
    &\qquad= \frac{Wr^2w_i}{W_P^2} + \frac{Wr\left(w_ir\left(2W_Pw_j - w_j^2r\right) - W_P^2w_j\right)}{W_P^2\left(W_P^2 - W_Pw_j + \Wsquared_{Q}r + w_j^2r\right)} \\
    &\qquad= h_Q(r) + \frac{Ww_jr\left(2W_Pw_ir - w_iw_jr^2-W_P^2\right)}{W_P^2\left(W_P^2 - W_Pw_j + \Wsquared_{Q}r + w_j^2r\right)}. \tag{by \eqref{eq:wef_n_agents_w_maximizing_Q_case_2_h_Q}}
\end{align*}
By the choice of $Q$ and \cref{lem:wef_n_agents_w_h_k},
\[
    h_Q(r) = h_Q(r_Q) \geq h_{Q \cup \{j\}}(r_{Q \cup \{j\}}) \geq h_{Q \cup \{j\}}\left(\frac{W_{P \setminus \{j\}} r}{W_P}\right).
\]
Hence, we have
\begin{equation}
\label{eq:wef_n_agents_w_maximizing_Q_case_2b}
    2W_Pw_ir - w_iw_jr^2-W_P^2 \leq 0.
\end{equation}
On the other hand, observe that
\begin{align*}
    0 &\geq h_{Q \setminus \{i\}}(r_{Q \setminus \{i\}}) - h_Q(r_Q) \tag{by the choice of $Q$} \\
    &\geq h_{Q \setminus \{i\}}(1) - h_Q(r_Q) \tag{by \cref{lem:wef_n_agents_w_h_k}} \\
    &= \frac{W(\Wcomplement_{Q \setminus \{i\}})}{(\Wcomplement_{Q \setminus \{i\}})^2 + \Wsquared_{Q \setminus \{i\}}} - \frac{Wr^2w_i}{W_P^2} \tag{by \eqref{eq:wef_n_agents_w_maximizing_Q_case_2_h_Q}} \\
    &= \frac{W(W_P + w_i)}{W_P^2 + 2W_Pw_i + \Wsquared_{Q}} - \frac{Wr^2w_i}{W_P^2} \tag{since $\Wcomplement_{Q \setminus \{i\}} = W_{N \setminus (Q \setminus \{i\})} = W_{P \cup \{i\}} = W_P + w_i$} \\
    &= \frac{W(W_P^2(W_P+w_i)-\Wsquared_{Q}w_ir^2-w_ir^2(W_P^2 + 2W_Pw_i))}{W_P^2\left(W_P^2 + 2W_Pw_i + \Wsquared_{Q}\right)} \\
    &= \frac{W(2W_P^2w_ir - w_ir^2(W_P^2 + 2W_Pw_i))}{W_P^2\left(W_P^2 + 2W_Pw_i + \Wsquared_{Q}\right)} \tag{by \eqref{eq:wef_n_agents_w_maximizing_Q_case_2_root}}\\
    &= \frac{Ww_ir(2W_P-r(W_P+2w_i))}{W_P\left(W_P^2 + 2W_Pw_i + \Wsquared_{Q}\right)}.
\end{align*}
Hence, $2W_P-r(W_P+2w_i) \leq 0$, or equivalently,
\begin{equation}
\label{eq:wef_n_agents_w_maximizing_Q_case_2_r}
    r \geq \frac{2W_P}{W_P+2w_i}.
\end{equation}

We are now ready to prove that $h_Q(r_Q) \leq h_{Q'}(r_{Q'})$ where $Q' = Q \cup \{j\} \setminus \{i\}$.
For simplicity, denote $P' = N \setminus Q' = P \cup \{i\} \setminus \{j\}$.
Then, $\Wcomplement_{Q'} = W_{P'} = W_P + w_i - w_j$.
We consider two further subcases.

\textsc{Case 3a:} Suppose that $r(w_i-w_j) \leq (1-r)W_P$.
Then, we have $r(W_P + w_i - w_j)/W_P \leq 1$.
Now, we have
\begin{align*}
    &h_{Q'}(r_{Q'}) - h_Q(r_Q) \\
    &\quad\geq h_{Q'}\left(\frac{rW_{P'}}{W_P}\right) - h_Q(r) \tag{by \cref{lem:wef_n_agents_w_h_k} and $r = r_Q$} \\
    &\quad\geq \frac{W\left(\frac{rW_{P'}}{W_P}\right)\left(W_{P'} + w_j\left(1 - \frac{rW_{P'}}{W_P}\right)\right)}{W_{P'}^2 + \Wsquared_{Q'}\left(\frac{rW_{P'}}{W_P}\right)} - h_Q(r) \tag{since $\max Q' \geq j$} \\
    &\quad= \frac{Wr\left(W_P + w_i - w_jr\left(\frac{W_{P'}}{W_P}\right)\right)}{W_PW_{P'} + \Wsquared_{Q'}r}  - \frac{Wr^2w_i}{W_P^2} \tag{by \eqref{eq:wef_n_agents_w_maximizing_Q_case_2_h_Q}} \\
    &\quad= \frac{Wr\left(W_P^2(W_P+w_i) - W_PW_{P'}w_jr - W_PW_{P'}w_ir - \Wsquared_{Q'}w_ir^2\right)}{W_P^2\left(W_PW_{P'} + \Wsquared_{Q'}r\right)}.    
\end{align*}
To show that the numerator is non-negative, first rearrange the terms in \eqref{eq:wef_n_agents_w_maximizing_Q_case_2_root} to get
$W_P^2(W_P+w_i) = \Wsquared_Q w_i r^2 + 2W_P^2w_ir$.
Then,
\begin{align*}
    &W_P^2(W_P+w_i) - W_PW_{P'}w_jr - W_PW_{P'}w_ir - \Wsquared_{Q'}w_ir^2 \\
    &\quad= \Wsquared_Qw_ir^2 + 2W_P^2w_ir - W_PW_{P'}(w_j+w_i)r - \Wsquared_{Q'}w_ir^2 \tag{by \eqref{eq:wef_n_agents_w_maximizing_Q_case_2_root}} \\
    &\quad=(w_i^2-w_j^2)w_ir^2 + W_P^2w_ir - W_P^2w_jr - W_P(w_i^2-w_j^2)r \tag{since $\Wsquared_Q = \Wsquared_{Q'}+w_i^2-w_j^2$ and $W_{P'} = W_P+w_i-w_j$} \\
    &\quad= r(w_i-w_j)\left((w_i+w_j)w_ir + W_P^2 - W_P(w_i+w_j)\right) \\
    &\quad\geq r(w_i-w_j)\left(W_P^2 + (w_i+w_j)\left(w_i\left(\frac{2W_P}{W_P+2w_i}\right) - W_P\right)\right) \tag{by \eqref{eq:wef_n_agents_w_maximizing_Q_case_2_r} and $w_i \geq w_j$} \\
    &\quad= \frac{W_P^2r(w_i-w_j)}{W_P+2w_i}(W_P+w_i-w_j) \\
    &\quad\geq 0. \tag{since $w_i \geq w_j$}
\end{align*}
Hence, we also have $h_Q(r_Q) \leq h_{Q'}(r_{Q'})$ in this case.

\textsc{Case 3b:} Suppose that $r(w_i-w_j) > (1-r)W_P$.
\begin{align*}
    &h_{Q'}(r_{Q'}) - h_Q(r_Q) \\
    &\;\geq h_{Q'}(1) - \frac{Wr^2w_i}{W_P^2} \tag{by \cref{lem:wef_n_agents_w_h_k} and \eqref{eq:wef_n_agents_w_maximizing_Q_case_2_h_Q}} \\
    &\;\geq \frac{W(W_P+w_i-w_j)}{(W_P+w_i-w_j)^2 + \Wsquared_Q + w_j^2 - w_i^2}  - \frac{Wr^2w_i}{W_P^2} \tag{since $\Wcomplement_{Q'} = W_P + w_i - w_j$ and $\Wsquared_{Q'} = \Wsquared_Q + w_j^2 - w_i^2$} \\
    &\;= \frac{W(W_P+w_i-w_j)}{W_P^2+2W_P(w_i-w_j)-2w_iw_j+2w_j^2+\Wsquared_Q}  - \frac{Wr^2w_i}{W_P^2} \\
    &\;= \frac{WW_P^2(W_P+w_i-w_j)}{W_P^2\left(W_P^2+2(W_P-w_j)(w_i-w_j)+\Wsquared_Q\right)} \\
    &\;\qquad- \frac{Ww_ir^2\left(W_P^2+2(W_P-w_j)(w_i-w_j)+\Wsquared_Q\right)}{W_P^2\left(W_P^2+2(W_P-w_j)(w_i-w_j)+\Wsquared_Q\right)} \\
    &\;= \frac{W\left(2W_P^2w_ir - W_P^2w_j - W_P^2w_ir^2 - 2w_ir^2(W_P-w_j)(w_i-w_j)\right)}{W_P^2\left(W_P^2+2(W_P-w_j)(w_i-w_j)+\Wsquared_Q\right)} \tag{by \eqref{eq:wef_n_agents_w_maximizing_Q_case_2_root}}.
\end{align*}
To show that the numerator is non-negative, observe that
\begin{align*}
    &2W_P^2w_ir - W_P^2w_j - W_P^2w_ir^2 - 2w_ir^2(W_P-w_j)(w_i-w_j) \\
    &\qquad= W_P^2((w_i-w_j) - w_i(1 - r)^2) - 2w_ir^2(W_P-w_j)(w_i-w_j) \\
    &\qquad= (w_i-w_j)(W_P^2 - 2w_ir^2(W_P - w_j)) - W_P^2w_i(1-r)^2 \\
    &\qquad\geq (w_i-w_j)(2W_Pw_ir - 2w_ir^2W_P) - W_P^2w_i(1-r)^2 \tag{since $W_P^2 + w_iw_jr^2 \geq 2W_Pw_ir$ by \eqref{eq:wef_n_agents_w_maximizing_Q_case_2b} and $w_iw_jr^2 \geq 0$} \\
    &\qquad= 2W_Pw_ir(w_i-w_j)(1-r) - W_P^2w_i(1-r)^2 \\
    &\qquad= W_Pw_i(1-r)\Big(2r(w_i-w_j)-W_P(1-r)\Big) \\
    &\qquad> 0. \tag{by the case assumption}
\end{align*}
Therefore, we also have $h_Q(r_Q) \leq h_{Q'}(r_{Q'})$ in this case, thereby completing the proof.
\end{proof}

The upper bound proof for \cref{thm:wprop_n_agents_w} follows from \cref{lem:wef_n_agents_w_upper,lem:wef_n_agents_w_maximizing_Q}.

\subsection{Proof of Corollary \texorpdfstring{\ref{cor:wprop_wef_n_agents_w_simple}}{3.4}}

\wpropwefnagentswsimple*

To prove \cref{cor:wprop_wef_n_agents_w_simple}, we use the following lemma.

\begin{lemma}
\label{lem:wprop_wef_n_agents_w_simple}
For any $k \in [n-1]$, let
\[
    r_k = \clamp\left(\frac{\Wcomplement_k + w_k}{w_{k} + \sqrt{w_k^2 + \frac{w_k \Wsquared_k}{\Wcomplement_k} \left(1 + \frac{w_k}{\Wcomplement_k}\right)}}\right).
\]
Furthermore, denote
\[
    B = \frac{W}{\sqrt{\Wsquared}}.
\]
Then,
\[
    \frac{B}{3} \leq \max_{k \in [n-1]} \left(\frac{Wr_k(\Wcomplement_k + w_{k}(1 - r_k))}{\Wcomplement_k^2 + r_k\Wsquared_k}\right) \leq B.
\]
\end{lemma}

\begin{proof}
\textsc{(Lower bound)}
For any $k \in [n-1]$, let $h_{[k]}$ be as defined in \cref{lem:wef_n_agents_w_h_k}.
Then, for any $x \in [0, 1]$,
\[
    h_{[k]}(x) = \frac{Wx(\Wcomplement_k + w_k(1 - x))}{\Wcomplement_k^2 + \Wsquared_kx},
\]
and for any $x \in [0, 1]$, $h_{[k]}(x) \leq h_{[k]}(r_k)$.
Therefore, we have
\[
    \max_{k \in [n-1]} \left(\frac{Wr_k(\Wcomplement_k + w_{k}(1 - r_k))}{\Wcomplement_k^2 + r_k\Wsquared_k}\right) = \max_{k \in [n-1]} h_{[k]}(r_k).
\]

Let $\ell = \max \{k \in [n-1] : 4\Wcomplement_k^2 \geq \Wsquared\}$;
note that $\ell$ is well-defined since $\Wsquared = w_1^2 + \sum_{i=2}^n w_i^2 \leq 2\Wcomplement_1^2 \leq 4\Wcomplement_1^2$.
We claim that $\Wcomplement_\ell^2 \leq \Wsquared$.
If $\ell = n-1$, then $\Wcomplement_\ell^2 = w_n^2 \leq \Wsquared$.
Otherwise,
\begin{align*}
    \Wcomplement_\ell^2 &= (\Wcomplement_{\ell+1}+w_{\ell+1})^2 \\
    &\leq (2\Wcomplement_{\ell+1})^2 \tag{since $\Wcomplement_{\ell+1} \geq w_{\ell+2} \geq w_{\ell+1}$} \\
    &< \Wsquared. \tag{by the choice of $\ell$}
\end{align*}

We have
\begin{align*}
    \max_{k \in [n-1]} h_{[k]}(r_k) &\geq h_{[\ell]}(r_\ell) \\
    &\geq h_{[\ell]}(1) \tag{by \cref{lem:wef_n_agents_w_h_k}}\\
    &= \frac{W\Wcomplement_\ell}{\Wcomplement_\ell^2 + \Wsquared_\ell} \\
    &\geq \frac{W\Wcomplement_\ell}{\Wcomplement_\ell^2 + \Wsquared} \tag{since $\Wsquared_\ell = \sum_{i=1}^\ell w_i^2 \leq \Wsquared$} \\
    &\geq \frac{W\Wcomplement_\ell}{\Wcomplement_\ell\sqrt{\Wsquared} + 2\Wcomplement_\ell\sqrt{\Wsquared}} \tag{since $\Wcomplement_\ell^2 \leq \Wsquared \leq 4\Wcomplement_\ell^2$} \\
    &= \frac{W}{3\sqrt{\Wsquared}} \\
    &= \frac{B}{3},
\end{align*}
which gives the required lower bound.

\medskip
\textsc{(Upper bound)}
Let $k \in [n-1]$.
Observe that
\[
    \Wsquared-\Wsquared_k = \sum_{i=k+1}^n w_i^2 \leq \left(\sum_{i=k+1}^n w_i\right)^2 = \Wcomplement_k^2.
\]
Hence,
\begin{align*}
    \Wcomplement_k\sqrt{\Wsquared} &\leq \Wcomplement_k\sqrt{\Wsquared_k + \Wcomplement_k^2} \\
    &\leq \frac{1}{2}\left(2\Wcomplement_k^2+\Wsquared_k\right) \tag{by the AM-GM inequality}\\
    &= \Wcomplement_k^2+\frac{1}{2}\Wsquared_k.
\end{align*}
Subsequently,
\begin{align*}
    r_k\Big(\Wcomplement_k + w_k(1-r_k)\Big) &\leq r_k\Big(\Wcomplement_k + \Wcomplement_k(1-r_k)\Big) \tag{since $\Wcomplement_k \geq w_{k+1} \geq w_k$} \\
    &= r_k(2-r_k)\Wcomplement_k \\
    &\leq \frac{r_k(2-r_k)}{\sqrt{\Wsquared}}\left(\Wcomplement_k^2+\frac{1}{2}\Wsquared_k\right) \\
    &\leq \frac{1}{\sqrt{\Wsquared}}\left(\Wcomplement_k^2 + r_k\Wsquared_k\right),
\end{align*}
where the last inequality holds since $r_k(2-r_k) = 1-(1-r_k)^2 \leq 1$ and $(2-r_k)/2 \leq 1$.
It follows that
\[
    \frac{Wr_k(\Wcomplement_k + w_{k}(1 - r_k))}{\Wcomplement_k^2 + r_k\Wsquared_k} \leq \frac{W}{\sqrt{\Wsquared}} = B.
\]
Since $k \in [n-1]$ is chosen arbitrarily, this is true in particular for the value $k$ that maximizes the leftmost expression, thereby proving the required upper bound.
\end{proof}

\section{Omitted Proofs from Section \texorpdfstring{\ref{sec:wef}}{4}}

We first establish that for any arbitrarily fixed allocation $\mathcal{A}^*$, there exists a WEF allocation where the agents' utilities in the two allocations are sufficiently close.

\wefhighutilities*

\begin{proof}
We begin by constructing a set of allocations that has a maximum weighted Nash welfare---where the weighted Nash welfare of an allocation $\mathcal{A}'$ is $\sum_{i=1}^n w_i \log(u_i(A'_i))$.
Let 
\[
    \mathcal{M} = \left\{\mathbf{x} \in [0, 1]^{n \times n} : \sum_{j=1}^n x_{i, j} = 1 \text{ for all } i \in [n]\right\}
\]
be the set of all $n \times n$ matrices where each row is an element of the standard $(n-1)$-simplex.
Set $\log 0 = -\infty$ and define a function $g: \mathcal{M} \to \R \cup \{-\infty\}$ such that for all $\mathbf{x} \in \mathcal{M}$,
\[
    g(\mathbf{x}) = \sum_{i=1}^n w_i \log \left(\sum_{j=1}^n x_{j, i}u_i(A^*_j)\right).
\]
Fix $\mathbf{a} \in \argmax_{\mathbf{x} \in \mathcal{M}} g(\mathbf{x})$; such $\mathbf{a}$ exists since set $\mathcal{M}$ is compact and function $g$ is upper semicontinuous (see, e.g., \citet[Theorem~2.43]{AliprantisBo06}).
Intuitively, $g(\mathbf{x})$ is the weighted Nash welfare of an allocation where the utility of each agent $i \in N$ is $\sum_{j=1}^n x_{j, i}u_i(A^*_j)$, and $g(\mathbf{a})$ is the maximum weighted Nash welfare among all such allocations.
We will show in particular that there exists an allocation $\mathcal{A}$ with utility $\sum_{j=1}^n a_{j, i}u_i(A^*_j)$ for each agent $i \in N$ (the same argument can be used to show that an allocation with utility $\sum_{j=1}^n x_{j, i}u_i(A^*_j)$ exists for any $\mathbf{x} \in \mathcal{M}$, although the existence of such an allocation is not required for the rest of the proof).
By definition of $\mathcal{M}$ and \cref{lem:stromquist_woodall}, for each $i \in N$, there exists a sequence of pairwise disjoint pieces $A_{i,1}, \dots, A_{i, n}$ such that:
\begin{itemize}
    \item $\bigcup_{j=1}^n A_{i, j} = A^*_i$, and
    \item for any $j, t \in N$, we have $u_t(A_{i, j}) = a_{i, j}u_t(A^*_i)$.
\end{itemize}
Then, we can construct an allocation $\mathcal{A}$ such that $A_i = \bigcup_{j=1}^n A_{j, i}$ for each~$i \in N$;
the utility of agent $i \in N$ is 
\begin{equation}
\label{eq:wef_n_agents_u_upper_wef_alloc}
    u_i(A_i) = \sum_{j=1}^n u_i(A_{j, i}) = \sum_{j=1}^n a_{j, i}u_i(A^*_j).
\end{equation}
For any $i \in N$, since $u_i(C) > 0$, there exists some $j \in N$ such that $u_i(A^*_j) > 0$.
Therefore, by the choice of $\mathbf{a}$, $g(\mathbf{a}) > -\infty$ and $u_i(A_i) > 0$ for all $i \in N$.

Let $i, j, t \in N$ with $i \neq j$.
For any $\lambda \in [0, 1]$, consider the matrix $\mathbf{a}^\lambda \in [0, 1]^{n \times n}$ such that for any $y, z \in N$,
\[
    a^\lambda_{y, z} =
    \begin{cases}
        a_{t, i} - \lambda a_{t, i} &\text{if $y = t$ and $z = i$;} \\
        a_{t, j} + \lambda a_{t, i} &\text{if $y = t$ and $z = j$;} \\
        a_{y, z} &\text{otherwise.}
    \end{cases}
\]
Note that $\sum_{z=1}^n a^\lambda_{y, z} = \sum_{z=1}^n a_{y, z} = 1$ for all $y \in N$.
So, $\mathbf{a}^\lambda \in \mathcal{M}$.
For each $\lambda \in [0, 1]$, let
\begin{align*}
    f(\lambda) = g(\mathbf{a}^\lambda) &= \sum_{z=1}^n w_z \log \left(\sum_{y=1}^n a^\lambda_{y, z}u_z(A^*_y)\right) \\
    &= \sum_{z\in N \setminus \{i, j\}} w_z \log \left(\sum_{y=1}^n a_{y, z}u_z(A^*_y)\right) \\
    &\qquad+ w_i \log \left(\sum_{y=1}^n a_{y, i}u_i(A^*_y) - \lambda a_{t, i}u_i(A^*_t)\right) \\
    &\qquad+ w_j \log \left(\sum_{y=1}^n a_{y, j}u_j(A^*_y) + \lambda a_{t, i}u_j(A^*_t)\right) \tag{by definition of $\mathbf{a}^\lambda$} \\
    &= \sum_{z\in N \setminus \{i, j\}} w_z \log \left(u_z(A_z)\right) \\
    &\qquad+ w_i \log \left(u_i(A_i) - \lambda u_i(A_{t, i})\right) \\
    &\qquad+ w_j \log \left(u_j(A_j) + \lambda u_j(A_{t, i})\right). \tag{by \eqref{eq:wef_n_agents_u_upper_wef_alloc} and definition of $A_{t, i}$}
\end{align*}
By the choice of $\mathbf{a}$, it follows that $f(0) = g(\mathbf{a}^0) = g(\mathbf{a})  \geq g(\mathbf{a}^\lambda) = f(\lambda)$ for any $\lambda \in [0, 1]$.
Hence, the right derivative of $f$ at $0$ is non-positive, i.e.,
\[
    f'_+(0) = - \frac{w_i u_i(A_{t, i})}{u_i(A_i)} + \frac{w_j u_j(A_{t, i})}{u_j(A_j)} \leq 0.
\]
Note also that $A_{t, i} = A^*_t \cap A_i$ and $A_{t, j} = A^*_t \cap A_j$.
So, the above inequality is equivalent to
\begin{equation}
\label{eq:wef_n_agents_u_upper_wef}
    \frac{w_i u_i(A^*_t \cap A_i)}{u_i(A_i)} \geq \frac{w_j u_j(A^*_t \cap A_i)}{u_j(A_j)}.
\end{equation}

Since inequality \eqref{eq:wef_n_agents_u_upper_wef} holds for all $i, j, t \in N$, it follows that for any $i, j \in N$,
\begin{alignat*}{2}
    &&\sum_{t=1}^n \frac{w_i u_i(A^*_t \cap A_i)}{u_i(A_i)} &\geq \sum_{t=1}^n \frac{w_j u_j(A^*_t \cap A_i)}{u_j(A_j)} \\
    &\Leftrightarrow &\frac{w_i u_i(A_i)}{u_i(A_i)} &\geq \frac{w_j u_j(A_i)}{u_j(A_j)} \\
    &\Leftrightarrow &\frac{u_j(A_j)}{w_j} &\geq \frac{u_j(A_i)}{w_i}.
\end{alignat*}
So, allocation $\mathcal{A}$ satisfies WEF.

Additionally, letting $t=j$ in inequality \eqref{eq:wef_n_agents_u_upper_wef} and summing over all $i, j \in N$ gives
\begin{alignat*}{2}
    &&\sum_{i=1}^n \sum_{j=1}^n \frac{w_i u_i(A^*_j \cap A_i)}{u_i(A_i)} &\geq \sum_{i=1}^n \sum_{j=1}^n \frac{w_j u_j(A^*_j \cap A_i)}{u_j(A_j)} \\
    &\Leftrightarrow &\sum_{i=1}^n \frac{w_i u_i(A_i)}{u_i(A_i)} &\geq \sum_{j=1}^n \frac{w_j u_j(A^*_j)}{u_j(A_j)} \\
    &\Leftrightarrow &W &\geq \sum_{j=1}^n \frac{w_j u_j(A^*_j)}{u_j(A_j)},
\end{alignat*}
proving the condition stated in the lemma.
\end{proof}

\subsection{Proof of Theorem \texorpdfstring{\ref{thm:wef_n_agents_u}}{4.1} (cont.)}
\label[appendix]{subsec:ap_wef_n_agents_u}

We begin with an observation similar to \cref{lem:wprop_n_agents_u_f_k}.

\begin{lemma}
\label{lem:wef_n_agents_u_g_k}
For any $k \in [n-1]$, let
\[
    q_k = \clamp\left(\frac{k+1}{1+\sqrt{1+\frac{(k+1)\Wcomplement_k}{\left(\Wsqrt_k\right)^2}}}\right),
\]
and $g_k : [0, 1] \to \R$ be a function such that for each $x \in [0, 1]$,
\[
    g_k(x) = \frac{Wx(k+1-x)}{\left(\Wsqrt_k\right)^2+\Wcomplement_kx}.
\]
Then, $g_k(x) \leq g_k(q_k)$ for any $x \in [0, 1]$.
\end{lemma}

\begin{proof}
Taking the derivative of $g_k$,
\begin{align*}
    g_k'(x) &= \frac{W(k+1-2x)}{\left(\Wsqrt_k\right)^2 + \Wcomplement_kx} - \frac{\Wcomplement_kWx(k+1-x)}{\left(\left(\Wsqrt_k\right)^2 + \Wcomplement_kx\right)^2} \\
    &= \frac{W\left(\left(\Wsqrt_k\right)^2(k+1-2x) - \Wcomplement_kx^2\right)}{\left(\left(\Wsqrt_k\right)^2 + \Wcomplement_kx\right)^2}.
\end{align*}
The quadratic equation $\left(\Wsqrt_k\right)^2(k+1-2x) - \Wcomplement_kx^2 = 0$ has a unique positive root
\begin{align*}
    x_+ &= \frac{-\left(\Wsqrt_k\right)^2 + \sqrt{\left(\Wsqrt_k\right)^4 + \Wcomplement_k\left(\Wsqrt_k\right)^2(k+1)}}{\Wcomplement_k} \\
    &= \frac{\Wcomplement_k\left(\Wsqrt_k\right)^2(k+1)}{\Wcomplement_k\left(\left(\Wsqrt_k\right)^2 + \sqrt{\left(\Wsqrt_k\right)^4 + \Wcomplement_k\left(\Wsqrt_k\right)^2(k+1)}\right)} \\
    &= \frac{(k+1)}{1 + \sqrt{1 + \frac{\Wcomplement_k(k+1)}{\left(\Wsqrt_k\right)^2}}}.
\end{align*}
So, $g_k'(x) > 0$ if and only if $x < x_+$.
In other words, $g_k$ attains its maximum at $q_k = \min\{1, x_+\} = \clamp(x_+)$.
\end{proof}

\wefnagentsu*

\begin{proof}[Proof of \cref{thm:wef_n_agents_u} (cont.)]
We continue the proof of \cref{thm:wef_n_agents_u} by proving the lower bound.
Pick $k \in [n-1]$ maximizing $g_k(q_k)$, where $g_k$ is as defined in \cref{lem:wef_n_agents_u_g_k}.
We shall construct an instance~$\mathcal{I}_k$ with piecewise constant utility functions as follows:
For any $j \in [k]$, let
\[
    \lambda_j = \frac{q_k\sqrt{w_j}}{\Wsqrt_k} = \frac{\sqrt{w_j}}{\sum_{i=1}^k\sqrt{w_i}} \cdot q_k
\]
and $C_j = [\sum_{i=1}^{j-1} \lambda_i, \sum_{i=1}^j \lambda_i)$.
\begin{itemize}
    \item For $i \in [k]$, $\mu_i(x) = 1/\lambda_i$ if $x \in C_i$ and $\mu_i(x) = 0$ otherwise.
    \item For $i \not\in [k]$, $\mu_i(x) = 1$.
\end{itemize}
Then, $u_i(S) = \int_S \mu_i(x) \dd{x}$ for any agent $i \in N$ and piece $S$.
Denote $\len(S) = \int_S 1 \dd{x}$ for any piece $S$.
Observe that
\[
u_i(S) = 
\begin{dcases}
    \frac{\len(S \cap C_i)}{\lambda_i} &\text{if } i \in [k]; \\
    \len(S) &\text{if } i \in N \setminus [k].
\end{dcases}
\]

Let $\mathcal{A}$ be a WEF allocation and $c = \len(A_n)/w_n$.
The WEF property implies that for any $i \in N$,
\[
    c = \frac{\len(A_n)}{w_n} = \frac{u_n(A_n)}{w_n} \geq \frac{u_n(A_i)}{w_i} = \frac{\len(A_i)}{w_i}.
\]
That is, $cw_i \geq \len(A_i)$.
Furthermore, for any $i \in N \setminus [k]$, we also have
\[
    c = \frac{\len(A_n)}{w_n} = \frac{u_i(A_n)}{w_n} \leq \frac{u_i(A_i)}{w_i} = \frac{\len(A_i)}{w_i}.
\]
Hence, $cw_i = \len(A_i)$ when $i \in N \setminus [k]$.
So, we have
\begin{align*}
    \sum_{i=1}^k u_i(A_i) - \sum_{i=1}^k \frac{cw_i}{\lambda_i}
    &\leq \sum_{i=1}^k \frac{\len(A_i) - cw_i}{\lambda_i} \tag{since $u_i(A_i) = \len(A_i \cap C_i)/\lambda_i$} \\
    &\leq \sum_{i=1}^k \frac{\len(A_i) - cw_i}{\lambda_k} \tag{since $\lambda_i \leq \lambda_k$ and $cw_i \geq \len(A_i)$} \\
    &= \frac{\sum_{i=1}^k \len(A_i) - \sum_{i=1}^k cw_i}{\lambda_k} \\
    &= \frac{1 - \sum_{i=k+1}^n \len(A_i) - \sum_{i=1}^k cw_i}{\lambda_k} \tag{since $\sum_{i=1}^n \len(A_i) = \int_C 1 \dd{x}$ = 1} \\
    &= \frac{1 - \sum_{i=k+1}^n cw_i - \sum_{i=1}^k cw_i}{\lambda_k} \tag{since $\len(A_i) = cw_i$ for $i \in N \setminus [k]$} \\
    &= \frac{1-cW}{\lambda_k}.
\end{align*}
So, the utilitarian welfare of allocation $\mathcal{A}$ is
\begin{equation}
\label{eq:wef_n_agents_u_lower_uw}
\begin{aligned}
    \sum_{i=1}^n u_i(A_i) &= \sum_{i=1}^k u_i(A_i) + \sum_{i=k+1}^n u_i(A_i) \\
    &\leq \frac{1-cW}{\lambda_k} + \sum_{i=1}^k \frac{cw_i}{\lambda_i} + \sum_{i=k+1}^n cw_i \\
    &\leq - \left(c - \frac{1}{W}\right)\frac{W}{\lambda_k} + c\left(\sum_{i=1}^k \frac{w_i}{\lambda_i} + \sum_{i=k+1}^n w_i\right) \\
    &\leq - \left(c - \frac{1}{W}\right)\left(\frac{W}{\lambda_k} - \sum_{i=1}^k \frac{w_i}{\lambda_i} - \sum_{i=k+1}^n w_i\right) \\
    &\qquad + \frac{1}{W}\left(\sum_{i=1}^k \frac{w_i}{\lambda_i} + \sum_{i=k+1}^n w_i\right).
\end{aligned}
\end{equation}

We next show that
\begin{equation}
\label{eq:wef_n_agents_u_lower_non_positive_term}
    \frac{W}{\lambda_k} - \sum_{i=1}^k \frac{w_i}{\lambda_i} - \sum_{i=k+1}^n w_i \geq 0
\end{equation}
by considering several cases.

\textsc{Case 1:} Suppose that $k = 1$.
Then,
\begin{align*}
    \frac{W}{\lambda_k} - \sum_{i=1}^k \frac{w_i}{\lambda_i} - \sum_{i=k+1}^n w_i &= \frac{W}{\lambda_1} - \frac{w_1}{\lambda_1} - \sum_{i=2}^n w_i \\
    &= \left(\frac{1}{\lambda_1} - 1\right)\sum_{i=2}^n w_i \\
    &\geq 0, \tag{since $\lambda_1 \leq 1$}
\end{align*}
so \eqref{eq:wef_n_agents_u_lower_non_positive_term} holds.

\textsc{Case 2a:} Suppose that $k \geq 2$ and $q_k < 1$.
In this case,
\begin{alignat*}{2}
    &&q_k = \frac{k+1}{1+\sqrt{1+\frac{(k+1)\Wcomplement_k}{\left(\Wsqrt_k\right)^2}}} &< 1 \\
    &\Leftrightarrow &1+\frac{(k+1)\Wcomplement_k}{\left(\Wsqrt_k\right)^2} &> k^2 \\
    &\Leftrightarrow &\Wcomplement_k &> (k-1)\left(\Wsqrt_k\right)^2,
\end{alignat*}
which implies that $\Wcomplement_k > \left(\Wsqrt_k\right)^2$
since $k-1 \geq 1$.
Now we have
\begin{align*}
    &\frac{W}{\lambda_k} - \sum_{i=1}^k \frac{w_i}{\lambda_i} - \sum_{i=k+1}^n w_i \\
    &\qquad= \frac{W\Wsqrt_k}{q_k\sqrt{w_k}} - \sum_{i=1}^k \frac{\Wsqrt_kw_i}{q_k\sqrt{w_i}} - \Wcomplement_k \\
    &\qquad> \frac{W\Wsqrt_k}{q_k\sqrt{w_k}} - \frac{\left(\Wsqrt_k\right)^2}{q_k} - \frac{\Wcomplement_k}{q_k} \tag{since $q_k < 1$} \\
    &\qquad= \frac{1}{q_k}\left(\frac{\Wcomplement_k}{\sqrt{w_k}}\left(\Wsqrt_k-\sqrt{w_k}\right) + \Wsqrt_k\left(\frac{W_k}{\sqrt{w_k}} - \Wsqrt_k\right)\right) \\
    &\qquad> \frac{1}{q_k}\left(\frac{\Wcomplement_k}{\Wsqrt_k}\left(\Wsqrt_k-\sqrt{w_k}\right) + \Wsqrt_k\left(\sqrt{w_k} - \Wsqrt_k\right)\right) \tag{since $\Wsqrt_k > \sqrt{w_k}$ and $W_k > w_k$} \\
    &\qquad= \frac{1}{q_k}\left(\frac{\Wcomplement_k}{\Wsqrt_k} - \Wsqrt_k\right)\left(\Wsqrt_k-\sqrt{w_k}\right) \tag{since $W_k \geq w_k$} \\
    &\qquad> 0, \tag{since $\Wcomplement_k > \left(\Wsqrt_k\right)^2$ and $\Wsqrt_k > \sqrt{w_k}$}
\end{align*}
proving inequality \eqref{eq:wef_n_agents_u_lower_non_positive_term}.

\textsc{Case 2b:} Suppose that $k \geq 2$ and $q_k = 1$.
Then,
\begin{align*}
    g_{k-1}\left(\frac{\Wsqrt_{k-1}}{\Wsqrt_k}\right) &\leq g_{k-1}\left(q_{k-1}\right) \tag{by \cref{lem:wef_n_agents_u_g_k}} \\
    &\leq g_k(q_k) \tag{by the choice of $k$} \\
    &= g_k(1). \tag{since $q_k = 1$}
\end{align*}
Substituting the values for $g_{k-1}\left(\Wsqrt_{k-1}/\Wsqrt_k\right)$ and $g_k(1)$ gives
\begin{alignat*}{2}
    &&\frac{W\frac{\Wsqrt_{k-1}}{\Wsqrt_k}\left(k-\frac{\Wsqrt_{k-1}}{\Wsqrt_k}\right)}{\left(\Wsqrt_{k-1}\right)^2 + \Wcomplement_{k-1}\frac{\Wsqrt_{k-1}}{\Wsqrt_k}} &\leq
    \frac{Wk}{\left(\Wsqrt_k\right)^2 + \Wcomplement_k} \\
    &\Leftrightarrow &\frac{k-\frac{\Wsqrt_{k-1}}{\Wsqrt_k}}{\Wsqrt_{k-1}\Wsqrt_k + \Wcomplement_{k-1}} &\leq
    \frac{k}{\left(\Wsqrt_k\right)^2 + \Wcomplement_k} \\
    &\Leftrightarrow &\quad \left(k-\frac{\Wsqrt_{k-1}}{\Wsqrt_k}\right)\left(\left(\Wsqrt_k\right)^2 + \Wcomplement_k\right) &\leq
    k\left(\Wsqrt_{k-1}\Wsqrt_k + \Wcomplement_{k-1}\right) \\
    &\Leftrightarrow & k\left(\Wsqrt_k\sqrt{w_k}-w_k\right) &\leq \frac{\Wsqrt_{k-1}}{\Wsqrt_k}\left(\left(\Wsqrt_k\right)^2 + \Wcomplement_k\right)
    \tag{since $\Wsqrt_k - \Wsqrt_{k-1} = \sqrt{w_k}$ and $W_k - W_{k-1} = w_k$} \\
    &\Leftrightarrow & k\Wsqrt_{k-1}\sqrt{w_k} &\leq \frac{\Wsqrt_{k-1}}{\Wsqrt_k}\left(\left(\Wsqrt_k\right)^2 + \Wcomplement_k\right) \tag{since $\Wsqrt_k - \sqrt{w_k} = \Wsqrt_{k-1}$} \\
    &\Leftrightarrow & k\Wsqrt_k\sqrt{w_k} &\leq \left(\Wsqrt_k\right)^2 + \Wcomplement_k \\
    &\Leftrightarrow &\Wsqrt_k\left(k\sqrt{w_k}-\Wsqrt_k\right) &\leq \Wcomplement_k \\
    &\Leftrightarrow &\Wsqrt_{k-1}\Wsqrt_k\left(k\sqrt{w_k}-\Wsqrt_k\right) &\leq \Wsqrt_{k-1}\Wcomplement_k.\tageq\label{eq:wef_n_agents_u_lower_case_2b}
\end{alignat*}
To find a lower bound for the left-hand side of \eqref{eq:wef_n_agents_u_lower_case_2b},
observe that
\begin{align*}
    \Wsqrt_{k-1}\left(k\sqrt{w_k}-\Wsqrt_k\right) &= \Wsqrt_{k-1}\sum_{i=1}^k \left(\sqrt{w_k} - \sqrt{w_i}\right) \\
    &\geq \sum_{i=1}^k \sqrt{w_i}\left(\sqrt{w_k} - \sqrt{w_i}\right) \tag{since $\Wsqrt_{k-1} \geq \sqrt{w_i}$ if $i \leq k-1$ and $\sqrt{w_k}-\sqrt{w_i} = 0$ if $i = k$} \\
    &= \Wsqrt_k\sqrt{w_k} - W_k.
\end{align*}
Since $\Wsqrt_{k-1} = \Wsqrt_k - \sqrt{w_k}$, inequality \eqref{eq:wef_n_agents_u_lower_case_2b} implies that
\begin{alignat*}{2}
    &&\Wsqrt_k\left(\Wsqrt_k\sqrt{w_k} - W_k\right) &\leq \left(\Wsqrt_k - \sqrt{w_k}\right)\Wcomplement_k \\
    &\Leftrightarrow &0 &\leq W\Wsqrt_k - \left(\Wsqrt_k\right)^2\sqrt{w_k} - \Wcomplement_k\sqrt{w_k} \\
    &\Leftrightarrow &0 &\leq \frac{W\Wsqrt_k}{\sqrt{w_k}} - \left(\Wsqrt_k\right)^2 - \Wcomplement_k.
\end{alignat*}
Note that the last inequality is equivalent to \eqref{eq:wef_n_agents_u_lower_non_positive_term}, as
\[
    \sum_{i=1}^k \frac{w_i}{\lambda_i} = \sum_{i=1}^k \frac{\Wsqrt_kw_i}{\sqrt{w_i}} = \Wsqrt_k\sum_{i=1}^k \sqrt{w_i} = \left(\Wsqrt_k\right)^2.
\]

Since allocation $\mathcal{A}$ is WEF, and thus WPROP, $c = u_n(A_n)/w_n \geq 1/W$.
So, \eqref{eq:wef_n_agents_u_lower_uw} and \eqref{eq:wef_n_agents_u_lower_non_positive_term} imply that
\[
    \sum_{i=1}^n u_i(A_i) \leq \frac{1}{W}\left(\sum_{i=1}^k \frac{w_i}{\lambda_i} + \sum_{i=k+1}^n w_i\right).
\]

To complete the proof, consider an allocation $\mathcal{A}^*$ where each agent $i \in [k]$ receives the piece $C_i$.
Then, for each agent $i \in [k]$, $u_i(A^*_i) = 1$.
Furthermore, we have 
\[
    \sum_{i=k+1}^n u_i(A^*_i) = \len\left(\bigcup_{i=k+1}^n A^*_i\right) = 1-\len\left(\bigcup_{i=1}^k C_i\right) = 1-\sum_{i=1}^k \lambda_i = 1-q_k.
\]
Hence, the utilitarian welfare of allocation $\mathcal{A}^*$ is $k+1-q_k$.

Finally, the price of WEF for instance $\mathcal{I}_k$ is at least
\begin{align*}
    \frac{k+1-q_k}{\frac{1}{W}\left(\sum_{i=1}^k \frac{w_i}{\lambda_i} + \sum_{i=k+1}^n w_i\right)} &= \frac{k+1-q_k}{\frac{1}{Wq_k}\left(\sum_{i=1}^k \Wsqrt_k\sqrt{w_i} + \Wcomplement_kq_k\right)} \\
    &= \frac{Wq_k(k+1-q_k)}{\left(\Wsqrt_k\right)^2 + q_k\Wcomplement_k},
\end{align*}
establishing the lower bound.
\end{proof}

\subsection{Proof of Corollary \texorpdfstring{\ref{cor:wprop_wef_n_agents_u_asymp_equal}}{4.4}}

\Cref{cor:wprop_wef_n_agents_u_asymp_equal} follows from \cref{lem:wprop_wef_n_agents_u_simple}.

\subsection{Proof of Corollary \texorpdfstring{\ref{cor:wprop_wef_n_agents_w_asymp_equal}}{4.5}}

\Cref{cor:wprop_wef_n_agents_w_asymp_equal} follows directly from \cref{lem:wef_n_agents_w_upper,lem:wef_n_agents_w_maximizing_Q}, the lower bound proof of \cref{thm:wprop_n_agents_w}, as well as the fact that the weighted price of WEF is at least the weighted price of WPROP, since any WEF allocation satisfies WPROP.

\section{Omitted Proofs from Section \texorpdfstring{\ref{sec:weq}}{5}}

We first establish that for any allocation $\mathcal{A}^*$, there exists a WEQ allocation where the agents' utilities are sufficiently high.

\weqcharacter*

\begin{proof}
Let 
\[
    \mathcal{M} = \left\{\mathbf{x} \in [0, 1]^{n \times n} : \sum_{j=1}^n x_{i, j} \le 1 \text{ for all } i \in [n]\right\}.
\]
This set is compact and convex.
For each $i \in N$, define a function $\pi_i : \mathcal{M} \to \Rpluszero$ such that for any $\mathbf{x} \in \mathcal{M}$,
\[
    \pi_i(\mathbf{x}) = \sum_{j=1}^n x_{j, i} u_i(A^*_j),
\]
and let
\[
    V = \{(\pi_1(\mathbf{x}), \dots, \pi_n(\mathbf{x})) : \mathbf{x} \in \mathcal{M}\}.
\]
Intuitively, each $\mathbf{x} \in \mathcal{M}$ corresponds to a (possibly incomplete) allocation where each agent $i \in N$ receives a utility of $\pi_i(\mathbf{x})$; the set~$V$ contains the utility profiles of all such partial allocations.

Observe that $V$ is convex.
Furthermore, $V$ is compact since $\mathcal{M}$ is compact and $\pi_i$ is continuous for each $i \in N$ \citep[Theorem~26.5]{Munkres00}.
By the Heine--Borel theorem, $V$ is closed and bounded.
Now define
\[
    D = \{d \in \R : (dw_1, \dots, dw_n) \in V\}.
\]
Note that $D$ is the preimage of a closed set $V$ under a continuous function $d \mapsto (dw_1, \dots, dw_n)$.
Therefore $D$ is closed \citep[Theorem~18.1]{Munkres00}.
Moreover, $D$ is bounded since for each $i \in N$, we have $\pi_i(\mathbf{x}) \leq \sum_{j=1}^n u_i(A^*_j) = 1$ and thus $0 \le \pi_i(\mathbf{x})/w_i \leq 1$.
So, by the Heine--Borel theorem, $D$ is compact.
Next, observe that $D$ is non-empty.
In particular, note that there is a matrix $\mathbf{x}' \in \mathcal{M}$ with $x_{i, j}' = w_j/W$, since $\sum_{j=1}^n w_j/W = 1$.
For each $i \in N$,
\[
    \pi_i(\mathbf{x}') = \sum_{j=1}^n \frac{w_i}{W} \cdot u_i(A^*_j) = \frac{w_i}{W} \sum_{j=1}^n u_i(A^*_j) = \frac{w_i}{W}.
\]
Hence, $1/W \in D$.
Subsequently, the set $D$ has a maximum and we can define $c = \max D \geq 1/W$;
fix $\mathbf{a} \in \mathcal{M}$ such that $\pi_i(\mathbf{a}) = cw_i$ for each $i \in N$.

It is easy to verify that $(cw_1, \dots, cw_n)$ lies on the boundary of~$V$ since $c = \max D$.
By the supporting hyperplane theorem as well as the convexity of $V$, there exists a supporting hyperplane of~$V$ containing $(cw_1, \dots, cw_n)$.
That is, there exists a non-zero vector $(y_1, \dots, y_n) \in \R^n$ such that
\begin{equation}
\label{eq:weq_character_supporting_hyperplane}
    \sum_{i=1}^n y_i \pi_i(\mathbf{x}) \leq \sum_{i=1}^n y_i(cw_i) \quad \forall\mathbf{x} \in \mathcal{M}.
\end{equation}
We shall demonstrate that $(y_1, \dots, y_n)$ can be chosen such that $y_i \in [0, 1]$ for all $i \in N$ and $\sum_{i=1}^n y_i(cw_i) = 1$.

We first show that $y_i \geq 0$ for all $i \in N$.
Suppose otherwise.
Fix $i \in N$ such that $y_i < 0$.
From \eqref{eq:weq_character_supporting_hyperplane} as well as the fact that $\mathcal{M}$ contains the zero matrix $\mathbf{0}$---where all its entries are equal to $0$---we have $\sum_{j=1}^n y_j(cw_j) \geq \sum_{j=1}^n y_j\pi_j(\mathbf{0}) = 0$.
Note also that $cw_j \geq w_j/W > 0$ for all $j \in N$.
As such, there must be at least one $j \in N$ with $y_j > 0$.
Now, consider $\mathbf{b} \in [0, 1]^{n \times n}$ such that for any $s, t \in N$,
\[
    b_{s, t} =
    \begin{cases}
        0 &\text{if $t = i$;} \\
        a_{s, i} + a_{s, j} &\text{if $t = j$;} \\
        a_{s, t} &\text{otherwise.}
    \end{cases}
\]
We have $\mathbf{b} \in \mathcal{M}$ since for any $s \in N$, $\sum_{t=1}^n b_{s, t} = \sum_{t=1}^n a_{s, t} \leq 1$.
Furthermore, observe that $\pi_i(\mathbf{b}) = 0 < cw_i$, $\pi_j(\mathbf{b}) \geq \pi_j(\mathbf{a})$, and $\pi_t(\mathbf{b}) = \pi_t(\mathbf{a})$ for all $t \in N \setminus \{i, j\}$.
As a result, $\sum_{t=1}^n y_t \pi_t(\mathbf{b}) \ge \sum_{t=1}^n y_t(cw_t)-y_i(cw_i) > \sum_{t=1}^n y_t(cw_t)$, contradicting \eqref{eq:weq_character_supporting_hyperplane}. 

Since $y_i \geq 0$ for all $i \in N$,
$y_i \neq 0$ for some $i \in N$, and $c \geq 1/W > 0$, we have $\sum_{i=1}^n y_i(cw_i) > 0$.
Thus, we can assume without loss of generality that
\begin{equation}
\label{eq:weq_character_equals_1}
    \sum_{i=1}^n y_i(cw_i) = 1;
\end{equation} otherwise, replace each $y_i$ with $y_i/(\sum_{j=1}^n y_j(cw_j))$.

Next, we show that $y_i \leq 1$ for all $i \in N$.
Fix any $i \in N$ arbitrarily.
Consider the matrix $\mathbf{x}^{(i)} \in \mathcal{M}$ such that for any $s, t \in N$, 
\[
    x^{(i)}_{s, t} =
    \begin{cases}
        1 &\text{if $t = i$;} \\
        0 &\text{otherwise.}
    \end{cases}
\]
Then, $\pi_i(\mathbf{x}^{(i)}) = \sum_{j=1}^n u_i(A^*_j) = 1$ and $\pi_t(\mathbf{x}^{(i)}) = 0$ for all $t \in N \setminus \{i\}$.
From \eqref{eq:weq_character_supporting_hyperplane} and \eqref{eq:weq_character_equals_1}, we have
\[
    1 = 
    \sum_{t=1}^n y_t(cw_t) \geq \sum_{t=1}^n y_t\pi_t(\mathbf{x}^{(i)}) = y_i,
\]
as required.

Finally, we show that there is an allocation $\mathcal{A}$ such that $u_i(A_i) = cw_i$ for each $i \in N$; such an allocation satisfies WEQ.
By \cref{lem:stromquist_woodall}, for any $j \in N$, there exists a sequence of pairwise disjoint pieces $A_{j,1}, \dots, A_{j, n}$ such that:
\begin{itemize}
    \item $\bigcup_{i=1}^n A_{j, i} \subseteq A^*_j$, and
    \item for any $i, t \in N$, we have $u_t(A_{j, i}) = a_{j, i}u_t(A^*_j)$.
\end{itemize}
Let $C_j = A^*_j \setminus \bigcup_{i=1}^n A_{j, i}$ for each $j \in N$.
We show that for every piece $C_j$, there exists an agent $i \in N$ with $u_i(C_j) = 0$.

Fix $j \in N$.
Suppose, for the sake of contradiction, that $u_i(C_j) > 0$ for all agents $i \in N$.
Let $c'_i = w_i / u_i(C_j)$ and $\epsilon_i = c'_i / \sum_{t=1}^n c'_t$ for each $i \in N$.
We apply \cref{lem:stromquist_woodall} once more to obtain a sequence of pairwise disjoint pieces $C_{j, 1}, \dots, C_{j, n}$ such that $\bigcup_{i=1}^n C_{j, i} = C_j$ and for any $i, t \in N$,
\[
    u_t(C_{j, i}) = \epsilon_i u_t(C_j).
\]
Now, for each $s, t \in N$, define
\begin{align*}
    a^{(j)}_{s, t} &= \begin{dcases}
        a_{j, t} + \frac{u_t(C_{j, t})}{u_t(A^*_j)} &\text{if } s = j; \\
        a_{s, t} &\text{otherwise}.
    \end{dcases}
\end{align*}
We have $\mathbf{a}^{(j)} \in \mathcal{M}$ since for any $s \in N \setminus \{j\}$, $\sum_{t=1}^n a^{(j)}_{s, t} = \sum_{t=1}^n a_{s, t} \leq 1$ and
\begin{align*}
    \sum_{t=1}^n a^{(j)}_{j, t}
    &= \sum_{t=1}^n a_{j, t} + \sum_{t=1}^n \frac{u_t(C_{j, t})}{u_t(A^*_j)} \\
    &= \sum_{t=1}^n a_{j, t} + \sum_{t=1}^n \epsilon_t \cdot \left(1 - \sum_{t=1}^n a_{j, t}\right) \\
    &= \sum_{t=1}^n a_{j, t} + 1 - \sum_{t=1}^n a_{j, t} \tag{since $\sum_{t=1}^n \epsilon_t = 1$} \\
    &= 1.
\end{align*}
On the other hand, for each $i \in N$,
\begin{align*}
    \pi_i(\mathbf{a}^{(j)}) = \sum_{s=1}^n a^{(j)}_{s, i} u_i(A^*_{s})
    = \pi_i(\mathbf{a}) + u_i(C_{j, i})
    &= cw_i + \epsilon_i u_i(C_j) \\
    &= \left(c+\frac{1}{\sum_{t=1}^n c'_t}\right)w_i,
\end{align*}
which implies that $c + 1/\sum_{t=1}^n c'_t \in D$.
Since $1/\sum_{t=1}^n c'_t > 0$, this contradicts $c = \max D$.
Hence, for every $j \in N$, there exists some agent $i \in N$ with $u_i(C_j) = 0$.

We can now construct the required allocation $\mathcal{A}$ as follows:
First, assign each piece~$\bigcup_{j=1}^n A_{j, i}$ to agent~$i$.
Next, for each piece $C_j$, pick an agent $i \in N$ with $u_i(C_j) = 0$ and allocate $C_j$ to agent~$i$.
This yields a valid allocation since the pieces allocated to the agents are pairwise disjoint, and their union forms the entire cake $C$.
Furthermore, the utility of each agent is exactly
\[
    u_i\left(\bigcup_{j=1}^n A_{j, i}\right) = \sum_{j=1}^n a_{j, i} u_i(A^*_j) = \pi_i(\mathbf{a}) = cw_i.
\]
Hence, we have
\[
    \sum_{i=1}^n y_iu_i(A_i) = \sum_{i=1}^n y_i(cw_i) = 1,
\]
proving the equality in \cref{lem:weq_character}.
For the inequality, consider the matrix $\mathbf{a}^* \in \mathcal{M}$ with $a^*_{i, j} = 1$ if $i = j$ and $a^*_{i, j} = 0$ otherwise;
for any $i \in N$, $\pi_i(\mathbf{a}^*) = u_i(A^*_i)$.
Then, by \eqref{eq:weq_character_supporting_hyperplane},
\[
    \sum_{i=1}^n y_iu_i(A^*_i)
    = \sum_{i=1}^n y_i\pi_i(\mathbf{a}^*) 
    \leq \sum_{i=1}^n y_i(cw_i)
    = \sum_{i=1}^n y_iu_i(A_i),
\]
proving the inequality in \cref{lem:weq_character}.
\end{proof}

\subsection{Proof of Theorem \texorpdfstring{\ref{thm:weq_n_agents_u}}{5.1} (cont.)}

\weqnagentsu*

\begin{proof}[Proof (cont.)]
We continue the proof of \cref{thm:weq_n_agents_u} by proving the lower bound.
For each $k \in [n-1]$, we construct an instance $\mathcal{I}_k$ with piecewise constant utility functions:
Let $C_j = [(j-1)/(k+1), j/(k+1))$ for any $j \in [k+1]$.
\begin{itemize}
    \item For $i \in [k]$, $\mu_i(x) = k+1$ if $x \in C_i$ and $\mu_i(x) = 0$ otherwise.
    \item For $i \not\in [k]$,
    \[
        \mu_i(x) =
        \begin{cases}
            (k+1)s_k &\text{if $x \in C_k$;} \\
            (k+1)(1-s_k) &\text{if $x \in C_{k+1}$;} \\
            0 &\text{otherwise.} \\
        \end{cases}
    \]
\end{itemize}
Then, $u_i(S) = \int_S \mu_i(x) \dd{x}$ for any agent $i \in N$ and piece $S$.

Consider a WEQ allocation $\mathcal{A}$.
There exists some $c \geq 0$ such that for any $i \in N$, $u_i(A_i) = cw_i$.
In particular, when $i = k$, we get
\begin{equation}
\label{eq:weq_n_agents_u_lower_cw_k}
    cw_k = u_k(A_k) = \int_{A_k} \mu_k(x) \dd{x} = \int_{A_k \cap C_k} (k+1) \dd{x}.
\end{equation}
Denote $C' = \bigcup_{i=k+1}^n A_i$.
Observe that $\mu_i = \mu_{k+1}$ for any $i \in N \setminus [k]$.
As a result, the sum of utilities of agents $k+1, \dots, n$ is given by
\begin{align*}
    \sum_{i=k+1}^n u_i(A_i) &= \int_{C'} \mu_{k+1}(x) \dd{x} \\
    &\leq \int_{C \setminus (A_k \cap C_k)} \mu_{k+1}(x) \dd{x} \tag{since $C' \subseteq C \setminus (A_k \cap C_k)$} \\
    &= 1 - \int_{A_k \cap C_k} (k+1)s_k \dd{x} \tag{by definition of $\mu_{k+1}$} \\
    &= 1 - cw_ks_k. \tag{by \eqref{eq:weq_n_agents_u_lower_cw_k}}
\end{align*}
Since $u_i(A_i) = cw_i$ for each $i \in N \setminus [k]$, we have $\sum_{i=k+1}^n cw_i \leq 1-cw_ks_k$.
Equivalently,
\[
    c \leq \frac{1}{w_ks_k + \sum_{i=k+1}^n w_i} = \frac{1}{w_ks_k + \Wcomplement_k}.
\]
Therefore, the utilitarian welfare of WEQ allocation $\mathcal{A}$ is
\[
    \sum_{i=1}^n u_i(A_i) = \sum_{i=1}^n cw_i = cW \leq \frac{W}{w_ks_k + \Wcomplement_k}.
\]

On the other hand, consider an allocation where each agent $i \in [k]$ receives the entire piece $C_i$, while the entire piece $C_{k+1}$ is allocated to agent $k+1$.
The utilitarian welfare of this allocation is $k+1-s_k$.
Consequently, the price of WEQ for instance $\mathcal{I}_k$ is at least
\[
    \frac{(k+1-s_k)(w_ks_k + \Wcomplement_k)}{W}.
\]
Taking the supremum over instances $\mathcal{I}_k$ for all $k \in [n-1]$ gives the required lower bound.
\end{proof}

\subsection{Proof of Corollary \texorpdfstring{\ref{thm:weq_n_agents_u_simple}}{5.3}}

\weqnagentsusimple*

\begin{proof}
\textsc{(Lower bound)}
For all $k \in [n-1]$ and $x \in [0, 1]$, let
\[
\psi_k(x) = (k+1-x)(xw_k + \Wcomplement_k).
\]
Let $\ell = \lfloor n/2 \rfloor$.
Observe that since $w_1 \le \dots \le w_n$, we have
\begin{equation}
\label{eq:weq_n_agents_u_simple_W}
    w_\ell + \Wcomplement_\ell = \sum_{i=\ell}^n w_i \geq \frac{1}{2} \sum_{i=1}^n w_i = \frac{W}{2}.
\end{equation}
Furthermore, recall from inequality \eqref{eq:weq_n_agents_u_upper_psi} in the proof of \cref{thm:weq_n_agents_u} that
$\psi_\ell(s_\ell) \ge \psi_\ell(1)$.
Then, by \cref{thm:weq_n_agents_u}, the price of WEQ is
\begin{align*}
    \max_{k \in [n-1]} \frac{\psi_k(s_k)}{W} &\ge \frac{\psi_\ell(s_\ell)}{W} \\
    &\ge \frac{\psi_\ell(1)}{W} \tag{by \eqref{eq:weq_n_agents_u_upper_psi}} \\
    &= \frac{\ell(w_\ell + \Wcomplement_\ell)}{W} \\
    &\ge \frac{\lfloor n/2 \rfloor}{W}\left(\frac{W}{2}\right) \tag{by $\ell = \lfloor n/2 \rfloor$ and \eqref{eq:weq_n_agents_u_simple_W}} \\
    &= \frac{\lfloor n/2 \rfloor}{2}.
\end{align*}
Hence, the price of WEQ is $\Omega(n)$.

\medskip
\textsc{(Upper bound)}
For any $k \in [n-1]$, since $s_k \in [0, 1]$ and $w_k+\Wcomplement_k \linebreak[1]= \sum_{i=k}^n w_i \leq W$, we have
\begin{align*}
    \frac{(k+1-s_k)(s_kw_k+\Wcomplement_k)}{W} \le \frac{(k+1)(w_k+\Wcomplement_k)}{W} 
    \le k+1
    &\le n.
\end{align*}
Therefore, the price of WEQ is $O(n)$.
\end{proof}

\subsection{Proof of Theorem \texorpdfstring{\ref{thm:weq_n_agents_w}}{5.4}}

\weqnagentsw*

\begin{proof}
\textsc{(Lower bound)}
Let a non-empty set $Q \subseteq [n-1]$ be given.
Denote $k = \max Q$.
We shall construct an instance $\mathcal{I}_Q$ with piecewise constant utility functions as follows:
Let $C_j = [(j-1)/n,\linebreak[1] j/n)$ for any $j \in N$.
\begin{itemize}
    \item For $i \in Q$, $\mu_i(x) = n$ if $x \in C_i$ and $\mu_i(x) = 0$ otherwise.
    \item For $i \not\in Q$,
    \[
        \mu_i(x) =
        \begin{cases}
            nt_Q &\text{if $x \in C_k$;} \\
            n(1-t_Q) &\text{if $x \in C_n$;} \\
            0 &\text{otherwise.} \\
        \end{cases}
    \]
\end{itemize}
Then, $u_i(S) = \int_S \mu_i(x) \dd{x}$ for any agent $i \in N$ and piece $S$.

Consider a WEQ allocation $\mathcal{A}$.
There exists some $c \geq 0$ such that for any $i \in N$, $u_i(A_i) = cw_i$.
In particular, when $i = k$, we get
\begin{equation}
\label{eq:weq_n_agents_w_lower_cw_k}
    cw_k = u_k(A_k) = \int_{A_k} \mu_k(x) \dd{x} = \int_{A_k \cap C_k} n \dd{x}.
\end{equation}
Denote $C' = \bigcup_{i \in N \setminus Q} A_i$.
Observe that $\mu_i = \mu_n$ for any $i \in N \setminus Q$.
As a result, the sum of utilities of agents $i \in N \setminus Q$ is given by
\begin{align*}
    \sum_{i \in N \setminus Q} u_i(A_i) &= \int_{C'} \mu_n(x) \dd{x} \\
    &\leq \int_{C \setminus (A_k \cap C_k)} \mu_n(x) \dd{x} \tag{since $C' \subseteq C \setminus (A_k \cap C_k)$} \\
    &= 1 - \int_{A_k \cap C_k} nt_Q \dd{x} \tag{by definition of $\mu_n$} \\
    &= 1 - cw_kt_Q. \tag{by \eqref{eq:weq_n_agents_w_lower_cw_k}}
\end{align*}
Since $u_i(A_i) = cw_i$ for each $i \in N \setminus Q$, we have $\sum_{i \in N \setminus Q} cw_i \leq 1-cw_kt_Q$.
Equivalently,
\[
    c \leq \frac{1}{t_Qw_k + \sum_{i \in N \setminus Q} w_i} = \frac{1}{t_Qw_k + \Wcomplement_Q}.
\]
Therefore, the weighted utilitarian welfare of WEQ allocation $\mathcal{A}$ is
\[
    \sum_{i=1}^n w_iu_i(A_i) = \sum_{i=1}^n cw_i^2
    = c\Wsquared \leq \frac{\Wsquared}{t_Qw_k + \Wcomplement_Q}
    = \frac{\Wsquared}{t_Qw_{\max Q} + \Wcomplement_Q}.
\]

On the other hand, consider an allocation where each agent~$i \in Q$ receives the entire piece $C_i$ with utility $1$, while the remaining piece of the cake is allocated to agent $n$ who values it at $1-t_Q$.
The weighted utilitarian welfare of this allocation is $W_Q + w_n(1-t_Q)$.
Thus, the weighted price of WEQ for instance $\mathcal{I}_Q$ is at least
\[
    \frac{(W_Q + (1-t_Q)w_n)(t_Qw_{\max Q} + \Wcomplement_Q)}{\Wsquared}.
\]
Taking the supremum over instances $\mathcal{I}_Q$ for all non-empty sets $Q \subseteq [n-1]$ gives the required lower bound.

\medskip
\textsc{(Upper bound)}
For any non-empty set $Q \subseteq [n-1]$, define a function $\chi_Q : \R \to \R$ such that for any $x \in \R$,
\[
    \chi_Q(x) = (W_Q + (1-x)w_n)(xw_{\max Q} + \Wcomplement_Q).
\]
It suffices to show that for any instance $\mathcal{I}$ and allocation $\mathcal{A}^*$ of this instance, there exists a WEQ allocation $\mathcal{A}$ for the same instance such that
\begin{equation}
\label{eq:weq_n_agents_w_upper}
\frac{\sum_{i=1}^n w_iu_i(A^*_i)}{\sum_{i=1}^n w_iu_i(A_i)} \leq \max_{Q \in 2^{[n-1]} \setminus \{\varnothing\}} \frac{\chi_Q(t_Q)}{\Wsquared}.
\end{equation}
Henceforth, let the instance $\mathcal{I}$ and allocation $\mathcal{A}^*$ be fixed arbitrarily.

We begin by proving that for any non-empty set $Q \subseteq [n-1]$,
\begin{equation}
\label{eq:weq_n_agents_w_upper_chi}
    \chi_Q(x) \leq \chi_Q(t_Q) \quad \forall x \in [0, 1].
\end{equation}
Denote $k = \max Q$.
Taking the derivative of $\chi_Q$, we have
\begin{align*}
    \chi_Q'(x) &= w_k(W_Q + (1-x)w_n) - w_n(xw_k + \Wcomplement_Q) \\
    &= w_kW_Q + w_kw_n - 2w_kw_nx - w_n\Wcomplement_Q.
\end{align*}
Thus, $\chi_Q'(x) = 0$ if and only if $x = x_0$, where
\begin{align*}
    x_0 = \frac{1}{2} + \frac{W_Q}{2w_n} - \frac{\Wcomplement_Q}{2w_k}.
\end{align*}
Moreover, $\chi_Q'(x) \geq 0$ if and only if $x \leq x_0$.
Since $t_Q = \clamp(x_0) = \max\{0, \min\{1, x_0\}\}$, we have that 
\eqref{eq:weq_n_agents_w_upper_chi} holds.

By \cref{lem:weq_character}, there exists a WEQ allocation $\mathcal{A}$ and $y_1, \ldots, y_n \in [0, 1]$ such that
\begin{equation}
\label{eq:weq_n_agents_w_upper_weq_character}
    \sum_{i=1}^n y_i u_i(A^*_i) \le \sum_{i=1}^n y_i u_i(A_i) = 1.
\end{equation}
Since allocation $\mathcal{A}$ is WEQ, there exists a constant $c \geq 0$ such that $u_i(A_i) = cw_i$ for each $i \in N$.
Hence, we also have $c\sum_{i=1}^n w_iy_i = 1$.

To find an upper bound for the term $\sum_{i=1}^n w_iy_i$, consider the \fracknapsack{} problem with capacity~$1$ and $n$ items, where item $i$ has weight~$u_i(A^*_i)$ and value~$w_i$.
Fix a greedy solution $(z_1, \dots,\linebreak[1] z_n)$ and let $P$ be the set of all items $i$ with $z_i = 0$.
Note that there is at most one item $i \in N \setminus P$ such that $z_i < 1$.
Now, by \eqref{eq:weq_n_agents_w_upper_weq_character}, it is possible to include a $y_i$ fraction of each item $i$ without exceeding the knapsack's capacity.
Therefore, we have
\begin{equation}
\label{eq:weq_n_agents_w_upper_knapsack1}
    \sum_{i=1}^n w_iy_i \le \sum_{i=1}^n w_iz_i = \sum_{i \in N \setminus P} w_iz_i.
\end{equation}

To complete the proof, we show that for some non-empty set $Q \subseteq [n-1]$,
\begin{equation}
\label{eq:weq_n_agents_w_upper_mwuw}
    \sum_{i=1}^n w_i u_i(A^*_i) \leq c\chi_Q(t_Q).
\end{equation}
If $|N \setminus P| = 1$, then $\sum_{i \in N \setminus P} w_iz_i \leq w_n$.
So, by \eqref{eq:weq_n_agents_w_upper_weq_character} and \eqref{eq:weq_n_agents_w_upper_knapsack1}, $1 = c\sum_{i=1}^n w_iy_i \leq cw_n$.
Subsequently,
\[
    \sum_{i=1}^n w_i u_i(A^*_i) \leq W \leq cWw_n = c\chi_{[n-1]}(0) \leq c\chi_{[n-1]}(t_{[n-1]}),
\]
where the last inequality follows from \eqref{eq:weq_n_agents_w_upper_chi}.
Henceforth, assume that $|N \setminus P| \geq 2$.

An upper bound for $\sum_{i=1}^n w_i u_i(A^*_i)$ can be found similarly.
Here, we consider the \fracknapsack{} problem with capacity~$1$ and $n$ items, where item $i$ has weight~$z_i$ and value~$w_i$.
Let $j^*$ and $i^*$ be distinct items in $N \setminus P$ with the highest and second-highest ratios of $w_i/z_i$ respectively.
Then, a greedy solution to the latter \fracknapsack{} instance is given by $(x_1, \dots, x_n) \in [0, 1]^n$ where
\[
    x_i =
    \begin{cases}
        1 &\text{if $i \in P \cup \{j^*\}$;} \\
        1 - z_{j^*} &\text{if $i = i^*$;} \\
        0 &\text{otherwise.}
    \end{cases}
\]
To see this, recall that for each $i \in P$, we have $z_i = 0$, so item~$i$ can be added into the knapsack without using up any of the available capacity.
Moreover, since $z_{j^*} \le 1$, we can include the entirety of item $j^*$ without exceeding the knapsack's capacity.
The remaining capacity is filled up by taking an $x_{i^*} \in [0, 1)$ fraction of item $i^*$ such that $x_{i^*}z_{i^*} + x_{j^*}z_{j^*} = 1$.
If $z_{j^*} = 1$, then $x_{i^*} = 0 = 1 - z_{j^*}$.
Otherwise, we must have $z_{i^*} = 1$, since there is at most one item $i \in N \setminus P$ such that $z_i < 1$.
In this case, $x_{i^*} + z_{j^*} = x_{i^*}z_{i^*} + x_{j^*}z_{j^*} = 1$, yielding $x_{i^*} = 1 - z_{j^*}$.
Note that it is possible to include a $u_i(A^*_i)$ fraction of each item $i$ since $\sum_{i=1}^n z_iu_i(A^*_i) \leq 1$ by the choice of $(z_1, \dots, z_n)$.
Hence, we have
\begin{align*}
    \sum_{i=1}^n w_iu_i(A^*_i) \le \sum_{i=1}^n w_ix_i = w_{i^*}(1-z_{j^*}) + \sum_{i \in P \cup \{j^*\}} w_i.
\end{align*}

Let $Q_1 = P \cup \{j^*\}$, $\tau_1 = 1 - z_{j^*}$, and $k_1 = \max (N \setminus Q_1)$.
Since $w_{i^*} \leq w_{k_1}$,
\begin{align*}
    \sum_{i=1}^n w_iu_i(A^*_i) \le \tau_1w_{k_1} + \sum_{i \in Q_1} w_i.
\end{align*}
We also define $Q_2 = N \setminus Q_1$, $\tau_2 = z_{j^*}$, and $k_2 = \max Q_1$.
Since $j^* \in Q_1$, we have $w_{j^*} \leq w_{k_2}$.
Then, from \eqref{eq:weq_n_agents_w_upper_knapsack1},
\begin{align*}
    \sum_{i=1}^n w_iy_i \le \sum_{i \in N \setminus P} w_iz_i \le w_{j^*}z_{j^*} + \sum_{i \in Q_2} w_i
    &\le \tau_2w_{k_2} + \sum_{i \in Q_2} w_i.
\end{align*}
Recall from \eqref{eq:weq_n_agents_w_upper_weq_character} that $c\sum_{i=1}^n w_iy_i = 1$.
So,
\begin{align*}
    \sum_{i=1}^n w_i u_i(A^*_i) &\leq c\left(\tau_1w_{k_1} + \sum_{i \in Q_1} w_i\right)\left(\tau_2w_{k_2} + \sum_{i \in Q_2} w_i\right).
\end{align*}
Observe that $n = k_1$ if $n \not\in Q_1$ and $n = k_2$ if $n \in Q_1$.
Without loss of generality, assume that $n = k_1$ (otherwise, swap $Q_1$, $\tau_1$, and $k_1$ with $Q_2$, $\tau_2$, and $k_2$ respectively).
Set $Q = Q_1$ and $\tau = \tau_1$.
Note that $Q_2 = N \setminus Q$ and $\tau_2 = 1-\tau$.
Therefore,
\begin{align*}
    \sum_{i=1}^n w_i u_i(A^*_i) &\le c\left(\tau w_n + W_Q\middle)\middle((1-\tau)w_{\max Q} + \Wcomplement_Q\right) \\
    &= c\chi_Q(1-\tau) \\
    &\le c\chi_Q(t_Q), \tag{by \eqref{eq:weq_n_agents_w_upper_chi}}
\end{align*}
proving \eqref{eq:weq_n_agents_w_upper_mwuw}.

By \eqref{eq:weq_n_agents_w_upper_mwuw} and the fact that $u_i(A_i) = cw_i$ for each $i \in N$, we have
\[
    \frac{\sum_{i=1}^n w_iu_i(A^*_i)}{\sum_{i=1}^n w_iu_i(A_i)} \leq \frac{c\chi_{Q}(t_{Q})}{\sum_{i=1}^n w_i(cw_i)} = \frac{\chi_{Q}(t_{Q})}{\Wsquared}.
\]
Since $Q \subseteq [n-1]$ and $Q \neq \varnothing$, we have that \eqref{eq:weq_n_agents_w_upper} holds.
\end{proof}

\subsection{Proof of Corollary \texorpdfstring{\ref{cor:weq_n_agents_w_simple}}{5.5}}

\weqnagentswsimple*

\begin{proof}
\textsc{(Lower bound)}
Take the maximum $k \in N$ such that $W_k \leq W/2$ and let $Q = [k]$.
For any $x \in \R$, let
\begin{align*}
    \chi_Q(x) &= (W_Q + (1-x)w_n)(xw_{\max Q} + \Wcomplement_Q) \\
    &= (W_k + (1-x)w_n)(xw_k + \Wcomplement_k).
\end{align*}
By \cref{thm:weq_n_agents_w}, the weighted price of WEQ is at least $\chi_Q(t_Q)/\Wsquared$, which is at least $\chi_Q(0)/\Wsquared$ by inequality \eqref{eq:weq_n_agents_w_upper_chi} from the proof of \cref{thm:weq_n_agents_w}.
Now, observe that $\chi_Q(0) = (W_k + w_n)\Wcomplement_k \geq W_{k+1}\Wcomplement_k$.
By the choice of $k$, we have $W_{k+1} > W/2$ and $\Wcomplement_k \geq W/2$.
Hence, $\chi_Q(0) \geq W^2/4$.
Therefore, the weighted price of WEQ is at least
\[
    \frac{\chi_Q(t_Q)}{\Wsquared} \geq \frac{\chi_Q(0)}{\Wsquared} \geq \frac{W^2}{4\Wsquared}.
\]

\medskip
\textsc{(Upper bound)}
For any non-empty $Q \subseteq [n-1]$, $t_Q \in [0, 1]$, so
\begin{align*}
    &\frac{(W_Q + (1-t_Q)w_n)(t_Q w_{\max Q} + \Wcomplement_Q)}{\Wsquared} \\
    &\qquad\leq \frac{(W_Q + w_n)(w_{\max Q} + \Wcomplement_Q)}{\Wsquared} \\
    &\qquad= \frac{W_{Q \cup \{ n \}}\Wcomplement_{Q \setminus \{\max Q\}}}{\Wsquared} \\
    &\qquad\leq \frac{W^2}{\Wsquared}.
\end{align*}
Hence, by \cref{thm:weq_n_agents_w}, the weighted price of WEQ is at most $W^2/\Wsquared$.
\end{proof}

\end{document}